%% file: main.tex
\documentclass[aps,prl,10pt,twocolumn,superscriptaddress,longbibliography,eprint,nofootinbib,floatfix,raggedbottom]{revtex4-2}

\usepackage[T1]{fontenc}
\usepackage{lmodern,microtype}
\usepackage{graphicx}
\usepackage{amsmath,amssymb}
\usepackage[dvipsnames]{xcolor}
\usepackage[colorlinks, linkcolor=BrickRed,anchorcolor=blue,citecolor=blue,urlcolor=blue]{hyperref}
\usepackage{xurl}
\usepackage{partbibliography}
\usepackage{array}[=2016-10-06]
\usepackage{booktabs}
\usepackage{tikz}
\usetikzlibrary{arrows.meta}

\renewcommand{\bar}{\overline}
\DeclareMathOperator{\Tr}{Tr}

\makeatletter
\newif\ifinSIcontents
\newcommand{\supplementaryContents}{%
    \begingroup
    \hypersetup{linkcolor=black,linktoc=all}%
    {\centering\bfseries Contents\par}%
    \small
    \let\\\space %
    \def\@dotsep{4.5}%
    \let\appendix\relax
    \let\toc@pre\relax
    \let\toc@post\relax
    \let\SI@contentsline\contentsline
    \renewcommand{\contentsline}[4]{%
        \ifinSIcontents\SI@contentsline{##1}{##2}{##3}{##4}\fi}%
    \renewcommand{\l@section}[2]{%
        \addvspace{4pt}%
        \@dottedtocline{1}{0pt}{2.5em}{\bfseries ##1}{##2}}%
    \renewcommand{\l@subsection}{\@dottedtocline{2}{2.5em}{2.5em}}%
    \let\l@subsubsection\@gobbletwo %
    \@starttoc{toc}%
    \endgroup
}
\makeatother

\input{category-diagrams}

\begin{document}

\title{Agentic exploration of topological quantum matter}

\author{Qicheng Tang$^{\dagger}$}
\affiliation{School of Physics, Georgia Institute of Technology, Atlanta, GA 30332, USA}

\author{Liangdong Hu}
\affiliation{School of Physics and Electronics, Hunan University, Changsha 410082, China}

\author{Naixu Guo}
\affiliation{Centre for Quantum Technologies, National University of Singapore, 117543, Singapore}

\author{Wei Zhu}
\affiliation{Department of Physics, School of Science, Westlake University, Hangzhou 310030, China}

\author{Jiaqi Cai$^{\dagger}$}
\affiliation{GaugeForge PTE. LTD., 049422, Singapore}
{\let\thefootnote\relax\footnotetext{$^{\dagger}$~Corresponding authors: qctang@gatech.edu (Q.T.), jiaqi.cai@gauge-forge.com (J.C.)}}

\begin{abstract}
Topological quantum matter exhibits anyons with fractional statistics, which has potential applications in topological quantum computation.
The fusion and braiding of these anyons are mathematically described by tensor categories and physically verifiable in microscopic lattice models.
However, constructing such categories systematically and identifying microscopic interactions that realize a target topological order remain challenging.
Here, we couple large language model agents with rule-based verification and numerical investigation to guide method development and candidate construction.
We demonstrate the power of this system via several breakthroughs in topological quantum matter.
In category research, we resolve an open categorification problem and derive the associated topological orders, in which every non-Abelian anyon type supports qutrit encoding for universal quantum computing by braiding.
In lattice research, we address the long-standing challenge of realizing pure chiral Fibonacci topological order with short-range spin interactions.
In particular, we identify a candidate realization in a bilayer spin model, supported by finite-size numerical evidence.
Our work demonstrates how agentic exploration can advance discovery in topological quantum matter and illustrates a framework for investigating open-ended scientific problems.
\end{abstract}

\maketitle

The exploration of quantum matter has been a journey through the complexity of the real world, uncovering the elegant and universal mathematical structures that emerge from it.
A milestone in this journey was the discovery of fractional quantum Hall states \cite{Tsui1982}, a class of gapped phases of matter with long-range entanglement \cite{Wen2017}.
The study of these phases motivated the introduction of topological order as a new organizing principle beyond Landau's symmetry-breaking paradigm \cite{Laughlin1983,KalmeyerLaughlin1987,Wen1989,Wen1990}.
These phases exhibit topologically protected ground-state degeneracy and, in two spatial dimensions, host anyon excitations that offer opportunities for topological quantum computing \cite{Kitaev2003,Freedman1998}. %

Topological quantum field theories (TQFTs) describe the universal low-energy physics of topologically ordered phases \cite{Atiyah1988,Witten1989,Wen1990}.
In two spatial dimensions, tensor category theory provides an algebraic framework in which the fusion and braiding of anyon excitations are specified by explicit category data \cite{Kitaev2006,LanKongWen2016}.
These data yield predictions for ground-state degeneracy and other topological signatures, helping identify topological order emerging from microscopic interactions.
However, proposed fusion rules need not admit a categorification \cite{VercleyenSlingerland2023}, and the universal low-energy properties of a target topological order do not generally prescribe the microscopic interactions needed for its realization \cite{Kitaev2003,LevinWen2005}.
Investigating these questions requires developing candidate constructions together with the research methods needed to obtain and assess them.
Recent studies have shown that large language models (LLMs), coupled to automated evaluation, can pursue this form of exploration across mathematics and physics \cite{RomeraParedes2024,Novikov2025,Gu2026,Zhang2026}.
In these studies, explicit checks or computable objectives provide criteria for verifying candidates or measuring progress.
Candidate category data can be verified against explicit mathematical consistency conditions, whereas assessing lattice realizations requires numerical investigation and physical interpretation.
An immediate question is: can LLM agents advance the exploration of topological orders and their lattice realizations by developing candidate constructions and research methods through feedback from mathematical verification and physical investigation?

Here, we introduce \emph{autoTQFT} \cite{AutoTQFT}, an agentic research system that combines rule-based exact verification with many-body numerical investigation and physical interpretation in a scientific feedback loop.
We demonstrate its ability through representative results from human-guided exploration, resolving an open categorification problem by constructing complete fusion category data and proposing a microscopic lattice model with finite-size numerical evidence for chiral non-Abelian topological order.
These results show how agentic research can translate open theoretical questions into explicit, testable constructions, developing mathematical theories and microscopic models together with the methods and tools needed to investigate them.

\begin{figure*}[p]
\begin{minipage}[c][\textheight][c]{\textwidth}
\centering
\includegraphics[width=\linewidth]{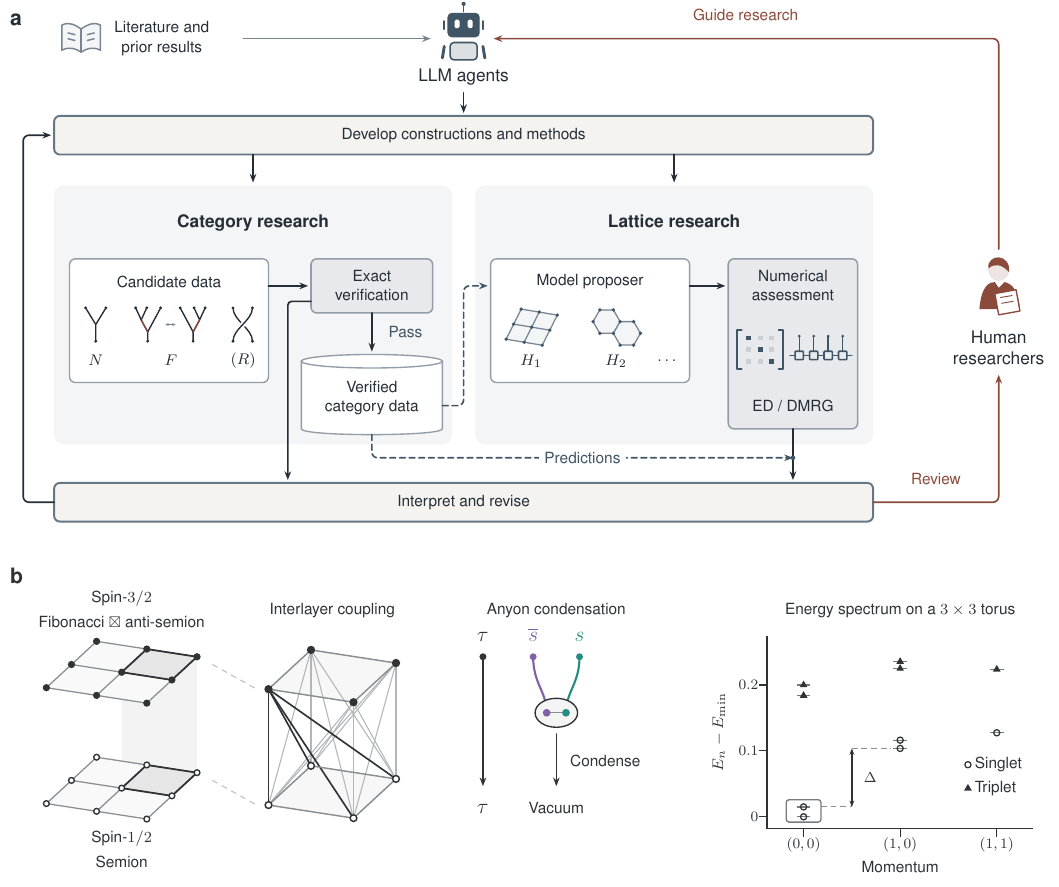}
\caption{\textbf{Agentic exploration of topological orders and their lattice realizations.}
\textbf{a,} Framework of autoTQFT. LLM agents use literature and prior results to develop constructions and research methods.
In category research, complete candidate $(N,F)$ data, with $R$-symbols when braiding is considered, undergo independent rule-based exact verification. Verified data are retained in the system's database.
In lattice research, a model proposer investigates microscopic mechanisms and proposes Hamiltonians, which an independent numerical agent assesses using exact diagonalization (ED) or density matrix renormalization group (DMRG) methods.
An independent comparison relates the numerical results to predictions from the target category data.
Verification and numerical feedback guide revisions to constructions and methods, with intermittent human review and guidance.
\textbf{b,} A bilayer spin model proposed by autoTQFT to realize chiral Fibonacci topological order.
Both layers are defined on square lattices.
For the upper layer, we adopted a previously proposed spin-$3/2$ candidate model for Fibonacci $\boxtimes$ anti-semion topological order \cite{Luo2023} (\hyperref[methods:parent-models]{Methods}).
Filled dots denote its sites, and $\mathbf S_i$ is the spin operator at site $i$.
For the lower layer, we adopted a spin-$1/2$ candidate model for $U(1)_2$ semion topological order \cite{Nielsen2013} (\hyperref[methods:parent-models]{Methods}).
Open dots denote its sites, and $\mathbf s_j$ is the spin operator at site $j$.
The coupling strength of the nearest-neighbour Heisenberg exchange in both layers is set to unity and serves as the energy unit.
The enlarged view shows the interlayer coupling between corresponding square plaquettes $p$, whose total spins are coupled by Heisenberg exchange,
$H_{\rm interlayer}=\frac{\lambda}{16}\sum_p(\sum_{i\in p}\mathbf S_i)\cdot(\sum_{j\in p}\mathbf s_j)$.
Each plaquette term contains sixteen pairwise exchanges of equal strength $\lambda/16$.
Darker lines highlight the four exchanges involving one upper-layer spin.
This construction follows an anyon condensation mechanism in which the anti-semion $\bar s$ (purple) and semion $s$ (teal) form a bosonic composite that condenses into the vacuum, leaving the Fibonacci anyon $\tau$ intact (\hyperref[methods:fibonacci-condensation]{Methods}).
The momentum-resolved spectrum is calculated at $\lambda=0.9$ on a $3\times3$ torus, with momenta in units of $2\pi/3$.
Each marker represents a spin multiplet: circles denote singlets and triangles triplets.
The two lowest singlets have a splitting $w\simeq0.015$ and a gap $\Delta\simeq0.089$ to the next excitation, giving $w/\Delta\simeq0.169$.
}
\label{fig:research}
\end{minipage}
\end{figure*}

\section{Results}

\subsection{Advancing the exploration of topological quantum matter with autoTQFT}

In this work, we focus on $(2+1)$-dimensional topological orders and their emergence from microscopic interactions.
Within tensor category theory, the associated anyon theories are described by braided fusion categories, whose simple objects represent anyon types and whose tensor product represents fusion \cite{Kitaev2006,LanKongWen2016}.
Fusion rules $N$ and $F$-symbols describing fusion associativity specify the underlying fusion category, while compatible $R$-symbols describe braiding, as described in the \hyperref[si:fusion-categories]{Supplementary Information} (SI).
Explicit axioms and consistency conditions governing fusion and braiding allow rule-based exact verification of the category data.
These algebraic data also predict low-energy properties that serve as checkable topological signatures and guide the construction of candidate lattice models.
This is of particular importance for building agent systems to advance the exploration: exact verification and numerical assessment provide two forms of reliable feedback for developing and revising candidate constructions and research methods.

In our agentic research system autoTQFT, category research and lattice research are organized into two complementary modules, each implemented as a research loop run by LLM agents under human guidance and supervision (Fig.~\ref{fig:research}a).
After human researchers define the research goals, the agents study the literature and prior results, formulate construction strategies and develop methods for investigating them.
While the bulk anyon theories of $(2+1)$-dimensional topological orders are described by braided fusion categories, category research in autoTQFT focuses on general fusion categories.
Candidate $(N,F)$ data, with $R$-symbols included when braiding is investigated, are checked by an exact verifier, which encodes the relevant category axioms and consistency conditions and operates independently of candidate generation (\hyperref[methods:category-verification]{Methods}).
The system retains verified category data in a structured database for subsequent category research and lattice-model construction.

In lattice research, the model proposer investigates possible microscopic mechanisms for realizing a target topological order with verified category data, subject to any human-specified physical constraints on the local Hilbert space and the form of interactions. 
Unlike the category data, for a general lattice Hamiltonian, there is no universal algorithm to determine whether it realizes topological order in the thermodynamic limit \cite{CubittPerezGarciaWolf2015}.
Reliable numerical assessment within finite computational resources requires selecting suitable calculations and properly interpreting the results case by case.
We therefore designed an independent numerical agent to investigate the low-energy properties of the proposed lattice models using exact diagonalization (ED) for small systems and density matrix renormalization group (DMRG) \cite{White1992} calculations with TeNPy \cite{Hauschild2024} when studies of larger systems are needed (\hyperref[methods:numerical-agent]{Methods}).
The numerical assessment, together with an independent comparison against the predictions of the target topological order, is returned to the model proposer as feedback.

The agents use the resulting feedback to refine existing approaches or explore new constructions and methods, while human researchers review research trajectories and results to guide the direction and priorities of the investigations.
In both category and lattice research, the scientific findings, as well as newly developed methods and tools, are retained within the system for subsequent use and adaptation, allowing the system's research capabilities to evolve through accumulated knowledge and reuse.
These research loops have produced several scientific results, including newly established topological orders and candidate lattice realizations.
A representative physical result is a bilayer spin model designed to realize chiral Fibonacci topological order, whose anyon theory is the simplest to support universal quantum computing by braiding \cite{FreedmanLarsenWang2002}.
The construction is motivated by anyon condensation, and the numerical results provide finite-size evidence for Fibonacci topological order (Fig.~\ref{fig:research}b).
Taken together, these scientific results demonstrate the ability of the agent system to advance the exploration.

\begin{figure*}[p]
\begin{minipage}[c][\textheight][c]{\textwidth}
\centering
\includegraphics[width=\linewidth]{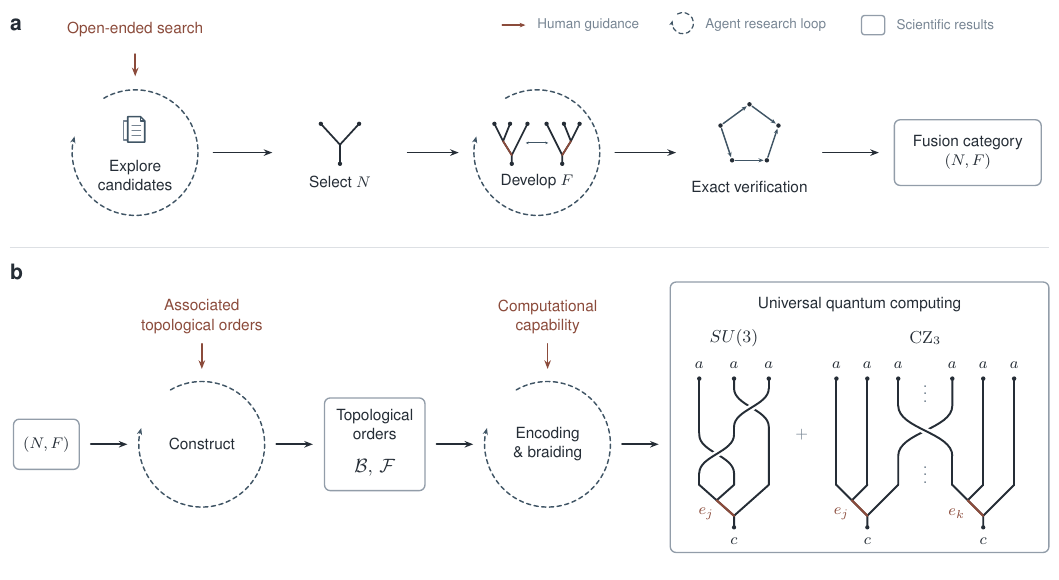}
\caption{\textbf{Agentic research from fusion-category exploration to universal quantum computing.}
\textbf{a,} Open-ended search for fusion categories.
Following a human request for an open-ended search, the agent explores candidate fusion rules and establishes that several admit no categorification.
It then selects an open categorification problem for a previously proposed set of rank-six fusion rules \cite{MengYu2026} (\hyperref[methods:rank-six-category]{Methods}).
The agent recognizes that the four invertible simple objects form the group $\mathbb Z_2\times\mathbb Z_2$ under fusion and uses this structure to simplify the construction of the $F$-symbols.
Iterative construction, verification and revision yield complete candidate data $(N,F)$ that pass independent exact verification of the category axioms and consistency conditions, establishing a fusion category and resolving the selected problem.
The pentagon diagram illustrates one of the consistency conditions checked by the verifier (\hyperref[si:pentagon]{SI}).
\textbf{b,} Associated topological orders and their computational capabilities.
The obtained fusion category does not itself admit braiding.
Following a human request to explore its physical relevance, the agent constructs the bulk anyon theories of associated bosonic and fermionic $(2+1)$-dimensional topological orders, $\mathcal B$ and $\mathcal F$.
In response to a subsequent human request to investigate their computational capabilities, the agent develops the qutrit encoding and braiding constructions shown on the right.
Each qutrit is encoded in the fusion space of three anyons of type $a$ with total fusion outcome $c$.
The three possible fusion outcomes $e_j$ ($j=0,1,2$) of the first two anyons label the logical states $|j\rangle$.
Braiding the three anyons can approximate arbitrary single-qutrit $SU(3)$ gates.
The two fusion trees labelled by $e_j$ and $e_k$ represent the first and second qutrits, respectively.
The crossing between them illustrates one of the exchanges used to approximate the entangling gate $\mathrm{CZ}_3$.
Brown arrows indicate human guidance, dashed arrows indicate iterative agent research and revision, outlined boxes mark scientific results, and black arrows trace the research sequence.
}
\label{fig:category-trajectory}
\end{minipage}
\end{figure*}

\subsection{From category search to universal quantum computing}

In topologically ordered phases, the internal structure of the degenerate ground states is revealed by the non-Abelian geometric phases induced by spatial deformations \cite{Wen1990,KeskiVakkuriWen1993}.
On a torus, this information is captured by the modular data, i.e. the $S$ and $T$ matrices that encode the action of modular transformations on the degenerate ground-state space \cite{Witten1989,Kitaev2006,RowellStongWang2009,Wen2016} (\hyperref[si:modular-data]{SI}).
Systematic searches based on representations of the modular group have advanced the classification of candidate modular data to higher ranks (larger numbers of anyon types) \cite{NgRowellWen2023,AnyonAtlas2026}.
The modular constraints used in these searches cannot be assumed for general fusion categories, which need not admit compatible braiding.
Even when candidate modular data are available, determining whether they admit a compatible tensor category and how to construct it remains a separate task, known as the \emph{categorification} problem.
The required category data must satisfy coupled nonlinear consistency conditions that are generally difficult to solve, especially as the rank and fusion multiplicities (numbers of independent fusion channels) grow.

Fig.~\ref{fig:category-trajectory} illustrates a research trajectory in which an agent constructed a fusion category and investigated its physical relevance.
In an open-ended search, the agent first established that several candidate sets of fusion rules listed in AnyonWiki \cite{AnyonWiki,VercleyenSlingerland2023} admit no categorification.
It then selected a set of rank-six fusion rules with a maximum fusion multiplicity of four from the literature \cite{MengYu2026} as its next research target.
The fusion rules involve four invertible simple objects $1,g,h,gh$ and two non-invertible simple objects $X$ and $Y$ (\hyperref[SI_Eq:rprime4-fusion]{SI}).
The agent recognized that the four invertible simple objects form the group $\mathbb Z_2\times\mathbb Z_2$ under fusion and used this structure to simplify the construction of the $F$-symbols.
After repeated construction and revision, the agent obtained complete $(N,F)$ data that passed independent exact verification, establishing a fusion category and resolving the open categorification problem.

The resulting rank-six fusion category does not admit braiding and therefore does not directly describe the bulk anyon theory of a $(2+1)$-dimensional topologically ordered phase.
Following a human request to investigate its physical relevance, the agent used the Drinfeld centre construction to obtain a bosonic topological order $\mathcal B$ with 26 anyon types (\hyperref[methods:rank-six-category]{Methods}).
The agent also identified an Abelian fermion in $\mathcal B$ and constructed an associated fermionic topological order $\mathcal F$ through fermion condensation \cite{GaiottoKapustin2016,WanWang2017} (\hyperref[si:topological-orders-B-F]{SI}).
This fermionic theory $\mathcal F$ has 16 anyon types, counting the local fermion separately from the vacuum.
The modular data derived for $\mathcal B$ and $\mathcal F$ agree exactly with previously proposed candidates \cite{PalcouxR155,AnyonAtlas2026}.
These constructions therefore establish categorical realizations of the candidates.

We then investigated whether braiding in these two topological orders can support universal quantum computing.
The agent constructed braid operators from the category data and examined their action in different fusion spaces.
Through iterative investigation, the agent identified a three-dimensional fusion space common to $\mathcal B$ and $\mathcal F$, in which three identical anyons of type $a$ fuse to $c$.
In the Drinfeld centre construction, $a$ arises from $X$ and has topological spin $1$, while $c$ arises from $X\oplus Y$ and has topological spin $e^{-2\pi i/3}$ (\hyperref[si:encoding-braiding-qc]{SI}).
Using this three-dimensional fusion space to encode a qutrit (Fig.~\ref{fig:category-trajectory}b), the agent established that braiding the three anyons can approximate any single-qutrit $SU(3)$ gate to arbitrary accuracy.
Extending the analysis to six anyons of type $a$, the agent showed that braiding can also approximate any two-qutrit $SU(9)$ gate (\hyperref[si:two-qutrit-gates]{SI}).
In particular, the entangling gate $\mathrm{CZ}_3$, together with arbitrary single-qutrit gates, enables universal quantum computing by braiding \cite{BrylinskiBrylinski2002}.

From the fusion rules, we further found that $a$ can be obtained by fusing a finite number of identical anyons of any non-Abelian type in either $\mathcal B$ or $\mathcal F$.
We can therefore replace each anyon of type $a$ in Fig.~\ref{fig:category-trajectory}b by a group of identical anyons of the chosen type prepared in a fixed fusion channel with outcome $a$.
Braiding these groups preserves their internal fusion channels and implements the same logical gates as braiding the original anyons of type $a$.
Thus, all 24 non-Abelian anyon types in $\mathcal B$ and all 14 in $\mathcal F$ support the same qutrit encoding for universal quantum computing by braiding (\hyperref[si:grouped-encoding]{SI}).

\begin{figure*}[p]
\begin{minipage}[c][\textheight][c]{\textwidth}
\centering
\includegraphics[width=\linewidth]{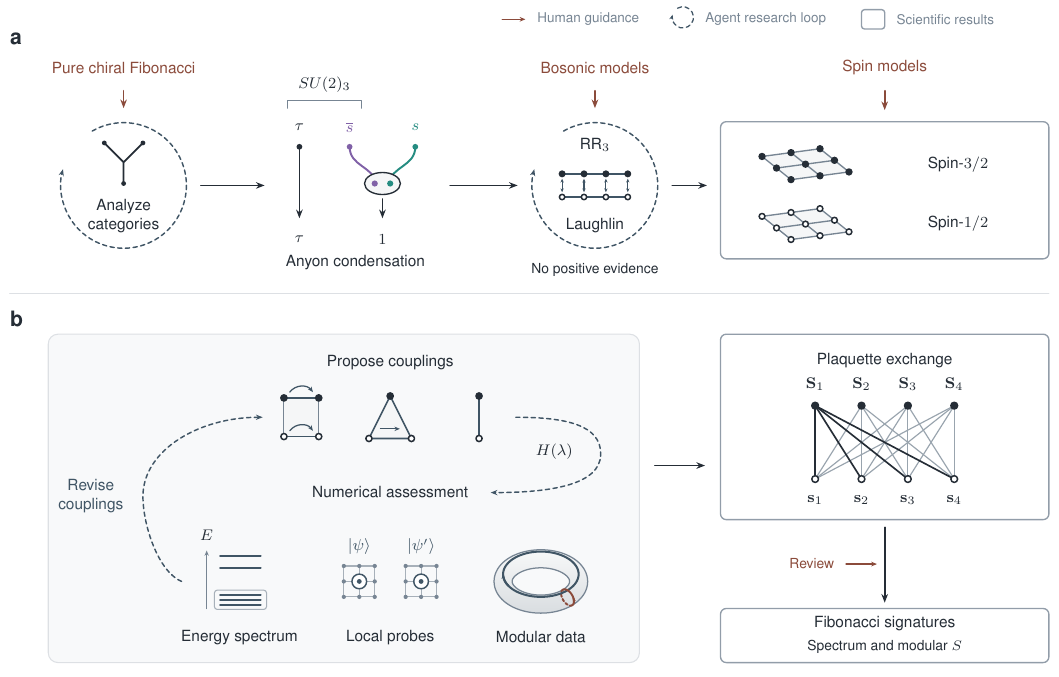}
\caption{\textbf{Agentic research toward a lattice realization of chiral Fibonacci topological order.}
\textbf{a,} Proposal of a condensation mechanism and choice of parent models.
Starting from the human-specified Fibonacci target, the agent investigates the category data and proposes an anyon condensation mechanism.
In the diagram, the anti-semion $\bar s$ and semion $s$ form a bosonic composite that condenses into the vacuum, leaving the Fibonacci anyon $\tau$ (\hyperref[methods:fibonacci-condensation]{Methods}).
Under human guidance, the agent first explores bilayers of bosonic models proposed to realize the $k=3$ Read--Rezayi ($\mathrm{RR}_3$) and Laughlin fractional quantum Hall phases at fillings $\nu=3/2$ and $\nu=1/2$, respectively~\cite{Zhu2014,KapitMueller2010}.
These bilayer studies did not establish numerical support for the target Fibonacci topological order.
Following human guidance to broaden the search, the agent proposes a spin-$3/2$ model~\cite{Luo2023} and a spin-$1/2$ model~\cite{Nielsen2013} as the two parent layers of a spin-bilayer construction (\hyperref[methods:parent-models]{Methods}), while the bosonic search continues in parallel.
Filled and open sites in the coupling and layer sketches distinguish the upper and lower layers.
\textbf{b,} Research loop of proposing interlayer couplings and numerically assessing candidate models.
For the selected spin layers, the model proposer explores interlayer couplings and submits candidate Hamiltonians to the independent numerical agent.
The three sketches illustrate bond chirality, mixed chirality and onsite exchange as examples of interlayer couplings proposed during the research trajectory (\hyperref[si:fibonacci-bilayer]{SI}).
The numerical agent examines whether the low-energy spectrum contains nearly degenerate states separated from higher excitations by a gap.
It evaluates local observables within the candidate ground-state subspace to test local indistinguishability, as illustrated by measurements in the same region of two states.
The agent also attempts to extract modular data to characterize the underlying topological order, although not all extraction attempts are successful.
The resulting numerical assessment guides revisions to the form and strength of the interlayer interactions.
This research loop yields the bilayer spin model with plaquette exchange shown in Fig.~\ref{fig:research}b.
The planar diagram on the right displays all sixteen equally weighted interlayer spin pairs, with darker lines highlighting the partners of one upper-layer spin.
Human researchers review the spectral results and request further modular-data calculations for this candidate.
The low-energy spectrum and extracted modular $S$ matrix provide finite-size numerical evidence consistent with Fibonacci topological order.
Brown arrows indicate human guidance, dashed arrows indicate iterative agent research and revision, outlined boxes mark scientific results, and black arrows trace the research sequence.
}
\label{fig:lattice-trajectory}
\end{minipage}
\end{figure*}

\subsection{Searching lattice realization of chiral non-Abelian topological order}

A target topological order specifies universal low-energy properties of the corresponding phase that can be shared by many different microscopic Hamiltonians.
Category data characterize these properties, but generally do not prescribe how to construct a lattice realization.
Kitaev's quantum-double and Levin--Wen string-net models provide systematic, exactly solvable constructions for broad classes of topological orders \cite{Kitaev2003,LevinWen2005}.
However, these constructions typically involve commuting multi-body projectors as microscopic interactions, and their standard formulations do not realize chiral topological orders \cite{KapustinSpodyneiko2020}.
Aside from direct constructions based on category data, previous studies have explored various physical mechanisms and construction methods for realizing topological order in lattice models. 
These include stabilizing fractional quantum Hall phases through interactions in Chern bands \cite{Neupert2011,sheng2011_FCI,RegnaultBernevig2011}, and developing short-range spin Hamiltonians from parent Hamiltonians of wavefunctions constructed from conformal field theory \cite{MooreRead1991,Nielsen2012,Nielsen2013}.
Nevertheless, these approaches do not generally prescribe a microscopic construction for a specified target under physical constraints on the local Hilbert space and interactions.
Identifying or developing a suitable physical mechanism and constructing a corresponding candidate Hamiltonian remain challenging research tasks.

\begin{figure*}[p]
\begin{minipage}[c][\textheight][c]{\textwidth}
\centering
\includegraphics[width=\linewidth]{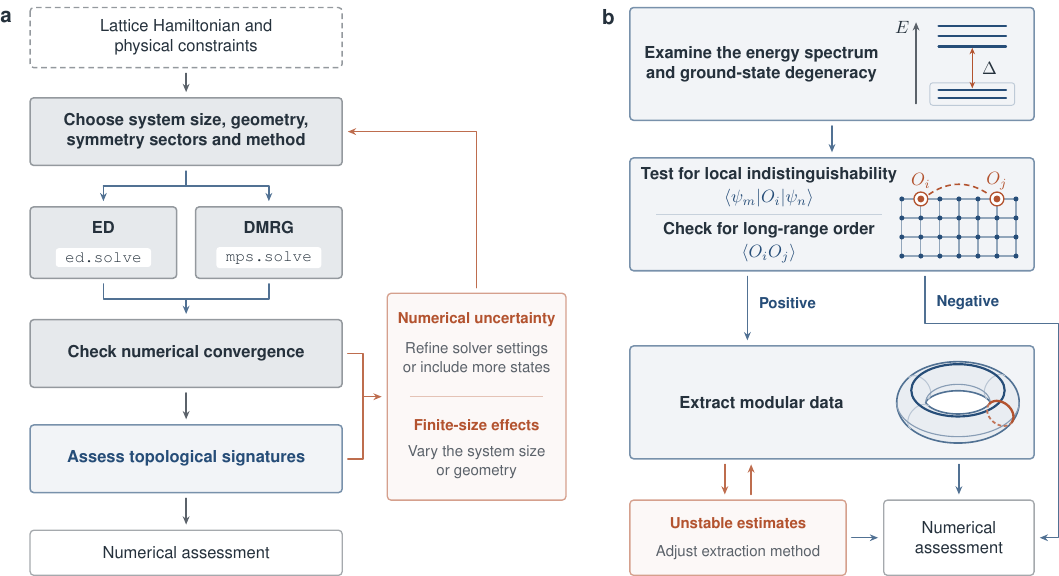}
\caption{\textbf{Numerical workflow and physical interpretation of the results.}
\textbf{a,} The numerical agent chooses between ED and DMRG according to the physical question and computational cost.
At any stage of the assessment, the agent can refine the calculation to reduce numerical uncertainty or vary the system size and geometry to assess finite-size effects (orange arrows).
\textbf{b,}~To assess topological signatures (blue box in \textbf{a}), the agent first looks for nearly degenerate ground states separated from higher levels by a gap $\Delta$.
It tests for local indistinguishability using the matrix elements of $O_i$ between low-energy eigenstates $|\psi_m\rangle$ and $|\psi_n\rangle$.
The two-point correlation function between sites $i$ and $j$ (dashed line) probes long-range order.
If symmetry breaking accounts for the full degeneracy (negative), the agent can report this result directly.
If the states appear locally indistinguishable (positive), the agent can proceed to extract modular data from overlaps between bases of minimally entangled states for different cuts of the torus.
If stable estimates remain unavailable, the agent reports the available results and the remaining uncertainty in the modular data.}
\label{fig:numerical-research}
\end{minipage}
\end{figure*}

The difficulty also extends to assessing whether a proposed lattice Hamiltonian realizes the target topological order.
In autoTQFT, the independent numerical agent plans and adapts its investigations according to the available results and computational cost (\hyperref[methods:numerical-agent]{Methods}, Fig.~\ref{fig:numerical-research}).
Assessment generally begins with the low-energy spectrum, examining whether a nearly degenerate group of states is separated from higher-energy excitations by a gap.
Local observables are then examined to test whether these states are locally indistinguishable, as expected for the ground states of a topologically ordered phase. %
When the states appear locally indistinguishable, the agent can proceed to the more computationally demanding extraction of the modular matrices $S$ and $T$ \cite{Zhang2012MES,Zhu2013,Zhu2014}.
As these matrices encode the emergent anyon statistics, their comparison with predictions from the target category data provides a more specific test of the proposed lattice realization (\hyperref[si:category-to-modular]{SI}).

The search for a lattice realization of chiral Fibonacci topological order illustrates how autoTQFT approaches these challenges (Fig.~\ref{fig:lattice-trajectory}).
The underlying anyon theory is the simplest non-Abelian theory supporting universal quantum computing by braiding \cite{FreedmanLarsenWang2002}.
It contains only two anyon types, the vacuum $1$ and the Fibonacci anyon $\tau$, with the non-trivial fusion rule $\tau\otimes\tau=1\oplus\tau$.
Correspondingly, a microscopic realization on a torus should have two low-energy states that become degenerate ground states in the thermodynamic limit. %
Numerical studies of lattice boson and spin models have found evidence for chiral phases containing Fibonacci anyons, but these phases also contain additional anyon types \cite{Zhu2014,Luo2023}.
Despite its simple anyon structure, constructing a microscopic lattice model that realizes pure chiral Fibonacci topological order remains outstanding.

The research began with a request from human researchers for a lattice realization of chiral Fibonacci topological order (Fig.~\ref{fig:lattice-trajectory}a).
The agent first investigated the algebraic structure of the relevant anyon theories using verified category data from autoTQFT's internal database.
It recognized that the topological order associated with the $SU(2)_3$ Wess--Zumino--Witten conformal field theory factorizes into Fibonacci topological order and an anti-semion theory.
To isolate the pure Fibonacci theory, the agent then proposed to couple the $SU(2)_3$ parent theory to a semion theory, such that the semion and anti-semion form a bosonic composite that can condense into the vacuum, leaving pure chiral Fibonacci topological order \cite{Mong2014,Ebisu2020} (\hyperref[methods:fibonacci-condensation]{Methods}).

To pursue a microscopic realization, the agent first identified the bosonic $k=3$ Read--Rezayi state at filling $\nu=3/2$ \cite{ReadRezayi1999} and the bosonic Laughlin state at $\nu=1/2$ \cite{Laughlin1983} as possible starting points for the $SU(2)_3$ and semion topological orders, respectively.
Using bosonic models selected under human guidance, the agent then explored interlayer couplings intended to induce the proposed condensation, but the numerical evidence did not establish a topologically ordered phase.
Following human guidance to broaden the search, the agent proposed existing short-range spin-$3/2$ and spin-$1/2$ square-lattice models for the two layers of a spin-bilayer construction.
Both models combine short-range Heisenberg exchange with three-spin scalar chirality interactions (\hyperref[methods:parent-models]{Methods}).
The spin-$3/2$ model $H_{SU(2)_3}$ includes frustrated nearest- and next-nearest-neighbour exchange, with previous numerical evidence for a chiral spin liquid carrying Fibonacci $\boxtimes$ anti-semion topological order \cite{Luo2023}.
The spin-$1/2$ model $H_{\rm semion}$ is a short-range truncation of the parent Hamiltonian of a Laughlin-type wavefunction constructed from conformal field theory, with previous numerical evidence for semion topological order \cite{Nielsen2013}.

With the two layer Hamiltonians fixed, the agent investigated interlayer couplings intended to induce the proposed condensation and submitted the resulting candidate Hamiltonians to the independent numerical agent for assessment (Fig.~\ref{fig:lattice-trajectory}b).
Some trial couplings produced closely spaced low-energy states with substantial differences in local bond observables, while others left the low-energy states close to those of the uncoupled layers.
These findings guided changes to both the form and strength of the interlayer interactions (\hyperref[si:fibonacci-bilayer]{SI}).
After repeated investigations and revisions, the agent proposed coupling the total spins of opposing square plaquettes,
\begin{equation}
     H=H_{SU(2)_3}+H_{\rm semion}
     +\frac{\lambda}{16}\sum_p
     \left(\sum_{i\in p}\mathbf S_i\right)\cdot
     \left(\sum_{j\in p}\mathbf s_j\right),
     \label{Eq:fibonacci-spin-bilayer}
\end{equation}
where $\mathbf S_i$ and $\mathbf s_j$ are spin-$3/2$ and spin-$1/2$ operators, respectively, and $p$ labels corresponding elementary square plaquettes in the two layers.
The interlayer coupling on each plaquette takes a simple, $SU(2)$-invariant form, with all sixteen pairwise Heisenberg exchanges carrying the same strength $\lambda/16$ (Fig.~\ref{fig:research}b).

The numerical agent found that the two lowest states on a $3\times3$ torus at $\lambda=1$ were nearly degenerate singlets, clearly separated from higher-energy excitations.
After reviewing these results, human researchers requested further investigation of the modular data.
The agent examined the entanglement structure of this two-state subspace and identified minimally entangled states for two perpendicular cuts of the torus.
Their overlaps yielded a finite-size estimate of the modular $S$ matrix, with a relative difference of $7.5\%$ from the theoretical prediction for the target Fibonacci topological order (\hyperref[si:fibonacci-numerics]{SI}).

Under human guidance, the agent then varied the strength of the interlayer coupling to assess the robustness of these signatures.
Calculations at $\lambda=0.9$ and $0.8$ also identified a nearly degenerate pair of lowest singlet states clearly separated from higher-energy excitations.
For $\lambda=0.9$, the finite-size estimate of the modular $S$ matrix and the target prediction are
\begin{equation}
     S_{\rm num}\simeq
     \begin{pmatrix}
     0.58 & 0.82\\
     0.82 & -0.56
     \end{pmatrix},
     \qquad
     S_{\rm Fib}\simeq
     \begin{pmatrix}
     0.53 & 0.85\\
     0.85 & -0.53
     \end{pmatrix}.
     \label{eq:fibonacci-modular-comparison}
\end{equation}
At both coupling strengths, the relative difference from the target matrix is approximately $5.3\%$, evaluated using the unrounded matrix entries.
The agent also investigated the evolution of the low-energy spectrum towards weaker coupling and its relation to the uncoupled layers (\hyperref[si:fibonacci-numerics]{SI}).
The observation of the same spectral and modular signatures at different values of $\lambda$ supports their robustness and provides finite-size evidence for the proposed spin-bilayer realization.
Such a realization is of particular interest for quantum magnetism, as it would establish a chiral spin liquid with pure Fibonacci topological order emerging from short-range spin interactions.
This trajectory demonstrates how autoTQFT can connect a target topological order to a concrete lattice Hamiltonian through iterative model construction and numerical investigation under human guidance.
Whether the proposed bilayer spin model realizes pure chiral Fibonacci topological order in the thermodynamic limit remains open and requires future study.

\begin{figure*}[p]
\begin{minipage}[c][\textheight][c]{\textwidth}
\centering
\includegraphics[width=\linewidth]{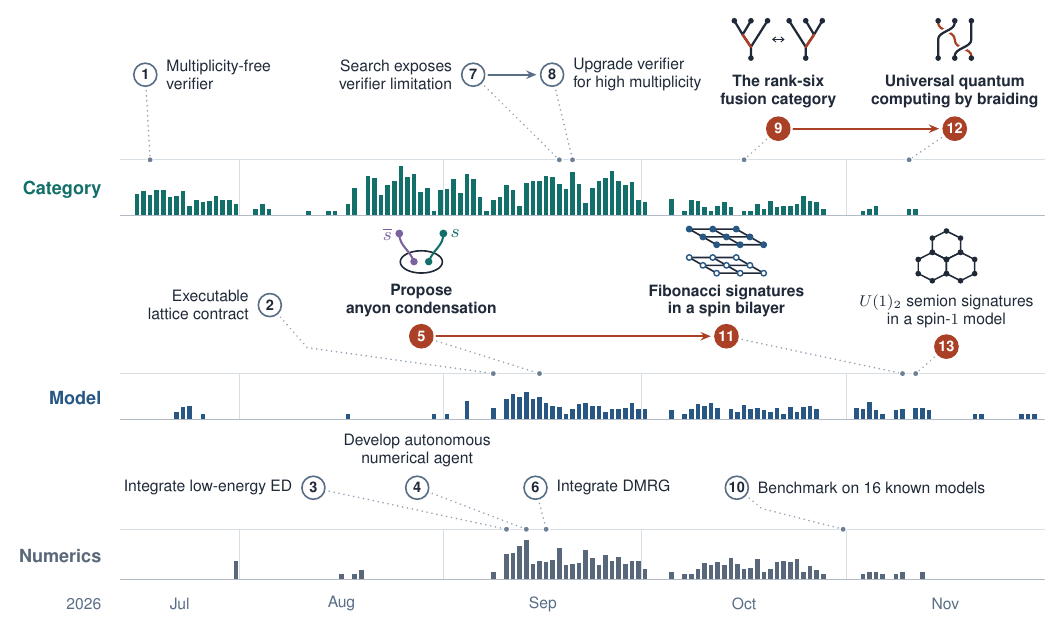}
\caption{\textbf{Research-driven development of autoTQFT.}
Milestones are numbered chronologically, with dotted lines indicating their dates.
An open-ended search for new fusion categories (7) exposed the multiplicity-free restriction of the verifier (1) available to the research agent.
In response, we extended the verifier to accept data with explicit fusion channel indices (8, blue-grey arrow).
The upgraded verifier checked the rank-six category data with a maximum fusion multiplicity of four.
The orange arrows trace continued research under human guidance, leading to the two representative results reported in the main text.
Resolution of the rank-six categorification problem (9) led to the investigation of the associated bosonic and fermionic topological orders and universal quantum computing by braiding (12).
The anyon-condensation proposal (5) led through bosonic and spin-bilayer studies to finite-size Fibonacci signatures in a bilayer spin model (11).
A separate search yielded finite-size $U(1)_2$ semion signatures in a spin-$1$ model (13).
Bar heights are proportional to the square root of the daily number of code commits in each module.}
\label{fig:loop}
\end{minipage}
\end{figure*}

\section{Discussion}

In this work, agentic exploration of topological quantum matter has produced representative scientific results in both category and lattice research.
Problems encountered during these investigations guided the development of tools that the agents could reuse in subsequent studies (Fig.~\ref{fig:loop}).

In category research, we first developed an exact verifier for multiplicity-free fusion categories.
We tested and refined methods for categorifying fusion rules by reproducing known category data from databases such as AnyonWiki and examining the computational cost.
During an open-ended search, the agent repeatedly recovered known families of categories.
To extend the search to fusion rules with higher multiplicities, we enabled the agent to submit data with explicit fusion channel indices for exact verification.
The agent subsequently constructed the rank-six fusion category with a maximum fusion multiplicity of four.
The complete $(N,F)$ data passed exact verification (\hyperref[si:rank-six-category]{SI}).
The subsequent investigation of universal quantum computing led to reusable tools for checking whether a given encoding can be extended to other anyon types.

In lattice research, the model proposer and the numerical agent were developed together as complementary components.
A lattice-model contract provided a shared, machine-readable representation of candidate Hamiltonians for the independent numerical agent to investigate their low-energy properties.
We benchmarked the numerical agent on fourteen previously studied lattice models proposed to realize topologically ordered phases (Tables~\ref{tab:benchmark-models} and~\ref{tab:agent-benchmark}), together with the paramagnetic and ferromagnetic phases of the two-dimensional transverse-field Ising model (\hyperref[si:numerical-benchmark]{SI}).
Human review of the numerical investigations helped identify where the agent needed additional tools to interpret its results.
For example, in a study of hard-core bosons on a honeycomb lattice, a region selected for an entanglement calculation did not wind around the torus as intended.
This prompted us to develop a tool for checking the connectivity and winding of a set of lattice sites.
These investigations produced a range of candidate lattice models, including the Fibonacci bilayer spin model reported above and a spin-$1$ honeycomb model with finite-size signatures of $U(1)_2$ semion topological order (\hyperref[si:numerical-honeycomb]{SI}).

Our results demonstrate that LLM agent research systems can advance the exploration of topological orders and their lattice realizations.
How to increase their autonomy and how far their scientific investigations can progress remain open questions.
The current results suggest that agents can pursue mathematical constructions in category research with relatively little human intervention.
Relatively speaking, the lattice investigations required more human guidance and supervision, particularly in physical interpretation and numerical program development, including the selection and implementation of suitable algorithms.
These observations imply that developing agentic research systems for physics requires infrastructure built with domain expertise and engineering experience.
This made scientists' involvement essential to both system development and the searches conducted here.
Scientists also play a crucial role in interpreting both positive and negative results from agentic research and pursuing further theoretical and experimental investigations based on these findings.
In particular, the candidate lattice models are of interest not only for the finite-size topological signatures identified through numerical investigation, but also for the possibilities they suggest for extending known physical mechanisms to different microscopic settings, such as quantum materials.
It is also important to integrate physical verifiers, such as quantum simulation platforms, into the research loop to provide more efficient feedback than classical numerical calculations and support subsequent searches and system development.
From this perspective, autoTQFT provides concrete starting points for scientists to investigate new physical questions, illustrating how agentic exploration and human insight can work together to advance scientific discovery.

\section{Methods}
\setcounter{equation}{0}
\makeatletter
\renewcommand{\theequation@prefix}{M}%
\makeatother
\renewcommand{\theHequation}{\theequation}

\subsection{Topological orders from a rank-six fusion category}
\label{methods:rank-six-category}

The rank-six fusion category reported in the main text contains four invertible simple objects $\{1,g,h,gh\}$ and two non-invertible simple objects $\{X,Y\}$.
The fusion rules are commutative and determined by the following relations
\begin{equation}
    \begin{gathered}
        g\otimes g\cong h\otimes h\cong 1,\qquad
        g\otimes h\cong h\otimes g\cong gh,\\
        g\otimes X\cong Y,\qquad h\otimes X\cong X,\\
        X\otimes X\cong g\oplus gh\oplus 4X\oplus 4Y.
    \end{gathered}
\end{equation}
The four invertible simple objects form the group $\mathbb Z_2\times\mathbb Z_2$ under fusion.

We used this group structure and its action on $\{X,Y\}$ to organize the pentagon equations into a sequence of nested closed subsystems.
Each pentagon equation imposes a consistency condition on the fusion category data $(N,F)$ for the fusion of four simple objects (\hyperref[si:pentagon]{SI}).
We start with the case in which at most one of the four simple objects is non-invertible.
The corresponding pentagon equations form a closed subsystem involving only scalar $F$-symbols.
At each subsequent step, we obtain a larger closed subsystem by including the pentagon equations in which one more of the four simple objects is non-invertible.
Many of the $F$-symbols in these additional equations are already known from earlier steps, so we can treat them as coefficients and solve for the remaining $F$-symbols.
By repeating this procedure, we obtain a complete set of $F$-symbols satisfying the full system of pentagon equations (\hyperref[si:rank-six-category]{SI}).

The resulting fusion category $\mathcal C$ is non-unitary, and its $F$-symbols lie in $\mathbb Q(w)$ with $w=e^{\pi i/12}$.
By applying the Galois automorphism $w\mapsto w^5$ to every $F$-symbol of $\mathcal C$, we obtained a unitary realization $\mathcal C_{\mathrm u}$ of the same fusion rules (\hyperref[si:topological-orders-B-F]{SI}).
However, neither $\mathcal C$ nor $\mathcal C_{\mathrm u}$ admits a braiding, so neither can directly describe the bulk anyon theory of a $(2+1)$-dimensional topological order.

We therefore consider the Drinfeld centre $Z(\mathcal C_{\mathrm u})$.
Each of its simple objects is specified by an object $z$ of $\mathcal C_{\mathrm u}$ and a choice of \emph{half-braiding}.
Here, $z$ can be a simple object of $\mathcal C_{\mathrm u}$ or a direct sum of several simple objects of $\mathcal C_{\mathrm u}$.
The half-braiding specifies how $z$ is exchanged with all objects of $\mathcal C_{\mathrm u}$ and must be consistent with their fusion.
Inequivalent half-braidings of the same $z$ can give rise to distinct simple objects of the Drinfeld centre.
For two simple objects of the Drinfeld centre with underlying objects $z$ and $z'$, the half-braiding of $z'$ gives the exchange map $z\otimes z'\to z'\otimes z$.
These exchange maps make $Z(\mathcal C_{\mathrm u})$ a braided fusion category.

Since $\mathcal C_{\mathrm u}$ is unitary, $Z(\mathcal C_{\mathrm u})$ is a unitary modular tensor category (UMTC) and thus describes the bulk anyon theory of a $(2+1)$-dimensional bosonic topological order.
In particular, by using the standard tube algebra construction, we found that $Z(\mathcal C_{\mathrm u})$ has 52 anyon types and factorizes as
\begin{equation}
    Z(\mathcal C_{\mathrm u})\simeq\mathcal B\boxtimes U(1)_2,
\end{equation}
where $\mathcal B$ is a prime rank-26 UMTC describing the bosonic topological order reported in the main text and $U(1)_2$ is the semion theory generated by the anyon associated with $g$ (see \hyperref[si:topological-orders-B-F]{SI} for details).

In $\mathcal B$, the anyon associated with $h$ is an Abelian fermion with $h\otimes h\cong 1$ and exchange phase $R_1^{hh}=-1$.
Combining $h$ with a local fermion $\psi$ allows us to construct the associated fermionic topological order $\mathcal F$ through fermion condensation.
We stacked $\mathcal B$ with a topologically trivial fermionic system containing $\psi$ and condensed the bosonic composite $h\otimes\psi$ \cite{WanWang2017}.
Condensation identifies $h$ with $\psi$ and confines all anyon types with non-trivial mutual braiding with $h$.
The 16 deconfined anyon types in $\mathcal F$, including the vacuum and the local fermion as distinct types, inherit their fusion and braiding from $\mathcal B$ (\hyperref[si:topological-orders-B-F]{SI}).

\subsection{Pure chiral Fibonacci topological order from anyon condensation}
\label{methods:fibonacci-condensation}

The $SU(2)_3$ Wess--Zumino--Witten conformal field theory yields trial wavefunctions for a chiral phase with $SU(2)_3$ topological order \cite{QuellaRoy2020}.
Its four anyon types are $1$, $\tau$, $\bar s$ and $\tau\otimes\bar s$, where $\tau$ is a Fibonacci anyon and $\bar s$ is an anti-semion.
The trivial mutual braiding between $\tau$ and $\bar s$ gives the factorization \cite{RowellStongWang2009}
\begin{equation}
    SU(2)_3\simeq\mathrm{Fibonacci}\boxtimes U(1)_{-2}.
    \label{methods:eq:su2-fibonacci-factorization}
\end{equation}
To obtain pure chiral Fibonacci topological order, we consider confining the $U(1)_{-2}$ anti-semion sector through anyon condensation \cite{Mong2014,Ebisu2020}.

In particular, stacking an $SU(2)_3$ layer and a $U(1)_2$ layer gives a composite anyon $b=\bar s\otimes s$, where $s$ is the semion in the additional layer (Fig.~\ref{fig:research}b).
Since $\bar s\otimes\bar s\cong s\otimes s\cong 1$, two copies of the composite $b$ fuse to the vacuum $1$.
The exchange of the two composites is described by
\begin{equation}
    R_1^{bb}=R_1^{\bar s\bar s}R_1^{ss}=(-i)i=1.
\end{equation}
The composite $b$ is thus a boson that can condense into the vacuum.

The stacked bilayer hosts $4\times2=8$ anyon types, obtained by fusing each of the four anyon types in the $SU(2)_3$ layer with each of the two in the $U(1)_2$ layer.
If $b$ condenses into the vacuum, e.g.\ via interlayer coupling, anyons whose mutual braiding with $b$ is non-trivial become confined, and only those with trivial mutual braiding remain deconfined \cite{BaisSlingerland2009,Kong2014}.
Winding either $\bar s$ or $s$ once around $b$ gives the phase $(-i)^2=i^2=-1$, whereas winding the Fibonacci anyon $\tau$ around $b$ gives the phase $1$.
The four anyon types $\bar s$, $s$, $\tau\otimes\bar s$ and $\tau\otimes s$ are thus confined.
Moreover, since $b$ becomes indistinguishable from the vacuum, $\tau\otimes b$ and $\tau$ represent the same anyon type.
The resulting anyon theory is therefore the pure chiral Fibonacci theory, with only the vacuum $1$ and the Fibonacci anyon $\tau$.
In TQFT language, condensing $b=\bar s\otimes s$ in $SU(2)_3\boxtimes U(1)_2$ yields the $(G_2)_1$ Chern--Simons theory \cite{CordovaHsinOhmori2019,GoldmanSohalFradkin2021}.

\subsection{Lattice spin models used as parent phases of anyon condensation}
\label{methods:parent-models}

To construct a bilayer spin model with short-range interactions, we followed the anyon condensation scheme discussed above.
In particular, we selected two square-lattice spin models previously identified as candidates for realizing the $SU(2)_3$ and $U(1)_2$ topological orders.

For the $SU(2)_3$ layer, instead of deriving a parent Hamiltonian from the trial wavefunction and truncating it to short-range interactions, we adopted a spin-$3/2$ model \cite{Luo2023} that combines frustrated Heisenberg exchange with a three-spin scalar chirality interaction.
In units of the nearest-neighbour exchange, its Hamiltonian is
\begin{equation}
\begin{aligned}
  H_{SU(2)_3}={}&\sum_{\langle ij\rangle}
  \mathbf S_i\cdot\mathbf S_j
  +\frac{1}{2}\sum_{\langle\!\langle ij\rangle\!\rangle}
  \mathbf S_i\cdot\mathbf S_j\\
  &+\frac{3}{20}\sum_{(i,j,k) \in \triangle_{\circlearrowright}}
  \mathbf S_i\cdot(\mathbf S_j\times\mathbf S_k),
\end{aligned}
\end{equation}
where $\mathbf S_i$ is the spin-$3/2$ operator at site $i$.
The first two terms describe competing antiferromagnetic Heisenberg interactions between nearest neighbours $\langle ij\rangle$ and next-nearest neighbours $\langle\!\langle ij\rangle\!\rangle$.
The last term is a three-spin scalar chirality interaction that explicitly breaks time-reversal symmetry \cite{Rokhsar1990,FreericksFalicovRokhsar1991,SenChitra1995}.
Each square plaquette contributes four triangles to the sum over $(i,j,k)\in\triangle_{\circlearrowright}$, one for each choice of three corners ordered clockwise.
At these coupling strengths, the counting of low-lying levels in the momentum-resolved entanglement spectrum on a cylinder provides numerical evidence for a chiral spin liquid with $SU(2)_3$ topological order \cite{Luo2023}.

For the $U(1)_2$ layer, we adopted a spin-$1/2$ model previously constructed by truncating the parent Hamiltonian of a trial wavefunction for the Kalmeyer--Laughlin chiral spin liquid \cite{Nielsen2013}.
The trial wavefunction is obtained from the $SU(2)_1$ Wess--Zumino--Witten conformal field theory, whose associated anyon theory is equivalent to the $U(1)_2$ semion theory \cite{Nielsen2012}.
In units of the nearest-neighbour exchange, the Hamiltonian of this model is
\begin{equation}
\begin{aligned}
  H_{\rm semion}={}&\sum_{\langle ij\rangle}
  \mathbf s_i\cdot\mathbf s_j
  + \sum_{(i,j,k) \in \triangle_{\circlearrowright}}
  \mathbf s_i\cdot(\mathbf s_j\times\mathbf s_k),
\end{aligned}
\end{equation}
where $\mathbf s_i$ is the spin-$1/2$ operator at site $i$.
The emergence of the $U(1)_2$ semion theory is supported by the two nearly degenerate ground states observed numerically on the torus, which have large overlaps with the corresponding Kalmeyer--Laughlin trial wavefunctions \cite{Nielsen2013}.

\subsection{Exact verification and physical interpretation of category data}
\label{methods:category-verification}

In autoTQFT, a rule-based verifier checks the complete candidate data $(N,F)$ or $(N,F,R)$ in exact arithmetic, independently of how the agent constructed them.
Using the fusion multiplicities $N_{ab}^c$, the verifier enumerates all independent fusion channels and checks that every required matrix element is specified.
It verifies the fusion rules, the unit and rigidity conditions and the invertibility of the $F$-matrices, and evaluates every pentagon equation.
When the $R$-matrices are given, the verifier also checks their invertibility and evaluates every hexagon equation (\hyperref[si:fusion-categories]{SI}).
The verifier reports missing matrix elements or violated equations so that the agent can revise the data or the construction method.

We benchmarked the verifier on 619 distinct sets of $(N,F)$ or $(N,F,R)$ data from AnyonWiki's catalogue of multiplicity-free fusion categories up to rank seven \cite{AnyonWiki}.
The verifier identified 12 data sets that violated at least one pentagon or hexagon equation.
Independent interval arithmetic calculations on the original decimal coefficients confirmed these violations \cite{AutoTQFT}.
For $R'(4)$, where fusion multiplicities exceed one, the verifier accepted the complete $(N,F)$ data and detected errors when we omitted or altered a single $F$-symbol.

To examine whether the verified category data $(N,F,R)$ describe the bulk anyon theory of a $(2+1)$-dimensional bosonic or fermionic topological order, we developed the \emph{TQFT interpreter} as a reusable tool in autoTQFT.
It checks unitarity and the consistency of the topological spins with fusion and braiding, and then identifies the simple objects that have trivial mutual braiding with every anyon.
These simple objects form the set $\{1\}$ in the bosonic case and $\{1,f\}$ in the fermionic case, where $1$ denotes the vacuum and $f$ is the local fermion with $f\otimes f\cong 1$ and topological spin $\theta_f=-1$.

Once the bulk anyon theory is identified, the interpreter derives physical predictions from the category data.
In particular, it computes the modular matrices $S$ and $T$ in the bosonic case and $\widehat S$ and $\widehat T^2$ in the fermionic case with antiperiodic boundary conditions along both cycles of the torus (\hyperref[si:category-to-modular]{SI}).
The dimension of $S$ or $\widehat S$ gives the ground-state degeneracy on the torus.
The corresponding vacuum matrix element determines the topological entanglement entropy of a disk, $\gamma=-\ln S_{11}$ or $\gamma=-\ln\widehat S_{[1],[1]}$, respectively \cite{KitaevPreskill2006,LevinWen2006,BondersonKnappPatel2017}.
These predictions guide the construction of candidate lattice Hamiltonians and provide a basis for comparison with independent numerical results.

\subsection{Automated numerical agent}
\label{methods:numerical-agent}

In autoTQFT, we designed an independent numerical agent to assess the low-energy properties of a given lattice model, without prior knowledge of the target topological order or its physical predictions.
To standardize the representation of lattice Hamiltonians, we defined a machine-readable \emph{lattice-model contract} that specifies the lattice geometry, local Hilbert spaces, interactions and coupling strengths.
This allows automated consistency checks and reduces ambiguity in how the agents specify and interpret the Hamiltonian.

To enable autonomous numerical investigations, we use an LLM to select the system size, lattice geometry and symmetry sectors according to the physical question and computational cost.
Throughout the investigation, the agent uses the spectra, local observables and modular data to decide which calculations to repeat on larger systems or with different lattice geometries to assess finite-size effects.

For a given system size and geometry, the agent chooses a suitable numerical method and checks whether the low-energy states are well resolved.
It generally starts with ED on small systems and can switch to DMRG when ED becomes too costly.
In iterative ED, it examines the eigenstate residuals and the orthogonality of the computed states.
If either check fails, the agent can repeat the calculation with a different eigensolver.
In DMRG, the agent examines the convergence of energies and observables with increasing bond dimension of the matrix product states.
Since independent optimizations can converge to the same state, the agent checks the overlaps between the resulting states.
With either method, the agent can repeat the calculation from different initial states to assess the sensitivity of the results to initialization.

To identify signatures of topological order, we designed the numerical workflow to begin with the more readily accessible low-energy spectrum and local observables.
In a gapped topological phase, the energy splitting among the ground states on a torus vanishes in the thermodynamic limit, while the excitation gap remains finite.
On a finite torus, the agent therefore looks for a group of low-lying states whose energy splitting is much smaller than the gap $\Delta$ to the next level.

To distinguish topological degeneracy from that arising from conventional spontaneous symmetry breaking, we designed the next step of the numerical workflow to test for local indistinguishability.
In the thermodynamic limit, any local observable has the same expectation value in all normalized superpositions of topologically degenerate ground states.
On a finite torus, the agent evaluates the matrix elements $\langle\psi_m|O_i|\psi_n\rangle$ of a local observable $O_i$ near site $i$ in the basis of the nearly degenerate low-energy eigenstates $\{|\psi_m\rangle\}$, checking whether the diagonal elements are nearly equal and the off-diagonal elements are negligible.
For a candidate order parameter $O_i$, the agent also examines how $\langle O_i O_j\rangle$ varies with the separation between sites $i$ and $j$ to probe long-range order.
If symmetry breaking accounts for the full degeneracy, the agent can already provide negative feedback on the proposed lattice model.

If the nearly degenerate states appear locally indistinguishable, the agent can then proceed to the more computationally demanding extraction of modular data to characterize the underlying topological order.
The modular matrices describe the action of modular transformations in a basis of ground states labelled by different topological sectors (\hyperref[si:modular-data]{SI}).
The low-energy eigenstates obtained numerically are generally superpositions of these basis states.
To recover this basis, the agent partitions the torus into two cylinders and searches for local minima of the entanglement entropy within the low-energy subspace.
Since mixing different sectors contributes to the entanglement entropy between the cylinders, each minimally entangled state (MES) corresponds to a definite topological sector in the thermodynamic limit \cite{Zhang2012MES}.

The agent determines the MES bases for cuts along the two periodic directions $u$ and $v$ of the torus.
Since the modular $s$ transformation maps $(u,v)$ to $(v,-u)$, the overlaps between these two bases give a finite-size estimate of $S$ or $\widehat S$, up to the phases and ordering of the MES \cite{Zhu2013,Zhu2014}.
Overlaps with the MES basis for a third cut along $u+v$ can further constrain the relative phases in $T$ or $\widehat T^2$ \cite{Zhang2015} (\hyperref[si:numerical-modular-data]{SI}).
If the resulting estimates are unstable, the agent can refine the low-energy states or adjust the modular-data extraction method.
Moreover, when feasible, the agent estimates the topological entanglement entropy $\gamma$ of a disk as an independent check of the total quantum dimension.
Since this estimate is sensitive to finite-size effects, we use it only as supporting evidence.

We designed the numerical agent to plan and perform calculations and interpret the results, with minimal human supervision.
To assess its ability to autonomously identify signatures of topological order, we benchmarked the agent on fourteen lattice models previously proposed to realize topologically ordered phases (Table~\ref{tab:benchmark-models}).
Table~\ref{tab:agent-benchmark} summarizes the numerical results obtained by the agent for these models.
We also included the paramagnetic and ferromagnetic phases of the two-dimensional transverse-field Ising model, which do not have intrinsic topological order, in the benchmark set (\hyperref[si:numerical-benchmark]{SI}).

\section*{Data availability}
The data supporting the findings of this study, including the source data underlying the figures, are available in the autoTQFT repository~\cite{AutoTQFT}.

\section*{Code availability}
The autoTQFT source code, calculation scripts and figure-generation scripts are available in the autoTQFT repository~\cite{AutoTQFT}.

\section*{Acknowledgements}
We thank Xiao Wang for discussions and assistance with developing numerical tools.
Q.T.\ thanks Xueda Wen for helpful discussions.

\section*{Author contributions}
Q.T. and J.C. conceived the project and outlined the design of autoTQFT.
Q.T. led the development of autoTQFT, with J.C. contributing to the agent framework and L.H. to numerical tools for lattice models.
Q.T. and J.C. conducted the research on fusion categories, and Q.T. led the work on lattice models.
Q.T., L.H. and W.Z. designed the numerical benchmarks and analysed the results.
N.G. helped structure the paper and design the figures.
All authors discussed the findings and contributed to the manuscript.

\section*{AI use disclosure}
\begin{samepage}
We used large language models from OpenAI, Anthropic, DeepSeek and Google, together with agent tools including OpenAI Codex, Claude Code and DeepSeek Harness.
Their use included system development, literature review, scientific discussion and analysis, preparation of plotting and illustration code, and drafting and revising the manuscript.
The authors reviewed and edited the resulting material and take responsibility for the content of the manuscript.
\par\end{samepage}

\PrintPartBibliography{main}{References}

\onecolumngrid
\clearpage
\makeatletter
\@booleanfalse\raggedcolumn@sw
\makeatother
\flushbottom
\BibliographyPart{si}
\appendix
\renewcommand{\theHequation}{\theequation}
\setcounter{secnumdepth}{2}
\hypersetup{bookmarksnumbered=true}
\makeatletter
\let\@sectioncntformat\@seccntformat
\renewcommand{\@hangfrom@section}[3]{#1#2#3}
\makeatother

{\centering\large\bfseries
    Supplementary Information for \emph{Agentic exploration of topological quantum matter}\par
}
\vspace{20pt}
\supplementaryContents
\vspace{24pt}
\twocolumngrid

\begingroup
\appdef\pdfstringdefPreHook{\let\\\space}%
\renewcommand{\thesubsection}{\thesection\arabic{subsection}}
\makeatletter
\let\p@subsection\@empty
\renewcommand{\@hangfrom@section}[3]{\let\\\break#1#2#3}
\let\@hangfrom@subsection\@hangfrom@section
\makeatother

\setlength{\abovedisplayskip}{8pt plus 2pt minus 6pt}
\setlength{\belowdisplayskip}{\abovedisplayskip}
\addtocontents{toc}{\protect\inSIcontentstrue}
\section{Fusion categories as mathematical description of anyon theories}
\label{si:fusion-categories}

An anyon theory specifies consistent rules for fusion and, in two spatial dimensions, for braiding.
Category theory provides a natural language for describing these processes, as it studies objects through \emph{morphisms}, which generalize the notion of a map between sets. \cite{Kitaev2006,KongZhang2022}
A \emph{tensor category} extends the familiar notion of a tensor product in quantum mechanics from Hilbert spaces and linear maps to objects and morphisms.

Of particular interest here are \emph{fusion categories}, a class of tensor categories with finitely many simple objects up to isomorphism.
In an anyon theory, these simple objects $\{1,a,b,c,\ldots\}$ represent distinct anyon types.
Their tensor products encode the fusion rules
\begin{equation}
    a\otimes b\cong\bigoplus_c N_{ab}^{c}\,c,
\end{equation}
where the non-negative integer $N_{ab}^{c}$, called the \emph{fusion multiplicity}, counts the independent channels through which $a$ and $b$ fuse to $c$.
The maximum fusion multiplicity is $\max_{a,b,c}N_{ab}^{c}$, where $a,b,c$ range over the simple objects.
The \emph{tensor unit} $1$ represents the vacuum and satisfies $1\otimes a\cong a\otimes 1\cong a$ for all $a$.

The fusion of $a$ and $b$ to $c$ is described by morphisms $a\otimes b\to c$, which form the \emph{fusion space}
\begin{equation}
    V_{ab}^{c}=\operatorname{Hom}(a\otimes b,c),
    \qquad \dim V_{ab}^{c}=N_{ab}^{c}.
\end{equation}
Here, $\operatorname{Hom}$ is short for ``homomorphism'', and $\operatorname{Hom}(A,B)$ denotes the set of all morphisms from $A$ to $B$.
In a fusion category, these morphisms form a vector space.
Each basis morphism in $V_{ab}^{c}$ is represented graphically by a \emph{fusion tree},
\begin{equation}
    \FusionVertex\quad\equiv\quad
    f_{ab}^{c,\mu}\colon a\otimes b\longrightarrow c,
\end{equation}
where $\mu=1,\ldots,N_{ab}^{c}$ labels the independent fusion channels at the vertex.
Physically, the lines represent the trajectories of the anyons in spacetime, known as their \emph{world lines}.

For three anyons of types $a$, $b$ and $c$, one may first fuse $a$ with $b$ or $b$ with $c$.
The associativity of fusion is expressed by an isomorphism called the \emph{associator},
\begin{equation}
    \alpha_{a,b,c}\colon (a\otimes b)\otimes c
    \longrightarrow a\otimes(b\otimes c).
\end{equation}
For fixed $a,b,c$ and final fusion outcome $d$, the two fusion orders define two bases of the same fusion space $V_{abc}^{d}$.
The associator relates these bases through an $n\times n$ change-of-basis matrix $F_d^{abc}$, where
\begin{equation}
    n = \dim V_{abc}^{d}
    = \sum_x N_{ab}^{x}N_{xc}^{d}
    = \sum_y N_{bc}^{y}N_{ay}^{d}.
\end{equation}
The matrix elements of $F_d^{abc}$, called the \emph{$F$-symbols}, are defined graphically by
\begin{equation}
      \RightFusionTree\circ\alpha_{a,b,c}
      =\sum_{x,\mu,\nu}
      (F_d^{abc})_{(y,\rho,\sigma),(x,\mu,\nu)}
      \LeftFusionTree 
\end{equation}
Here, $\circ$ denotes the composition of morphisms from right to left.
The labels $x$ and $y$ correspond to the intermediate fusion outcomes of $a\otimes b$ and $b\otimes c$, respectively, while $\mu,\nu,\rho,\sigma$ label the independent fusion channels at the corresponding vertices.

\phantomsection\label{si:pentagon}
For four anyons, the tensor product $a\otimes b\otimes c\otimes d$ can be grouped in five different ways, as illustrated by the fusion trees in the diagram below.
Each arrow represents a change of basis determined by the $F$-symbols associated with the relevant part of the fusion tree.
The upper and lower paths connect the same initial and final fusion trees through different intermediate fusion bases.
For fusion to be consistent, both paths must yield the same overall transformation.
This consistency condition is known as the \emph{pentagon equation}
\begin{equation*}
    \FusionPentagon,
\end{equation*}
which guarantees that different sequences of changes of fusion basis between the same two fusion trees yield the same transformation for any number of anyons.
Complete $(N,F)$ data satisfying the pentagon equation and the remaining category axioms determine a fusion category.

In two spatial dimensions, anyons also support braiding, which is essential for topological quantum computing.
When two anyons exchange positions, their world lines form a braid.
Although clockwise and counterclockwise exchanges lead to the same final arrangement, the corresponding braids are topologically distinct and can induce different transformations of the quantum state \cite{Nayak2008}.
For non-Abelian anyons, braiding can induce non-commuting unitary transformations on the fusion space \cite{Kitaev2003}.

The exchange of two anyons of types $a$ and $b$ is represented by an isomorphism
\begin{equation}
    \beta_{a,b}\colon a\otimes b\longrightarrow b\otimes a.
\end{equation}
Exchanging $a$ and $b$ can mix only fusion channels with the same outcome $c$.
For each allowed $c$, the exchange induces a map $V_{ba}^{c}\to V_{ab}^{c}$ that sends $f_{ba}^{c,\nu}$ to $f_{ba}^{c,\nu}\circ\beta_{a,b}$.
Since the exchange is invertible, $N_{ab}^{c}=N_{ba}^{c}$.
In the chosen fusion bases, this map is represented by an $N_{ab}^{c}\times N_{ab}^{c}$ matrix $R_c^{ab}$.
Expanding the image of $f_{ba}^{c,\nu}$ in the basis $f_{ab}^{c,\mu}$ gives the matrix elements of $R_c^{ab}$, called the \emph{$R$-symbols},
\begin{equation}
    \BraidedFusionVertex
    =\sum_{\mu}(R_c^{ab})_{\nu\mu}\,
    \UnbraidedFusionVertex ,
\end{equation}
where the crossing shown on the left fixes the direction of exchange for $\beta_{a,b}$.
Because the fusion rules give a complete decomposition of $a\otimes b$, the $R$-symbols for all allowed fusion outcomes $c$ together determine the exchange $\beta_{a,b}$.

For three anyons, one may exchange $a$ first with $b$ and then with $c$, or exchange $a$ with $b\otimes c$ as a whole.
These two processes are illustrated by the upper and lower paths in the diagram below, respectively.
For fusion and braiding to be compatible, both paths must yield the same overall transformation.
Imposing this consistency condition for both directions of exchange gives the two \emph{hexagon equations} relating the $F$- and $R$-symbols.
\begin{equation*}
    \BraidingHexagon
\end{equation*}
The two directions of exchange are represented by $R_c^+(a,b)=R_c^{ab}$ and $R_c^-(a,b)=(R_c^{ba})^{-1}$, with the same sign used throughout each equation.
With compatible $R$-symbols, the complete data $(N,F,R)$ determine a \emph{braided fusion category}.
Note that not every fusion category admits a braiding.

In a $(2+1)$-dimensional topological order, one may probe a bulk excitation of type $a$ by winding an anyon $b$ once around it, as shown on the left of the diagram below.
This process, known as mutual braiding, corresponds to the double exchange $\beta_{b,a}\circ\beta_{a,b}$ shown by the world lines on the right.
\begin{equation*}
    \MutualBraiding
\end{equation*}
A bulk excitation has trivial mutual braiding with every anyon if and only if it is local.

In a \emph{bosonic topological order}, all local excitations belong to the vacuum sector $1$.
The braiding is therefore \emph{non-degenerate} in the sense that each anyon $a\ne 1$ has non-trivial mutual braiding with at least one anyon $b$.
The bulk anyon theory of a $(2+1)$-dimensional bosonic topological order is fully characterized by a \emph{unitary modular tensor category} (UMTC), defined as a braided fusion category that is unitary and has non-degenerate mutual braiding \cite{MooreSeiberg1990,Turaev1992}.

In a \emph{fermionic topological order}, the vacuum is no longer uniquely identified by mutual braiding.
This is because, for fermionic theories, local excitations of even and odd fermion parity belong to distinct sectors, represented by the vacuum $1$ and the local fermion $f$, respectively.
Two local fermions fuse to the vacuum, $f\otimes f\cong 1$, and their exchange gives a phase $R_1^{ff}=-1$.
The bulk anyon theory of a fermionic topological order is fully characterized by a \emph{super-modular category}, defined as a unitary braided fusion category in which only the simple objects $1$ and $f$ have trivial mutual braiding with every anyon \cite{LanKongWen2016,Bruillard2017}.

\section{Modular data as topological invariants of a TQFT on the torus}
\label{si:modular-data}

\subsection{Ground states on the torus\\and anyon excitations}

A fundamental feature of topological phases of matter is that the ground-state degeneracy can depend on the topology of the spatial manifold \cite{Wen1989}.
In $(2+1)$ dimensions, the associated TQFT relates the non-Abelian geometric phases acquired by these ground states under adiabatic spatial deformations to the non-trivial statistics of bulk anyon excitations \cite{Witten1989,Wen1990,KeskiVakkuriWen1993}.
To see how this connection arises, we consider the path integral formulation of the theory on the torus.
\begin{equation*}
    \TorusPathIntegral
\end{equation*}

As shown in the left panel above, we take the three-dimensional spacetime to be a solid torus $D^2\times S^1$, with the physical system defined on its surface $T^2$.
We choose two cycles $u$ and $v$ along $\partial D^2$ and $S^1$, respectively, and use their periodic parameters $x$ and $y$ to define a coordinate system on $T^2$.
The Euclidean time $t_{\rm E}$ is given by the radial coordinate of the disk $D^2$ shown in the right panel.
Each equal-time slice at $t_{\rm E}>0$ is itself a torus, and the path integral over the region it encloses defines a state on that slice.
With no anyon world lines inserted, the path integral over the entire solid torus gives the reference ground state $|1\rangle_{u,v}$ on the final slice $T^2$.
As we show below, this reference ground state corresponds to the vacuum $1$ of the anyon theory.

More generally, for each anyon type $a$, we obtain the corresponding state $|a\rangle_{u,v}$ by inserting its world line along the loop $C$ at $t_{\rm E}=0$, as shown in the left panel below.
\begin{equation*}
    \TorusGroundStates
\end{equation*}
To see the physical meaning of this insertion, consider the process shown in the right panel.
Starting from the reference ground state $|1\rangle_{u,v}$, we create an anyon of type $a$ and its antiparticle from the vacuum.
Let $a$ wind once around the cycle $v$ while its antiparticle remains fixed.
When the two fuse back to the vacuum, their world lines form a non-contractible loop in the solid torus.
This loop can be continuously deformed into $C$ shown on the left without changing the path integral.

Although no excitations remain on the torus, we can probe the resulting state $|a\rangle_{u,v}$ by winding an anyon $b$ once around the cycle $u$.
Since $u$ encircles $C$ once, the winding amplitude depends on the mutual braiding of $a$ and $b$.
In the reference ground state, no world line passes through the disk $D^2$ enclosed by $u$, so the winding amplitude of any $b$ is the same as for the vacuum $a=1$.
In a bosonic topological order, braiding is non-degenerate, so for each $a\ne 1$ we can choose $b$ to distinguish $|a\rangle_{u,v}$ from the reference ground state $|1\rangle_{u,v}$.
The states $|a\rangle_{u,v}$, one for each anyon type including the vacuum $1$, form an orthonormal basis of the degenerate ground states.
As a consequence, the ground-state degeneracy on the torus equals the number of anyon types in the topological theory.

\subsection{Modular transformations and anyon statistics}

The ground states labelled by different anyon types can be connected by adiabatic spatial deformations that change the cycles $u$ and $v$ used to construct this basis.
On the torus, such transformations are fully described by the \emph{modular group} $\mathrm{SL}(2,\mathbb Z)$, generated by the two transformations
\begin{equation}
    \begin{aligned}
        s\colon\quad &u\mapsto v, &&v\mapsto -u,\\
        t\colon\quad &u\mapsto u, &&v\mapsto v+u.
    \end{aligned}
    \label{SI_Eq:modular-transformations}
\end{equation}
Let $L_u$ and $L_v$ denote the circumferences of the torus along the cycles $u$ and $v$, respectively, and $\varphi$ the angle between the two periodic directions.
Introducing the \emph{modular parameter} $\tau=(L_v/L_u)e^{i\varphi}$ recovers the familiar forms $s\colon\tau\mapsto-1/\tau$ and $t\colon\tau\mapsto\tau+1$.

In the basis $\{|a\rangle_{u,v}\}$ of degenerate ground states, the action of the modular $s$ and $t$ transformations on $|b\rangle_{u,v}$ is given by \cite{Witten1989,Wen1990,KeskiVakkuriWen1993}
\begin{equation}
    \begin{aligned}
        s\colon\quad |b\rangle_{u,v}
        &\mapsto |b\rangle_{v,-u}
        = \sum_a S_{ab}\,|a\rangle_{u,v},\\
        t\colon\quad |b\rangle_{u,v}
        &\mapsto |b\rangle_{u,v+u}
        = \sum_a T_{ab}\,|a\rangle_{u,v}.
    \end{aligned}
    \label{SI_Eq:modular-action}
\end{equation}
These expansions define the \emph{modular matrices} $S$ and $T$, whose elements $S_{ab}$ and $T_{ab}$ are the overlaps of $|a\rangle_{u,v}$ with $|b\rangle_{v,-u}$ and $|b\rangle_{u,v+u}$, respectively.
Since $S$ and $T$ generate a \emph{projective representation} of $\mathrm{SL}(2,\mathbb Z)$, each matrix is defined up to an overall $U(1)$ phase.
A common convention, adopted here, is to fix the phase of $S$ by requiring $S_{11}>0$ and that of $T$ by setting $T_{11}=1$.

From another perspective, the $S$ and $T$ matrices, known as the \emph{modular data} of the TQFT, are topological invariants that encode the non-Abelian geometric phases induced by adiabatic spatial deformations of the torus.
In particular, $S$ encodes the mutual braiding and quantum dimensions of the anyons, while $T$ gives their topological spins.

To see this, let us start with the path integral representation of the ordinary inner product ${}_{u,v}\langle a|b\rangle_{u,v}=\delta_{ab}$.
Here, the torus $T^2$ on which the physical system is defined serves as the common boundary of the two solid tori representing the ket and the bra.
\begin{equation*}
    \TorusKetAndBra
\end{equation*}
The diagram above shows a cross section at fixed $y$, where the two solid tori meet along the circle $u$.
As indicated by the direction of Euclidean time, the regions inside and outside $u$ correspond to the path integrals for the ket and the bra, respectively.
The plane on the left, together with the point at infinity, is topologically equivalent to the sphere $S^2$ on the right, with $u$ as its equator.
Since the gluing is the same at every value of the periodic coordinate $y$, the full spacetime is $S^2\times S^1$.
The filled blue and red dots at the poles mark the intersections of $S^2$ with the world lines of $a$ and $b$, respectively.

The dotted arcs in the right panel connect the poles to two points on the equator $u$, marked by open circles.
Extending each arc along the periodic $y$ direction gives an annulus.
One boundary of the annulus is the anyon world line, and the other is a curve on $T^2$ parallel to the cycle $v$.
The two squares below represent $T^2$, with the grey arrows indicating the positive directions of $u$ and $v$.
The blue and red dashed lines show where the annuli in the bra and the ket meet $T^2$, respectively.
\begin{equation*}
    \TorusSTransformation
\end{equation*}
In the left panel, the horizontal line through the two open circles represents the equator $u$ of the sphere shown above.
For the overlap $S_{ab}={}_{u,v}\langle a|b\rangle_{v,-u}$, we apply the modular $s$ transformation to the ket $|b\rangle_{u,v}$ before gluing.
As shown on the right, $s$ maps the red dashed curve from $v$ to $-u$, leaving the blue dashed curve unchanged.
Gluing the two solid tori in this way gives the three-sphere $S^3$ \cite{Witten1989,WangWenYau2019}.

With opposite edges of each square identified, the red dashed lines above represent the circles labelled $v$ and $-u$ in the left and right panels below, respectively.
In the ket, the red annulus at fixed $x$ extends from the cycle $v$ on $T^2$ to the world line of $b$ at the centre of the solid torus.
In the bra, the cycle $u$ bounds the blue disk $D^2$ at fixed $y$.
\begin{equation*}
    \TorusLinkedWorldLines
\end{equation*}
The map $v\mapsto -u$ thus joins the red annulus and the blue disk along the dashed circle on $T^2$.
As shown on the right, this circle lies in the interior of the resulting disk in $S^3$, leaving the world line of $b$ as its only boundary.
The world line of $a$ passes through the disk once at the point marked in blue.

The left panel below shows both world lines in full, together with the torus $T^2$ along which the two solid tori are glued.
\begin{equation*}
    \TorusHopfLink
\end{equation*}
The middle panel shows the \emph{Hopf link} formed by the two world lines in $S^3$ \cite{Witten1989}.
A continuous deformation of the Hopf link gives the configuration shown in the right panel.
The winding of $b$ around $a$ in the grey box corresponds to the inverse of the double exchange $\beta_{b,a}\circ\beta_{a,b}$ defined in Sec.~\ref{si:fusion-categories}.

The lighter curves connect each outgoing world line at the bottom of the box to the corresponding incoming one at the top, in analogy with the contraction of input and output indices in a matrix trace.
The amplitude of the closed diagram, normalized by the vacuum amplitude, defines the \emph{quantum trace} $\Tr_{\mathrm q}$ of the operator.
For the Hopf link, we thus obtain
\begin{equation}
    \frac{S_{ab}}{S_{11}}
    =\Tr_{\mathrm q}\!\left[
    (\beta_{b,a}\circ\beta_{a,b})^{-1}\right],
    \label{SI_Eq:hopf-link}
\end{equation}
where $S_{11}$ is the path integral over $S^3$ with no anyon world lines inserted \cite{Witten1989}.

For $a=1$, the mutual braiding between $a$ and $b$ acts as the identity $\mathrm{id}_b$, and the Hopf link reduces to a single untwisted loop of type $b$.
The amplitude $S_{1b}$ of this loop, normalized by the vacuum amplitude $S_{11}$, defines the \emph{quantum dimension} of $b$ \cite{Witten1989,Kitaev2006},
\begin{equation}
    d_b=\Tr_{\mathrm q}(\mathrm{id}_b)=\frac{S_{1b}}{S_{11}},
    \label{SI_Eq:quantum-dimension-loop}
\end{equation}
which characterizes the internal degrees of freedom of anyons of type $b$ \cite{Wen2016}.

By Eq.~\eqref{SI_Eq:modular-action}, the entries in the vacuum row of $S$ are the overlaps $S_{1b}={}_{u,v}\langle 1|b\rangle_{v,-u}$.
Since the states $|b\rangle_{v,-u}$ form an orthonormal basis of the degenerate ground states, the normalization of the reference ground state $|1\rangle_{u,v}$ gives
\begin{equation*}
    1=\sum_b \bigl|{}_{u,v}\langle 1|b\rangle_{v,-u}\bigr|^2
     =\sum_b |S_{1b}|^2=S_{11}^2\sum_b d_b^2.
\end{equation*}
With the convention $S_{11}>0$, we thus obtain $S_{11}=1/\mathcal D$, where $\mathcal D=\sqrt{\sum_b d_b^2}$ is the \emph{total quantum dimension}.
It follows from the Verlinde formula \cite{Verlinde1988} that the total quantum dimension $\mathcal D$ governs the asymptotic growth of the ground-state degeneracy $G_g$ with the genus $g$ of the spatial manifold,
\begin{equation}
    \lim_{g\to\infty}\frac{G_{g+1}}{G_g}=\mathcal D^2.
\end{equation}

The full $S$ matrix further determines the fusion rules through the Verlinde formula \cite{Kitaev2006},
\begin{equation}
    N_{ab}^{c}=\sum_x\frac{S_{ax}S_{bx}S_{cx}^{*}}{S_{1x}}.
    \label{SI_Eq:verlinde}
\end{equation}

Under the modular $t$ transformation, the cycle $v$ acquires an additional winding around the cycle $u$.
In the solid torus representing $|b\rangle_{u,v}$, each cross section at fixed $y$ is a disk $D^2$ bounded by $u$.
This winding can thus be realized by rotating the disk through $2\pi$ as $y$ varies over one period.
Since the rotation leaves the centre of each disk fixed, the world line of $b$ along $C$ remains in place.
If we represent this world line by a narrow ribbon, the rotation gives the ribbon one full twist, as shown below \cite{Witten1989,Wen2016}.
\begin{equation*}
    \TorusRibbonTwist
\end{equation*}
This twist corresponds to a $2\pi$ rotation of the anyon and changes only the phase of $|b\rangle_{u,v}$, so $T$ is diagonal in this basis.
The phase acquired relative to the reference state $|1\rangle_{u,v}$ is the \emph{topological spin} of anyon $b$ \cite{Witten1989,Kitaev2006},
\begin{equation}
    \theta_b=\frac{T_{bb}}{T_{11}}.
    \label{SI_Eq:topological-spin}
\end{equation}

\subsection{Derivation of modular data from category data}
\label{si:category-to-modular}

We now show how the modular data can be derived from the category data $(N,F,R)$ of the underlying anyon theory.
Recall that the $R$-matrices completely describe the exchange of two anyons.
We can therefore use them to evaluate the amplitude of the Hopf link for the modular $S$ matrix and that of the twisted loop for the modular $T$ matrix.

For the modular $S$ matrix, we consider the double exchange $\beta_{b,a}\circ\beta_{a,b}$, whose inverse appears in Eq.~\eqref{SI_Eq:hopf-link}.
Since braiding is unitary, the quantum trace of this double exchange is $S_{ab}^*/S_{11}$.
For a given fusion outcome $c$, the first exchange is represented by $R_c^{ab}$ and the second by $R_c^{ba}$.
Tracing over the $N_{ab}^c$ fusion channels leaves a world line of type $c$ with coefficient $\Tr(R_c^{ab}R_c^{ba})$.
Closing this line gives an untwisted loop with normalized amplitude $d_c$ by Eq.~\eqref{SI_Eq:quantum-dimension-loop}.
Summing over all fusion outcomes and using $S_{11}=1/\mathcal D$, we obtain \cite{Kitaev2006}
\begin{equation}
    S_{ab}^{*}
    =\frac{1}{\mathcal D}\Tr_{\mathrm q}\!\left(\beta_{b,a}\circ\beta_{a,b}\right)
    =\frac{1}{\mathcal D}\sum_c d_c
    \Tr\!\left(R_c^{ab}R_c^{ba}\right).
    \label{SI_Eq:anyon-mutual-braiding}
\end{equation}

For the modular $T$ matrix, we consider a single exchange $\beta_{b,b}$ of two identical anyons of type $b$.
Closing their world lines gives a single loop with one full twist.
Since the twist multiplies the amplitude $d_b$ of the untwisted loop by $\theta_b$, the quantum trace of this exchange is $d_b\theta_b$.
Evaluating this trace in the same way as for the double exchange gives \cite{Kitaev2006}
\begin{equation}
    \theta_b=\frac{1}{d_b}\Tr_{\mathrm q}\!\left(\beta_{b,b}\right)
    =\frac{1}{d_b}\sum_c d_c\Tr R_c^{bb}.
    \label{SI_Eq:anyon-twists}
\end{equation}
With the convention $T_{11}=1$, Eq.~\eqref{SI_Eq:topological-spin} then gives $T_{ab}=\delta_{ab}\theta_b$.

\subsection{Modular data of fermionic topological orders}

So far, we have considered bosonic topological orders, for which the vacuum $1$ represents all local excitations in the underlying anyon theory.
The vacuum is therefore the only sector with trivial mutual braiding with every anyon, a condition equivalent to the invertibility of the modular $S$ matrix \cite{Rehren1990}.
Let us now turn to the fermionic case, where the local fermion $f$ also has trivial mutual braiding with every anyon.
Unlike the vacuum, which has topological spin $\theta_1=1$, the local fermion $f$ has topological spin $\theta_f=-1$.
Fusing an anyon $a$ with $f$ therefore leaves its mutual braiding with anyon $b$ unchanged but reverses the sign of its topological spin \cite{Bruillard2017},
\begin{equation*}
    S_{a\otimes f,b}=S_{ab},\qquad
    \theta_{a\otimes f}=-\theta_a.
\end{equation*}
The rows of $S$ labelled by $a$ and $a\otimes f$ are identical, so the full $S$ matrix is singular.
Recall that the modular $s$ transformation in Eq.~\eqref{SI_Eq:modular-action} relates two orthonormal bases of the degenerate ground states.
Their overlap matrix must be unitary, so the full $S$ matrix, with separate labels for the vacuum $1$ and the local fermion $f$, cannot represent this transformation.

To describe the action of the modular $s$ transformation in a fermionic topological order, we construct a unitary matrix $\widehat S$ from the full $S$ matrix.
We retain one row and one column for each equivalence class $[a]=\{a,a\otimes f\}$, with $[1]=[f]$.
Using the same labels for $T$ would introduce a sign ambiguity, since $a$ and $a\otimes f$ have opposite topological spins.
Squaring $T$ removes this ambiguity and gives a well-defined phase $\theta_a^2$ for each $[a]$.
The modular data for describing a $(2+1)$-dimensional fermionic topological order are then given by the two unitary matrices \cite{Bonderson2013,LanKongWen2016}
\begin{equation}
    \widehat S_{[a],[b]}=\sqrt{2}\,S_{ab},\qquad
    (\widehat T^2)_{[a],[b]}=\delta_{[a],[b]}\theta_b^2.
\end{equation}
Here, the factor $\sqrt{2}$ comes from normalizing the rows, since retaining only one column for each $[b]$ halves the squared norm of each row.
The full $S$ and $T$ matrices of the associated super-modular category are obtained from $(N,F,R)$ using the same quantum traces as in the bosonic case [Eqs.~\eqref{SI_Eq:anyon-mutual-braiding} and~\eqref{SI_Eq:anyon-twists}].
In particular, for a fermionic TQFT on the torus with antiperiodic boundary conditions along both cycles, the matrices $\widehat S$ and $\widehat T^2$ encode the non-Abelian geometric phases acquired by the degenerate ground states under the modular $s$ and $t^2$ transformations, respectively \cite{KeskiVakkuriWen1993,Bonderson2013,Bruillard2017,Bonderson2018}.

\normalsize
\section{Construction of the rank-six fusion category}
\label{si:rank-six-category}

The fusion rules $N$ selected by the agent specify the multiplication in the rank-six fusion ring $R'(4)$, whose categorification was left open in the literature \cite{MengYu2026}.
Among the six simple objects, $1,g,h,gh$ are invertible and form the group $\mathbb Z_2\times\mathbb Z_2$ under fusion, while $X$ and $Y$ are non-invertible.
The fusion rules are given by the following table.
\begin{equation}
    \begin{gathered}
        \begin{array}{c|cccc|cc}
            \otimes & 1  & g  & h  & gh & X & Y \\ \hline
            1       & 1  & g  & h  & gh & X & Y \\
            g       & g  & 1  & gh & h  & Y & X \\
            h       & h  & gh & 1  & g  & X & Y \\
            gh      & gh & h  & g  & 1  & Y & X \\ \hline
            X       & X  & Y  & X  & Y  & A & B \\
            Y       & Y  & X  & Y  & X  & B & A
        \end{array}\\[5pt]
        \begin{aligned}
            A &= g\oplus gh\oplus 4X\oplus 4Y,\\
            B &= 1\oplus h\oplus 4X\oplus 4Y.
        \end{aligned}
    \end{gathered}
    \label{SI_Eq:rprime4-fusion}
\end{equation}

The data $(N,F)$ of a fusion category must satisfy the \hyperref[si:pentagon]{pentagon equation}, which ensures consistency among the different fusion orders of four simple objects.
Each $F$-matrix $F_d^{abc}$ in the pentagon equation relates the two fusion orders of three simple objects $a,b,c$ with final outcome $d$.
We choose the fusion bases so that this matrix is the identity whenever one of the three simple objects is the tensor unit $1$.
For $R'(4)$, the resulting system of coupled nonlinear equations still involves $19257$ unknown $F$-symbols and is difficult to solve directly.
The key to simplifying the construction of the $F$-symbols is to recognize the internal $\mathbb Z_2\times\mathbb Z_2$ group structure of the fusion rules.

To see how this structure helps, let us first consider the pentagon equations in which at most one of the four simple objects being fused is non-invertible ($X$ or $Y$).
It follows from the above table that, in this case, all intermediate and final fusion products are simple objects in $\{1,g,h,gh,X,Y\}$, each with multiplicity one.
The corresponding pentagon equations thus form a closed subsystem involving only scalar $F$-symbols.
In counting the unknown $F$-symbols, we exclude ordered triples $(a,b,c)$ containing the tensor unit $1$.
This leaves $3^3$ triples drawn from $\{g,h,gh\}$ and another $3\times 2\times 3^2$ triples with $X$ or $Y$ in exactly one of the three positions.
Each triple determines a unique outcome $d$ and thus contributes one unknown scalar $F$-symbol, giving a total of 81.

Let us take the pentagon equation for the fusion of $h,X,h,h$ to $X$ as an example.
Using the fusion rules $h\otimes h\cong 1$ and $h\otimes X\cong X\otimes h\cong X$, we obtain
\begin{equation*}
    F_X^{Xhh}\,F_X^{hX1}
    = (F_X^{hXh})^2\,F_X^{Xhh}.
\end{equation*}
Cancelling the non-zero factor $F_X^{Xhh}$ gives $(F_X^{hXh})^2=F_X^{hX1}$.
Here, $F_X^{hX1}$ relates the two fusion orders $(h\otimes X)\otimes 1$ and $h\otimes(X\otimes 1)$.
Since fusion with the tensor unit $1$ acts as the identity in the chosen bases, both orders reduce to the same fusion map $h\otimes X\to X$.
Thus $F_X^{hX1}=1$, leaving a choice of sign, $F_X^{hXh}=\pm1$.
By applying symbolic elimination to all the pentagon equations in this closed subsystem, we found that the 81 scalar $F$-symbols take values $\pm1$ in the chosen fusion bases and are determined by three independent signs, $F_X^{hXh}$, $F_g^{ggg}$ and $F_Y^{ggY}$.
Each of the $2^3=8$ choices of these signs gives a distinct solution of the closed subsystem.

We next investigated which of these solutions could be extended to satisfy the pentagon equations for the fusion of two invertible and two non-invertible simple objects.
In this case, the new $F$-symbols correspond to $3\times 2^2\times 3=36$ ordered triples $(a,b,c)$ with $X$ or $Y$ in exactly two of the three positions.
For each triple, the fusion rules in the above table give two invertible outcomes and the two non-invertible outcomes $X$ and $Y$.
The corresponding fusion spaces $V_{abc}^d$ have dimension one for the invertible outcomes and dimension four for $d=X,Y$.
This gives two scalar $F$-symbols and two $4\times4$ matrices per triple, for a total of $36\times (2+2\times 4^2)=1224$ $F$-symbols to be determined.
For example, the pentagon equation for the fusion of $h,X,X,h$ to $X$ takes the form
\begin{equation*}
    F_X^{hXX}\,F_X^{XXh}
    = F_X^{hXh}\,F_X^{XXh}\,F_X^{hXX}.
\end{equation*}
The sign of $F_X^{hXh}$ thus determines whether the two $4\times4$ matrices $F_X^{hXX}$ and $F_X^{XXh}$ commute or anticommute.

To construct the $4\times4$ matrices, we adopted an ansatz originally proposed by another agent in our parallel investigation of a different rank-six fusion ring, $R(2,2)$.
Both $R(2,2)$ and $R'(4)$ have an internal $\mathbb Z_2\times\mathbb Z_2$ group structure, and their categorification problems were left open in the same paper \cite{MengYu2026}.
For $R(2,2)$, the corresponding fusion spaces are two-dimensional, and under this ansatz each $F$-matrix permutes the two fusion channels up to phases.
Although we failed to solve the categorification problem for $R(2,2)$, we found a set of permutations and phases satisfying the pentagon equations for the fusion of two invertible and two non-invertible simple objects.
For each $4\times4$ matrix, the agent investigating $R'(4)$ applied the corresponding permutation from $R(2,2)$ separately to the first two and the last two fusion channels.
To determine the phases for $R'(4)$, the agent also reused the code developed in the parallel investigation.

We assigned a separate phase to each of the four fusion channels and allowed both these phases and the new scalar $F$-symbols to take values in $\{1,-1,i,-i\}$.
In the above example, $F_X^{hXX}$ interchanges the two channels within each pair up to phases, while $F_X^{XXh}$ is diagonal.
The pentagon equation then gives
\begin{equation*}
    \begin{aligned}
        (F_X^{XXh})_{22}&=F_X^{hXh}\,(F_X^{XXh})_{11},\\
        (F_X^{XXh})_{44}&=F_X^{hXh}\,(F_X^{XXh})_{33}.
    \end{aligned}
\end{equation*}
Writing the phases as powers of $i$ turns these relations into linear equations for the exponents modulo four.
Applying the same procedure to all pentagon equations for the fusion of two invertible and two non-invertible simple objects gave a linear system, which we solved exactly by symbolic elimination.
For the chosen permutations, the system admits solutions for only four of the eight combinations of the three signs left undetermined by the closed subsystem.
In each case, we retained the undetermined phases as variables in the subsequent calculations.

We then considered the pentagon equations for the fusion of one invertible and three non-invertible simple objects.
These equations involve the remaining $F$-matrices $F_d^{abc}$ with $a,b,c\in\{X,Y\}$.
For each of the $2^3=8$ ordered triples $(a,b,c)$, the fusion rules in the above table give either $4A\oplus4B\oplus2X$ or $4A\oplus4B\oplus2Y$ for $a\otimes b\otimes c$.
The corresponding fusion spaces $V_{abc}^d$ have dimension four for each invertible outcome $d$ and dimensions $32$ and $34$ for the two non-invertible outcomes.
This gives a total of $8\times(4\times4^2+32^2+34^2)=17952$ $F$-symbols to be determined.
Since each product in the pentagon equations contains exactly one of these $F$-matrices, the equations are linear in their entries, with coefficients determined by the phases retained above.

Let us take the fusion of $X,X,X,h$ to $g$ or $X$ as an example.
Fusing the last $X$ with $h$ first leaves three copies of $X$ to fuse to the final outcome.
When $h$ is fused last, the three $X$'s must first fuse to $gh$ or $X$, respectively, since $gh\otimes h\cong g$ and $X\otimes h\cong X$.
For $d\in\{g,gh,X\}$, let $z_d$ denote the entry of $F_d^{XXX}$ for which both fusion trees have intermediate outcome $X$ and use channel $1$ at each vertex.
Since $F_X^{XXh}$ is diagonal, the corresponding pentagon equations give
\begin{equation*}
    \begin{aligned}
        z_g&=(F_X^{XXh})_{11}\,z_{gh},\\
        z_X&=(F_X^{XXh})_{11}\,z_X.
    \end{aligned}
\end{equation*}
For $(F_X^{XXh})_{11}=-1$, as in both families of solutions discussed below, the first equation gives $z_g=-z_{gh}$, while the second forces $z_X=0$.

More generally, each row and column of the $4\times4$ matrices in the permutation ansatz contains a single non-zero entry.
For fixed initial and final fusion trees, the sum over intermediate fusion channels on each side of the pentagon equation thus reduces to a single term.
The resulting relations take the form $z=\omega\,z'$, where $z$ and $z'$ are $F$-symbols to be determined and $\omega$ is a phase.
For the chosen permutations, the $17952$ $F$-symbols fall into 545 sets, with any two $F$-symbols in the same set related by a sequence of these equations.
Within each set, we chose a representative $z$ and expressed every other $F$-symbol as a phase factor times $z$.
An equation of the form $z=\Omega\,z$ can arise directly from a single pentagon equation, as for $z_X$ above, or from a sequence of substitutions.
In the latter case, $\Omega$ is the product of the corresponding phase factors.
If $\Omega\ne1$, all $F$-symbols in the set must vanish.

In each of the matrices $F_X^{XYX}$ and $F_Y^{YXY}$, rigidity requires the entry with intermediate outcome $1$ in both fusion orders to be non-zero.
For the set containing these two entries, all such phases $\Omega$ must therefore equal one, giving additional linear equations for the exponents modulo four.
We solved these equations together with those obtained for the fusion of two invertible and two non-invertible simple objects.
For two choices of signs and phases satisfying these constraints, the $F$-symbols in 264 of the 545 sets were forced to vanish.
We thus obtained two families of solutions to the pentagon equations considered so far, each with 281 independent complex parameters, one for each remaining set.

The remaining pentagon equations for the fusion of four non-invertible simple objects impose nonlinear constraints on these parameters.
For the family with $F_g^{ggg}=-1$, let us take the fusion of four $X$'s as an example.
The relations among the $F$-symbols obtained above allow us to write
\begin{equation*}
    F_1^{XXX}=Q\otimes
    \begin{pmatrix}
        -1 & i\\
         1 & i
    \end{pmatrix},
\end{equation*}
where the four entries of the $2\times2$ matrix $Q$ are among the 281 parameters.
By choosing suitable fusion bases and solving a subset of the pentagon equations symbolically, we obtained $Q^6=I_2/8$, restricting each eigenvalue of $Q$ to one of six possible values.

On one of the resulting branches, $Q$ is diagonal in the chosen fusion bases, with eigenvalues $e^{\pm i\pi/3}/\sqrt{2}$.
Together with the above equations, this choice of fusion bases fixed 25 of the 281 parameters.
Substituting these values into a further subset of the pentagon equations with final outcome $X$ or $Y$ left at most one undetermined parameter in each term.
Solving the resulting linear system reduced the number of undetermined parameters to 32.
The pentagon equations for the fusion of four $X$'s to $1$ gave four additional independent linear relations, leaving 28 complex parameters.

We included additional pentagon equations and used nonlinear least squares to obtain an approximate solution for these 28 parameters.
We fixed two parameters using the remaining freedom in the choice of fusion bases and refined the other 26 by Newton's method with 90-digit arithmetic.
We then used integer relations to identify candidate values for all 28 parameters in $\mathbb Q(w)$, where $w=e^{\pi i/12}$.
We verified by substitution that these values satisfy the enlarged set of equations exactly and used them to reconstruct all the $F$-symbols.
Using exact arithmetic in this field, an independent verifier checked the unit and rigidity conditions, the invertibility of all 400 $F$-matrices and the equality of the two matrix products in every pentagon equation.
The resulting $(N,F)$ data define a fusion category $\mathcal C$, resolving the open categorification problem for $R'(4)$.
For the permutations and code used in the construction, as well as the complete $(N,F)$ data for $R'(4)$, see the autoTQFT GitHub repository \cite{AutoTQFT}.

\section{Topological orders associated with the rank-six fusion category}
\label{si:topological-orders-B-F}

\subsection{Unitary realization of \texorpdfstring{$R'(4)$}{R'(4)} and\\the obstruction to braiding}

To relate the fusion category $\mathcal C$ obtained above to $(2+1)$-dimensional topological orders (Fig.~\ref{fig:category-trajectory}b), we first examined whether it admits a unitary structure.
In a unitary fusion category, the quantum dimensions $d_a$ are positive and satisfy $d_a d_b=\sum_c N_{ab}^c d_c$ \cite{ENO2005}.
For the fusion rules in the above table, the four invertible simple objects have quantum dimension one.
Since $g\otimes X\cong Y$, we have $d_X=d_Y=d$, and the fusion rule for $X\otimes X$ gives $d^2=2+8d$.
The positive solution $d=4+3\sqrt{2}$ gives a global dimension of $\sum_a d_a^2=4+2d^2=72+48\sqrt{2}$.
However, the global dimension of $\mathcal C$ computed from its $F$-symbols is $72-48\sqrt{2}$, ruling out unitarity.

Recall that $w=e^{\pi i/12}$, so that $\sqrt{2}=w^3+w^{-3}$.
The Galois automorphism $w\mapsto w^5$ of $\mathbb Q(w)$ therefore sends $\sqrt{2}$ to $-\sqrt{2}$.
Applying this automorphism to every $F$-symbol of $\mathcal C$ gives a fusion category $\mathcal C_{\mathrm u}$ with the same fusion rules and the required global dimension $72+48\sqrt{2}$.
To establish unitarity, we constructed positive-definite inner products on the fusion spaces $V_{ab}^c$ of $\mathcal C_{\mathrm u}$.
We then verified the duality relations and checked in exact arithmetic that every $F_d^{abc}$ preserves the induced inner product on $V_{abc}^d$.

To determine whether $\mathcal C_{\mathrm u}$ admits braiding, let us first consider the exchange of a fixed object $z$ with an arbitrary object $a$ of $\mathcal C_{\mathrm u}$.
For consistency with fusion, exchanging $z$ with $a\otimes b$ as a whole,
\begin{equation*}
    (a\otimes b)\otimes z
    \longrightarrow
    z\otimes(a\otimes b),
\end{equation*}
must give the same transformation as exchanging $z$ first with $b$ and then with $a$.
This condition can be examined without specifying how $a$ and $b$ are exchanged with each other.
Such a collection of exchange maps $\gamma(a)\colon a\otimes z\to z\otimes a$ is called a \emph{half-braiding} of $z$ \cite{EGNO2015}.
The above consistency condition corresponds to one of the two hexagon equations.
A braiding $\beta$ on $\mathcal C_{\mathrm u}$ would define a half-braiding $\gamma(a)=\beta_{a,z}$ for each fixed $z$.
These half-braidings must also be compatible with the fusion of any two objects $z$ and $z'$.
In particular, exchanging $a$ with $z\otimes z'$ as a whole must give the same transformation as exchanging $a$ first with $z$ and then with $z'$, as required by the other hexagon equation.

Using the $F$-symbols of $\mathcal C_{\mathrm u}$, we found that each of the four invertible simple objects admits a unique half-braiding.
Any braiding on $\mathcal C_{\mathrm u}$ must therefore satisfy $\beta_{g,g}=\gamma_g(g)=i$.
Together with $g\otimes g\cong 1$, this implies that $g$ would generate the $U(1)_2$ semion theory under any braiding on $\mathcal C_{\mathrm u}$.
Since the mutual braiding of $g$ with itself gives the phase $i^2=-1$, the braiding of this semion theory is non-degenerate.
The $U(1)_2$ theory would therefore be a factor of $\mathcal C_{\mathrm u}$, leaving a fusion subcategory of rank three \cite{DGNO2010}.
The fusion rules in Eq.~\eqref{SI_Eq:rprime4-fusion} exclude such a subcategory, since either $X$ or $Y$ generates all six simple objects and $\mathbb Z_2\times\mathbb Z_2$ has no subgroup of order three.
Thus $\mathcal C_{\mathrm u}$ admits no braiding, and neither does $\mathcal C$, since Galois conjugation preserves the hexagon equations.

\subsection{Construction of a braided fusion category via the Drinfeld centre}

We now use half-braidings to construct the \emph{Drinfeld centre} $Z(\mathcal C_{\mathrm u})$ of $\mathcal C_{\mathrm u}$.
Its simple objects are of the form $\alpha=(z_\alpha,\gamma_\alpha)$, where $z_\alpha$ is a simple object or a direct sum of simple objects in $\mathcal C_{\mathrm u}$, and $\gamma_\alpha$ is a choice of half-braiding of $z_\alpha$ consistent with the fusion rules and $F$-symbols of $\mathcal C_{\mathrm u}$.
The braiding of two simple objects $\alpha$ and $\alpha'$ is given by the exchange map $\gamma_{\alpha'}(z_\alpha)\colon z_\alpha\otimes z_{\alpha'}\to z_{\alpha'}\otimes z_\alpha$ \cite{EGNO2015}.
The $F$- and $R$-symbols of $Z(\mathcal C_{\mathrm u})$ satisfy the pentagon and hexagon equations by construction.
Moreover, since $\mathcal C_{\mathrm u}$ is unitary, its Drinfeld centre $Z(\mathcal C_{\mathrm u})$ is a unitary modular tensor category (UMTC) and therefore describes the bulk anyon theory of a bosonic topological order \cite{Muger2003}.

The unique half-braidings of $1,g,h,gh$ give four anyon types in the Drinfeld centre, which we denote by the same labels.
To see how a simple object of $\mathcal C_{\mathrm u}$ can give rise to several anyon types in its Drinfeld centre, let us consider the exchange of $h$ with an anyon of type $\alpha=(X,\gamma_\alpha)$.
Since $h\otimes X\cong X\otimes h\cong X$, the exchange map $\gamma_\alpha(h)$ is represented by a phase $r$.
Exchanging $X$ with two copies of $h$ in turn must give the identity, since $h\otimes h\cong 1$.
In the chosen fusion bases, $F_X^{hXh}=-1$ and $F_X^{hhX}=F_X^{Xhh}=1$, so this consistency condition gives
\begin{equation*}
    -r^2=1,\qquad r=\pm i.
\end{equation*}
Since $\gamma_h(X)=-i$ in the same fusion bases, winding $h$ around $\alpha$ gives the phase $\gamma_h(X)\,\gamma_\alpha(h)=-ir$ and thus distinguishes the two signs of $r$.
The phase $r$ specifies only one of the six exchange maps $\gamma_\alpha(a)$, with $a\in\{1,g,h,gh,X,Y\}$.
Each inequivalent solution of the consistency conditions for all six maps defines a distinct anyon type $\alpha=(X,\gamma_\alpha)$ in the Drinfeld centre.

If $z_\alpha$ contains several copies of the same simple object, a change of basis among these copies gives an equivalent half-braiding.
To determine all inequivalent simple objects $\alpha=(z_\alpha,\gamma_\alpha)$ of the Drinfeld centre, we constructed Ocneanu's \emph{tube algebra}.
For each simple object $a$ of $\mathcal C_{\mathrm u}$, the exchange map $\gamma_\alpha(a)$ has components $a\otimes b\to b'\otimes a$, where $b$ and $b'$ are simple objects appearing in $z_\alpha$.
Taking the direct sum of the spaces of these maps over all simple objects $a,b,b'$ of $\mathcal C_{\mathrm u}$ gives the vector space
\begin{equation}
    \bigoplus_{a,b,b'}\operatorname{Hom}(a\otimes b,b'\otimes a).
\end{equation}
The tube algebra is obtained by equipping this vector space with an associative multiplication defined by the fusion rules and $F$-symbols of $\mathcal C_{\mathrm u}$ \cite{Muger2003}.

The number of anyon types in the Drinfeld centre equals the dimension of the space of \emph{central elements}, i.e. elements that commute with every element of the tube algebra \cite{Muger2003}.
To determine this dimension, let us first consider the terms with $a=1$ in the above direct sum.
Since $1$ is the tensor unit, the maps $1\otimes b\to b'\otimes 1$ reduce to maps $b\to b'$ between simple objects.
These maps vanish for $b'\ne b$ and are scalar multiples of the identity map $\mathrm{id}_b\colon b\to b$ for $b'=b$.

A central element must commute with all six identity maps $\mathrm{id}_b$, one for each $b\in\{1,g,h,gh,X,Y\}$.
For a component $a\otimes b\to b'\otimes a$ with $b'\ne b$, multiplication by $\mathrm{id}_b$ on the right leaves the component unchanged, whereas multiplication on the left gives zero.
Thus, for any $a$, only components of the form $a\otimes b\to b\otimes a$ can be non-zero in a central element.

In the fusion bases, the coefficients of each component $a\otimes b\to b\otimes a$ of a central element are labelled by pairs of fusion channels $a\otimes b\to c$ and $b\otimes a\to c$ with the same outcome $c$.
Among the $6\times6=36$ ordered pairs $(a,b)$, 32 involve at least one invertible simple object and have a unique fusion channel.
For each of the remaining four pairs with $a,b\in\{X,Y\}$, the above fusion table gives four outcomes with multiplicities $1,1,4,4$.
Summing over all ordered pairs and fusion outcomes gives the total number of coefficients
\begin{equation*}
    \sum_{a,b,c} N_{ab}^c N_{ba}^c
    =32+4\times(1^2+1^2+4^2+4^2)=168.
\end{equation*}
We then imposed commutation with all basis elements of the tube algebra and obtained 116 independent linear constraints on the 168 coefficients.
The space of central elements thus has dimension $168-116=52$, giving 52 anyon types in the Drinfeld centre.
We then computed the modular matrices $S$ and $T$ of this rank-52 UMTC from the tube algebra \cite{GrossmanIzumi2022,Muger2003} and derived its fusion rules from $S$ using the Verlinde formula [Eq.~\eqref{SI_Eq:verlinde}].
In particular, we found six inequivalent half-braidings for each of $X$ and $Y$.
For the six anyon types $\alpha=(X,\gamma_\alpha)$, the relation $S_{h\alpha}/S_{1\alpha}=-ir$ gives $r=i$ for four of them and $r=-i$ for the other two.

\subsection{Bosonic and fermionic topological orders from the Drinfeld centre}

In the Drinfeld centre $Z(\mathcal C_{\mathrm u})$, the semion $(g,\gamma_g)$ gives rise to the factorization \cite{DGNO2010}
\begin{equation}
    Z(\mathcal C_{\mathrm u})\simeq\mathcal B\boxtimes U(1)_2,
    \label{SI_Eq:rprime4-centre}
\end{equation}
where $\mathcal B$ consists of the anyon types $\alpha$ with trivial mutual braiding with $g$, i.e. $S_{g\alpha}/S_{1\alpha}=1$.
This condition selects three of the six anyon types associated with $X$ and three of the six associated with $Y$.
Since the semion theory has rank two, the resulting UMTC $\mathcal B$ has rank 26 and describes the bosonic topological order discussed in the main text.

For each $z_\alpha$ listed below, the last two columns give the number of distinct anyon types $\alpha=(z_\alpha,\gamma_\alpha)$ in $Z(\mathcal C_{\mathrm u})$ and $\mathcal B$, respectively.
Here, $d_\alpha$ denotes the quantum dimension of $\alpha$, with $d=d_X=d_Y=4+3\sqrt{2}$.
\begin{center}
    \small
    \setlength{\tabcolsep}{3pt}
    \renewcommand{\arraystretch}{1.2}
    \begin{tabular}{@{}c|c|c|c@{}}
        \multicolumn{2}{@{}c|}{} &
        \multicolumn{2}{c@{}}{Number of anyon types} \\ \cline{3-4}
        $d_\alpha$ & $z_\alpha$ & $Z(\mathcal C_{\mathrm u})$ & $\mathcal B$ \\ \hline
        $1$ & $1$  & 1 & 1 \\
        $1$ & $g$  & 1 & 0 \\
        $1$ & $h$  & 1 & 1 \\
        $1$ & $gh$ & 1 & 0 \\ \hline
        $d$ & $X$ & 6 & 3 \\
        $d$ & $Y$ & 6 & 3 \\ \hline
        $2d$ & $X\oplus Y$ & 16 & 8 \\ \hline
        $1+2d$ & $1\oplus X\oplus Y$  & 2 & 0 \\
        $1+2d$ & $g\oplus X\oplus Y$  & 2 & 2 \\
        $1+2d$ & $h\oplus X\oplus Y$  & 2 & 0 \\
        $1+2d$ & $gh\oplus X\oplus Y$ & 2 & 2 \\ \hline
        $3d$ & $2X\oplus Y$ & 2 & 1 \\
        $3d$ & $X\oplus2Y$ & 2 & 1 \\ \hline
        $1+4d$ & $1\oplus2X\oplus2Y$  & 1 & 1 \\
        $1+4d$ & $g\oplus2X\oplus2Y$  & 1 & 0 \\
        $1+4d$ & $h\oplus2X\oplus2Y$  & 1 & 1 \\
        $1+4d$ & $gh\oplus2X\oplus2Y$ & 1 & 0 \\ \hline
        $2+4d$ & $1\oplus h\oplus2X\oplus2Y$  & 2 & 1 \\
        $2+4d$ & $g\oplus gh\oplus2X\oplus2Y$ & 2 & 1 \\ \hline
        \multicolumn{2}{@{}c|}{Total} & 52 & 26 \\
    \end{tabular}
\end{center}

By Eq.~\eqref{SI_Eq:rprime4-centre}, restricting $\sqrt{2}S$ and $T$ to the 26 anyon types in $\mathcal B$ gives its modular matrices.
These anyon types inherit their fusion rules from the Drinfeld centre (see the autoTQFT GitHub repository \cite{AutoTQFT} for the complete fusion table and half-braiding data of $\mathcal B$).
In the fusion bases of $\mathcal B$, the associators of $\mathcal C_{\mathrm u}$ and the half-braidings reconstructed from the tube algebra \cite{GrossmanIzumi2022} give the $F$- and $R$-matrices, respectively.

As shown in the above table, the only invertible simple objects in $\mathcal B$ are $1$ and $h$.
The fusion rule $h\otimes h\cong 1$ and the exchange phase $R_1^{hh}=-1$ identify $h$ as an Abelian fermion.
The presence of this fermion allows us to construct a fermionic topological order from $\mathcal B$ through fermion condensation \cite{GaiottoKapustin2016}.
We first stacked $\mathcal B$ with a topologically trivial gapped fermionic system containing a local fermion $\psi$.
We then condensed the bosonic composite $b=h\otimes\psi$ \cite{WanWang2017}.
After condensation, $b$ belongs to the vacuum sector, so that fusing with $b$ leaves the anyon type unchanged.
The fermion $h$ is thus identified with the local fermion $\psi$ through
\begin{equation}
    h\otimes b\cong(h\otimes h)\otimes\psi\cong\psi.
\end{equation}

An anyon of type $a$ in $\mathcal B$ remains deconfined after condensation if and only if its mutual braiding with $b$ is trivial \cite{WanWang2017}.
Since $\psi$ is local, winding $a$ around $b$ gives the same phase $\mu_a$ as winding it around $h$.
Using the modular $S$ matrix of $\mathcal B$, we found that $\mu_a=S_{ha}/S_{1a}$ is $+1$ for 16 anyon types and $-1$ for the remaining ten.
Since $\mu_c=\mu_a\mu_{a'}$ whenever $N_{aa'}^c>0$, the two sectors define a $\mathbb Z_2$ grading of the fusion rules of $\mathcal B$.
The 16 deconfined anyon types with $\mu_a=+1$ thus form a fusion subcategory and inherit the $F$- and $R$-symbols of $\mathcal B$.
Within this set, only the vacuum $1$ and the local fermion $h$ have trivial mutual braiding with every anyon.
The 16 types thus form a super-modular category $\mathcal F$ with $\mathcal B$ as a minimal modular extension \cite{LanKongWen2016,Bruillard2017}.

We enumerated all fusion subcategories of $\mathcal B$ by closing sets of simple objects under fusion and duality.
The only proper non-trivial subcategories are $\mathcal F$ and the rank-two subcategory generated by $h$.
Both have degenerate braiding, so $\mathcal B$ has no non-trivial modular factor and is therefore prime.
The absence of a rank-eight subcategory also rules out a decomposition of $\mathcal F$ into a bosonic modular theory and an independent local fermion.

The fusion rules and full $S$ and $T$ matrices of $\mathcal B$ and $\mathcal F$ agree exactly with the candidate data in the Palcoux repository and The Anyon Atlas, respectively \cite{PalcouxR155,AnyonAtlas2026}.
Our constructions thus establish categorical realizations of both candidates.

\section{Encoding and braiding in the topological orders for universal quantum computing}
\label{si:encoding-braiding-qc}

In general, for universal quantum computing with qudits, one needs to realize a universal set of quantum gates.
The problem of constructing such a set of gates can be reduced to realizing arbitrary single-qudit gates and an entangling two-qudit gate \cite{BrylinskiBrylinski2002}.
We therefore first look for a fusion space in which braiding can approximate arbitrary single-qudit gates up to an overall phase, and then investigate whether braiding can also implement an entangling gate between two qudits encoded in this way.

\subsection{Qutrit encoding and\\single-qutrit gates by braiding}
In the bosonic topological order $\mathcal B$, we considered three identical anyons of type $a$, corresponding to the simple object $a=(X,\gamma_a)$ with quantum dimension $4+3\sqrt{2}$ and topological spin $1$.
According to the fusion rules of $\mathcal B$, the three anyons of type $a$ can fuse to 11 distinct anyon types, with the dimensions of the corresponding fusion spaces ranging from one to four.
To encode a qutrit, we chose the three-dimensional fusion space $V_{aaa}^c$ for the outcome $c=(X\oplus Y,\gamma_c)$ with topological spin $e^{-2\pi i/3}$.
The first two anyons can fuse to four different anyon types, but only three of them, denoted by $e_0,e_1,e_2$, can fuse with the third anyon to give $c$.
Since $N_{aa}^{e_j}=N_{e_j a}^c=1$, each intermediate fusion outcome $e_j$ defines one logical state, represented by the fusion tree
\begin{equation}
    |j\rangle=\bigl|((a\,a)_{e_j}\,a)_c\bigr\rangle
    \;\equiv\;\QutritFusionTree,\quad j=0,1,2.
    \label{SI_Eq:qutrit-fusion-tree}
\end{equation}

The same encoding applies to the fermionic topological order $\mathcal F$, since $a$ and all its fusion outcomes belong to $\mathcal F$ and inherit their braiding from $\mathcal B$.
In the fermionic theory, the odd-parity fusion channels would correspond to the final outcome $h\otimes c$, where $h$ is the local fermion.
Since $\dim V_{aaa}^{h\otimes c}=0$, the qutrit has only the three even-parity states given above.
For readout, we assume that we can measure the fusion outcome of the first two anyons.
Since no two of the outcomes $e_0,e_1,e_2$ are related by fusion with $h$, this measurement distinguishes the three logical states in both theories.

Braiding the three anyons preserves their final fusion outcome $c$ and acts unitarily on the encoded qutrit.
We denote by $\sigma_i$ the exchange of the anyons in positions $i$ and $i+1$, and by $\sigma_i^{-1}$ the reverse exchange.
For three anyons, the two elementary exchanges $\sigma_1$ and $\sigma_2$ shown below generate all braids.
\begin{equation*}
    \sigma_1|j\rangle\quad\equiv\quad\QutritFusionTree[1],
    \qquad
    \sigma_2|j\rangle\quad\equiv\quad\QutritFusionTree[2].
\end{equation*}
In the logical basis, exchanging the first two anyons multiplies $|j\rangle$ by the phase $R_{e_j}^{aa}$.
Using the $R$-symbols of $\mathcal B$, we obtain
\begin{equation}
    \sigma_1 = \operatorname{diag}(R_{e_0}^{aa},R_{e_1}^{aa},R_{e_2}^{aa})
    = \operatorname{diag}(w^{21},w^8,w^3),
    \label{SI_Eq:qutrit-sigma1}
\end{equation}
where $w=e^{\pi i/12}$ and $e_1=c$ in this ordering.
The exchange $\sigma_2$ of the last two anyons is represented by the same diagonal matrix in the basis in which they fuse first.
We choose the phases of the normalized logical states $|j\rangle$ so that $\sigma_2$ is symmetric.
Transforming back to the logical basis using $F_c^{aaa}$ then gives
\begin{equation}
    \begin{aligned}
        \sigma_2 &= (F_c^{aaa})^{-1}\,\sigma_1\,F_c^{aaa}\\
                 &= \begin{pmatrix}
                     p_+ w^2 & q_+ w^3 & w^8/\sqrt{2}\\
                     q_+ w^3 & (2-\sqrt{2})w^4 & q_- w^{-3}\\
                     w^8/\sqrt{2} & q_- w^{-3} & p_- w^2
                 \end{pmatrix},
    \end{aligned}
    \label{SI_Eq:qutrit-sigma2}
\end{equation}
where $p_\pm=(\sqrt{2}-1)(\sqrt{3}\pm1)/2$ and $q_\pm=\sqrt{1/2-p_\pm^2}$.

The finite products of $\sigma_1$, $\sigma_2$ and their inverses form a group $G$ of $3\times3$ unitary matrices under matrix multiplication.
Up to an overall phase, any single-qutrit gate is an $SU(3)$ transformation.
We now show that every element of $SU(3)$ can be obtained as the limit of a sequence of matrices in $G$, i.e. that the closure of $G$ contains $SU(3)$.
Larsen, Rowell and Wang studied the corresponding question for $SU(d)$ in a $d$-dimensional unitary representation of the braid group.
For a single qutrit ($d=3$), their result gives the following criterion \cite{LarsenRowellWang2005}.
The closure of $G$ contains $SU(3)$ if
(i) $\sigma_1$ and $\sigma_2$ act irreducibly on $V_{aaa}^c$,
(ii) $\sigma_1$ has three distinct eigenvalues, no two of which differ in phase by $\pi$ and no ordering of which forms a geometric progression, and
(iii) braiding generates infinitely many distinct single-qutrit gates.
Here, two matrices in $G$ that differ only by an overall phase represent the same gate.

For our qutrit encoding, $\sigma_1$ and $\sigma_2$ have no common eigenvector, and $\sigma_1$ has three distinct eigenvalues of unit modulus with angular separations of $5\pi/12$, $\pi/2$ and $11\pi/12$.
Conditions~(i) and~(ii) are thus satisfied.
To verify condition~(iii), we look for a braid whose powers represent distinct single-qutrit gates.
Since $\sigma_1^{24}=\sigma_2^{24}=I_3$, repeating either elementary exchange alone gives only finitely many gates.
We therefore consider the product $U=\sigma_1\sigma_2^{-1}$.
If two distinct powers of $U$ represented the same gate, we would have $U^n=e^{i\phi}I_3$ for some positive integer $n$.
The three eigenvalues of $U$ would then satisfy
\begin{equation*}
    \lambda_1^n=\lambda_2^n=\lambda_3^n=e^{i\phi}.
\end{equation*}
Since $\sigma_1$ and $\sigma_2$ have the same determinant, this would imply $e^{3i\phi}=(\det U)^n=1$.
The three eigenvalues would thus satisfy $\lambda_j^{3n}=1$, as would their algebraic conjugates since the equation has integer coefficients.

Let us now consider the trace of $U$.
From the exchange matrices in Eqs.~\eqref{SI_Eq:qutrit-sigma1} and~\eqref{SI_Eq:qutrit-sigma2}, we obtain
\begin{equation*}
    \Tr U=\lambda_1+\lambda_2+\lambda_3=2-\sqrt{2}.
\end{equation*}
Under the algebraic conjugation $\sqrt{2}\mapsto-\sqrt{2}$, the three eigenvalues would remain roots of unity, and their sum would thus have modulus at most three.
However, the same conjugation sends $\Tr U$ to $2+\sqrt{2}>3$.
The powers of $U$ therefore represent infinitely many distinct single-qutrit gates, establishing condition~(iii).
With all three conditions satisfied, braiding the three anyons can approximate any $SU(3)$ transformation on the encoded qutrit to arbitrary accuracy in both $\mathcal B$ and $\mathcal F$.

\subsection{Two-qutrit gates by braiding}
\label{si:two-qutrit-gates}

We next investigate whether braiding can also implement an entangling gate between two qutrits.
Following the encoding scheme in Eq.~\eqref{SI_Eq:qutrit-fusion-tree}, we use three anyons of type $a=(X,\gamma_a)$ with topological spin $1$ to encode each qutrit.
The fusion tree for the six anyons is shown below.
\begin{equation}
    |j,k;\mu\rangle_t\;\equiv\;\UncrossedTwoQutritTree{e_k}{c}{c}{\mu}
    \label{SI_Eq:two-qutrit-fusion-tree}
\end{equation}
Here, the intermediate fusion outcomes $e_j$ and $e_k$ label the logical states $|j\rangle$ and $|k\rangle$ of the first and second qutrits, respectively.
The three anyons of each qutrit fuse to $c=(X\oplus Y,\gamma_c)$ with topological spin $e^{-2\pi i/3}$.
In the final fusion $c\otimes c\to t$, $t$ labels one of the 12 allowed outcomes and $\mu=1,\ldots,N_{cc}^t$ labels the fusion channel.
For a given $t$, the states $|j,k;\mu\rangle_t$ form a basis of the encoded subspace
\begin{equation}
    \mathcal Q_t=V_{aaa}^c\otimes V_{aaa}^c\otimes V_{cc}^t.
    \label{SI_Eq:two-qutrit-encoding}
\end{equation}
For fixed $j$ and $k$, the states $|j,k;\mu\rangle_t$ all encode the same logical state $|j,k\rangle$.

With only two qutrits, we can fix the total fusion outcome $t$ of the six anyons.
In a system of $m>2$ qutrits, the encoding still fixes $c$ for each triple, but $t$ in Eq.~\eqref{SI_Eq:two-qutrit-fusion-tree} is now an intermediate outcome in the fusion of the $m$ anyons of type $c$.
Consider, for example, three qutrits in the fusion state $|((c\,c)_1\,c)_c\rangle$, in which the first two anyons of type $c$ fuse to the vacuum $1$.
Using $F_c^{ccc}$ to expand this state in the fusion basis corresponding to $(c\,(c\,c)_{t'})_c$, we find non-zero amplitudes for all 12 fusion outcomes $t'$ of the last two qutrits.
If the logical action of a gate on the last two qutrits depends on $t'$, the gate can entangle their logical state with the fusion state of the three anyons of type $c$.

For any two neighbouring qutrits, we therefore look for a braid of their six anyons that approximates the same logical gate for all 12 fusion outcomes $t$ while preserving the fusion state.
In particular, we consider a controlled gate in which the logical state $|j\rangle$ of the first qutrit determines the unitary transformation $U_j$ on the second,
\begin{equation}
    |j,k\rangle\mapsto |j\rangle\otimes U_j|k\rangle
    =\sum_{k'=0}^2 (U_j)_{k'k}\,|j,k'\rangle.
    \label{SI_Eq:controlled-qutrit}
\end{equation}
This gate can entangle the two qutrits if at least two of the transformations $U_j$ differ by more than an overall phase.

\subsubsection*{Exchanging anyons from different qutrits}

To generate entanglement between the two qutrits, one must braid anyons from one qutrit with those from the other.
Here, we consider exchanging the third and fourth anyons, bringing an anyon from the second qutrit next to the two anyons of the first qutrit that fuse to $e_j$.
We then braid the anyons in the first three positions and reverse the initial exchange, as shown below.
\begin{equation}
    \TwoQutritBraid
    \label{SI_Eq:two-qutrit-braid}
\end{equation}
The initial exchange $\sigma_3^{-1}$ preserves the total fusion outcome $t$ of the six anyons.
Since each triple now contains anyons from both qutrits, its fusion outcome is no longer fixed to $c$.
In the original fusion basis, $\sigma_3^{-1}|j,k;\mu\rangle_t$ is a superposition over the fusion outcomes $x$ and $y$ of the first and last three anyons, respectively,
\begin{equation}
    \TwoQutritExpansion
    \label{SI_Eq:two-qutrit-expansion}
\end{equation}
where $b$ labels the fusion outcome of the anyons now in the fourth and fifth positions and $\nu$ labels the fusion channel for $x\otimes y\to t$.
The first two anyons of the first qutrit still fuse to $e_j$, whereas the two anyons that originally fused to $e_k$ in the second qutrit now belong to different triples.
The full fusion space of the six anyons thus takes the form
\begin{equation}
    \mathcal H_t=\bigoplus_{x,y}V_{aaa}^x\otimes V_{aaa}^y\otimes V_{xy}^t,
    \label{SI_Eq:six-anyon-fusion-space}
\end{equation}
with $\mathcal Q_t$ corresponding to $x=y=c$.

For each $(x,y)$, the intermediate braid acts only on $V_{aaa}^x$, the fusion space of the first triple after $\sigma_3^{-1}$.
The two exchanges shown below generate all braids of this triple and preserve its total fusion outcome $x$.
Here, $\sigma_1$ exchanges the two anyons from the first qutrit that fuse to $e_j$, and $\sigma_2$ exchanges one anyon from each qutrit.
\begin{equation*}
    \IntermediateExchanges
\end{equation*}

\subsubsection*{Relative phases generated by the intermediate braid}

At fixed $j$, the exchange $\sigma_1$ alone gives every term in Eq.~\eqref{SI_Eq:two-qutrit-expansion} the same phase $R_{e_j}^{aa}$.
The final exchange $\sigma_3$ would then leave the second qutrit in $|k\rangle$.
The exchange $\sigma_2$ is diagonal in the basis labelled by the fusion outcome $e'$ of the second and third anyons.
In the basis of Eq.~\eqref{SI_Eq:two-qutrit-expansion}, its action depends on $x$ through $F_x^{aaa}$ and can change $e_j$.

We look for an intermediate braid (box in Eq.~\eqref{SI_Eq:two-qutrit-braid}) that combines $\sigma_1$ and $\sigma_2$ to preserve $e_j$ while generating relative phases between terms with different $x$ in Eq.~\eqref{SI_Eq:two-qutrit-expansion},
\begin{equation*}
    \psi_{xyb\nu}\mapsto e^{i\varphi_j(x)}\psi_{xyb\nu}.
\end{equation*}
In this construction, we require the phase $\varphi_j(x)$ to vary with $x$ at fixed $j$ and the resulting phase differences to depend on $j$ in order to realize the desired controlled gate in Eq.~\eqref{SI_Eq:controlled-qutrit}.

We next investigate how the same combination of $\sigma_1$ and $\sigma_2$ acts on the fusion spaces $V_{aaa}^x$ for all 11 possible fusion outcomes $x$.
For $x=c$, we have shown in the previous subsection that braiding can approximate any $U\in SU(3)$ on $V_{aaa}^c$.

Among the other ten fusion outcomes, there is one, $c'=(X\oplus Y,\gamma_{c'})$, that comes from the same direct sum $X\oplus Y$ as $c$ but with an inequivalent half-braiding.
Using the $F$- and $R$-matrices, we found that the exchange matrices $\sigma_1$ and $\sigma_2$ on $V_{aaa}^{c'}$ are the complex conjugates of those on $V_{aaa}^c$ in suitable orthonormal fusion bases.
Any braid approximating $U$ on $V_{aaa}^c$ must therefore also approximate $U^*$ on $V_{aaa}^{c'}$.

For the remaining nine fusion spaces, we examined the dimensions, exchange spectra and invariant subspaces of the corresponding braid representations.
We found that the braid approximating $U$ and $U^*$ can be chosen to approximate the identity on all nine spaces simultaneously.
Thus, for any $U\in SU(3)$ acting on $V_{aaa}^c$, a single braid can approximate
\begin{equation}
    U\oplus U^*\oplus\bigoplus_{x\ne c,c'} I_{V_{aaa}^x}
    \label{SI_Eq:three-anyon-rotation}
\end{equation}
to arbitrary accuracy.

To vary the relative phases while preserving $e_j$, we take $U=\operatorname{diag}(e^{i\phi},e^{-i\phi},1)$.
On each fusion space $V_{aaa}^x$, the transformation in Eq.~\eqref{SI_Eq:three-anyon-rotation} then takes the form $e^{i\phi H_x}$, where
\begin{equation}
    H_x
    =\begin{cases}
        \operatorname{diag}(1,-1,0), & x=c,\\
        \operatorname{diag}(-1,1,0), & x=c',\\
        0, & \text{otherwise}.
    \end{cases}
    \label{SI_Eq:qutrit-rotation}
\end{equation}
Here, the basis states of $V_{aaa}^c$ and $V_{aaa}^{c'}$ are ordered by the fusion outcomes $(e_0,e_1,e_2)$ and $(e_2,c',e_0)$ of the first two anyons, respectively, with $e_1=c$.

In each term of Eq.~\eqref{SI_Eq:two-qutrit-expansion}, $H_x$ acts on the fusion space of the first three anyons after $\sigma_3^{-1}$, two from the first qutrit and one from the second.
On the full fusion space $\mathcal H_t$ in Eq.~\eqref{SI_Eq:six-anyon-fusion-space}, the intermediate braid thus approximates the rotation $e^{i\phi H}$, with
\begin{equation*}
    H=\bigoplus_{x,y} H_x\otimes I_{V_{aaa}^y}\otimes I_{V_{xy}^t}.
\end{equation*}
This rotation preserves the fusion outcomes $x$ and $y$ of the two triples.
Since each $H_x$ is diagonal in the fusion basis, the rotation also preserves $e_j$ and multiplies each term in Eq.~\eqref{SI_Eq:two-qutrit-expansion} by a phase $e^{i\varphi_j(x)}$.
From Eq.~\eqref{SI_Eq:qutrit-rotation}, we obtain
\begin{equation*}
    \varphi_j(x)=
    \begin{cases}
        \phi, & (j,x)=(0,c),\\
        -\phi, & (j,x)=(1,c)\text{ or }(2,c'),\\
        0, & \text{otherwise}.
    \end{cases}
\end{equation*}
Let $x'$ and $y'$ denote the fusion outcomes of the first and last three anyons, respectively, after the final exchange $\sigma_3$.
For each $(x',y')$, the contributions from different $x$ in Eq.~\eqref{SI_Eq:two-qutrit-expansion} interfere with the $j$-dependent relative phases given above.
Within $\mathcal Q_t$, where $x'=y'=c$, the amplitude for the transition $|j,k\rangle\to|j,k'\rangle$ can thus depend on $j$, as required for the controlled gate in Eq.~\eqref{SI_Eq:controlled-qutrit}.
However, the contributions to states with $(x',y')\ne(c,c)$ may no longer cancel, giving rise to leakage out of $\mathcal Q_t$.

\subsubsection*{Suppressing leakage from the encoded subspace}

Combining the intermediate braid with the two exchanges in Eq.~\eqref{SI_Eq:two-qutrit-braid}, we can approximate the rotation
\begin{equation*}
    \sigma_3\,e^{i\phi H}\,\sigma_3^{-1}=e^{\phi K_t}.
\end{equation*}
In an orthonormal basis adapted to the decomposition $\mathcal H_t=\mathcal Q_t\oplus\mathcal Q_t^\perp$, the generator takes the form
\begin{equation}
    K_t=i\sigma_3 H\sigma_3^{-1}=\begin{pmatrix}
        A_t & B_t\\
        -B_t^\dagger & D_t
    \end{pmatrix}.
    \label{SI_Eq:two-qutrit-blocks}
\end{equation}
For an initial state in $\mathcal Q_t$, the blocks $A_t$ and $-B_t^\dagger$ describe transitions with the following fusion outcomes,
\begin{equation*}
    \begin{aligned}
        A_t &\colon (c,c)\longrightarrow(c,c),\\
        (-B_t^\dagger)_{x'y'} &\colon (c,c)\longrightarrow(x',y'),\quad (x',y')\ne(c,c).
    \end{aligned}
\end{equation*}
Since $\sigma_3^{-1}$, $e^{i\phi H}$ and $\sigma_3$ all preserve the fusion outcome $e_j$ of the first two anyons, $A_t$ preserves the logical label $j$ of the first qutrit.
We evaluated $A_t$ using the $F$- and $R$-matrices and independently verified the result in the full fusion space $\mathcal H_t$ defined in Eq.~\eqref{SI_Eq:six-anyon-fusion-space}.
For all 12 fusion outcomes $t$, we found that the matrix elements of $A_t$ connecting different logical states of the second qutrit depend on $j$, as required in our construction of the controlled gate in Eq.~\eqref{SI_Eq:controlled-qutrit}.

To suppress leakage, we aim to cancel the off-diagonal blocks of $K_t$ while leaving $A_t$ unchanged.
Every transition described by $-B_t^\dagger$ changes the fusion outcome of at least one of the two triples.
We therefore look for a braid of three anyons whose phase depends only on their total fusion outcome and distinguishes $c$ from the other ten outcomes.

One such braid is the \emph{full twist} $(\sigma_1\sigma_2)^3$ shown below.
\begin{equation*}
    \ThreeAnyonFullTwist
\end{equation*}
Each pair of world lines crosses twice in the diagram, and all three anyons return to their original positions.
For three anyons of type $a$ fusing to $z$, a full twist gives the phase $\theta_z/\theta_a^3$, independent of the fusion outcome $e$ of the first two anyons \cite{BondersonFullTwist2013}.
Since $\theta_a=1$ in our encoding, this phase is simply the topological spin $\theta_z$.

The topological spins of $c$ and $c'$ are $\omega^{-1}$ and $\omega$, respectively, with $\omega=e^{2\pi i/3}$.
The other nine fusion outcomes have topological spins in $\{1,-1,i,-i\}$.
Four full twists thus give a cube root of unity for every fusion outcome $z$,
\begin{equation*}
    \theta_z^4=\begin{cases}
        \omega^{-1}, & z=c,\\
        \omega, & z=c',\\
        1, & \text{otherwise}.
    \end{cases}
\end{equation*}

Let $W_L=(\sigma_1\sigma_2)^{12}$ and $W_R=(\sigma_4\sigma_5)^{12}$ denote four full twists on the first and last three anyons, respectively.
Recall that for a transition from $\mathcal Q_t$ in Eq.~\eqref{SI_Eq:two-qutrit-blocks}, the ket on the right of $K_t$ has fusion outcomes $(c,c)$ and the bra on the left has outcomes $(x',y')$.
For $W\in\{W_L,W_R\}$, applying $W$ before $\sigma_3^{-1}$ and $W^{-1}$ after $\sigma_3$ in Eq.~\eqref{SI_Eq:two-qutrit-braid} gives the conjugation $K_t\mapsto W^{-1}\,K_t\,W$.
The corresponding matrix element acquires the relative phase $\theta_c^4/\theta_{x'}^4$ for $W_L$ and $\theta_c^4/\theta_{y'}^4$ for $W_R$.

Both conjugations leave $A_t$ unchanged since $x'=y'=c$ for all transitions within $\mathcal Q_t$.
For each matrix element of $-B_t^\dagger$, a single conjugation gives a relative phase of $\omega$ or $\omega^2$ for at least one choice of $W$.
Since $\omega=e^{2\pi i/3}$, the phase factors for conjugation by $I$, $W$ and $W^2$ sum to zero in either case,
\begin{equation*}
    1+\omega+\omega^2=1+\omega^2+\omega^4=0.
\end{equation*}
The conjugate phases for the reverse transition in $B_t$ also sum to zero.
Averaging over the powers of $W_L$ and $W_R$ independently gives
\begin{equation}
    \frac{1}{9}\sum_{p,q=0}^2
    W_L^{-p}W_R^{-q}\,K_t\,W_R^q W_L^p
    =\begin{pmatrix}
        A_t & 0\\
        0 & D'_t
    \end{pmatrix}.
    \label{SI_Eq:two-qutrit-average}
\end{equation}

For a small angle $\delta$, consider the product of the nine conjugates of $e^{\delta K_t/9}$.
By Eq.~\eqref{SI_Eq:two-qutrit-average}, the leakage amplitudes cancel to first order in $\delta$, and the product takes any state $|\psi\rangle\in\mathcal Q_t$ to $e^{\delta A_t}|\psi\rangle+O(\delta^2)$.
Setting $\delta=\phi/n$ and repeating this product $n$ times gives an operator-norm error of order $\phi^2/n$ on $\mathcal Q_t$.
For any fixed $n$, we can approximate each factor to arbitrary accuracy by applying the corresponding twists before the braid in Eq.~\eqref{SI_Eq:two-qutrit-braid} and undoing them afterwards.
A single finite braid can thus approximate $e^{\phi A_t}$ simultaneously for all 12 outcomes $t$ with arbitrarily small error and final leakage.

Although the rotations $e^{\phi A_t}$ preserve the logical label $j$ of the first qutrit, they need not give the same $U_j$ in Eq.~\eqref{SI_Eq:controlled-qutrit} for every $t$.
For the nine outcomes with $N_{cc}^t=1$, the matrix elements of $A_t$ connecting different logical states of the second qutrit vary with $t$ even at fixed $j$.
For the other three outcomes, $A_t$ also mixes the two fusion channels $\mu=1,2$.

\subsubsection*{Approximating arbitrary \texorpdfstring{$SU(9)$}{SU(9)} gates by braiding}

To make the logical operation independent of the fusion state, we combine $e^{\phi A_t}$ with single-qutrit rotations.
We now show that for any $V\in SU(9)$, a single braid can approximate
\begin{equation}
    \bigoplus_t\bigl(V\otimes I_{N_{cc}^t}\bigr)
    \quad\text{on}\quad\bigoplus_t\mathcal Q_t
    \label{SI_Eq:uniform-gate}
\end{equation}
up to a common overall phase.

Since the rotation angle $\phi$ is the same for all 12 fusion outcomes $t$, the construction above gives a single generator $\bigoplus_t A_t$ acting on $\bigoplus_t\mathcal Q_t$.
Each qutrit contributes eight generators of $\mathfrak{su}(3)$, which act identically for all $t$ and $\mu$.
By combining small rotations and their inverses, we can also approximate rotations generated by commutators.

Starting from the 16 single-qutrit generators, we repeatedly took commutators with each of them and with $\bigoplus_t A_t$.
The 16 generators and all the resulting commutators are traceless on each $\mathcal Q_t$.
By Eq.~\eqref{SI_Eq:two-qutrit-encoding}, the dimension $9N_{cc}^t$ of $\mathcal Q_t$ is either 9 or 18.
Since $\dim\mathfrak{su}(d)=d^2-1$, the dimension of the linear span of these traceless matrices is at most
\begin{equation}
    9\times(9^2-1)+3\times(18^2-1)=1689.
    \label{SI_Eq:joint-rank-bound}
\end{equation}
To determine the joint action of the generators for all 12 fusion outcomes, we combined the blocks of each matrix into a single column.
We computed the rank of these columns in the complexified Lie algebra and obtained 1689 both modulo 241 and modulo 433.
Since reduction modulo either prime cannot increase the rank, the dimension attains the upper bound in Eq.~\eqref{SI_Eq:joint-rank-bound}.
The 16 single-qutrit generators and the resulting commutators thus span the full direct sum $\mathfrak{su}(9)^{\oplus 9}\oplus\mathfrak{su}(18)^{\oplus 3}$.

A single braid can therefore approximate independently chosen special unitary transformations on the spaces $\mathcal Q_t$ for all 12 fusion outcomes, with arbitrarily small final leakage \cite{DAlessandro2002}.
Choosing $V$ on each nine-dimensional subspace and $V\otimes I_2$ on each 18-dimensional subspace gives precisely the action in Eq.~\eqref{SI_Eq:uniform-gate}.

In particular, taking $U_j=\operatorname{diag}(1,\omega^j,\omega^{2j})$ in Eq.~\eqref{SI_Eq:controlled-qutrit} gives the controlled-phase gate $\mathrm{CZ}_3\in SU(9)$,
\begin{equation}
    \mathrm{CZ}_3\colon\quad |j,k;\mu\rangle_t\mapsto \omega^{jk}|j,k;\mu\rangle_t.
    \label{SI_Eq:cz3}
\end{equation}
Since $U_0$ and $U_1$ differ by more than an overall phase, this gate can entangle the two qutrits.

In a system of $m$ qutrits, the encoded subspace is the tensor product of $\bigl(V_{aaa}^c\bigr)^{\otimes m}$ and the fusion space of the $m$ anyons of type $c$.
For any pair of neighbouring qutrits, we choose a fusion basis in which the two corresponding anyons of type $c$ fuse first.
At fixed $t$, braiding the six anyons acts only on $\mathcal H_t$ and leaves the rest of the fusion tree unchanged.
Since the gate in Eq.~\eqref{SI_Eq:uniform-gate} preserves arbitrary superpositions over $t$ and $\mu$, it acts as the identity on the fusion space of all $m$ anyons of type $c$ in any fusion basis.

For a circuit of $L$ gates, we choose a braid for each gate with operator-norm error below $\epsilon/L$ on the encoded subspace.
Each target gate preserves this subspace and every braid is unitary on the full fusion space, so the total error is below $\epsilon$ up to an overall phase and the final leakage probability is below $\epsilon^2$.
Together with arbitrary single-qutrit gates, $\mathrm{CZ}_3$ in Eq.~\eqref{SI_Eq:cz3} thus enables universal quantum computing by braiding in both $\mathcal B$ and $\mathcal F$ \cite{BrylinskiBrylinski2002}.
For the derivation of Eq.~\eqref{SI_Eq:three-anyon-rotation} and the exact rank calculation for all 12 fusion outcomes, see the autoTQFT GitHub repository \cite{AutoTQFT}.

\subsection{Qutrit encoding and braiding\\with any non-Abelian anyon type}
\label{si:grouped-encoding}

So far, we have used three identical anyons of type $a$ to encode each qutrit.
We now show how to realize the same encoding and logical gates using any non-Abelian anyon type $r$ in $\mathcal B$ or $\mathcal F$ (for earlier examples of universality for every non-Abelian anyon type, see Ref.~\cite{RowellStongWang2009}).

As shown above, $\mathcal F$ is the only proper fusion subcategory of $\mathcal B$ containing non-Abelian anyons.
Every non-Abelian anyon type $r$ therefore generates either $\mathcal F$ or $\mathcal B$, both of which contain $a$.
Let $k$ be the smallest number of identical anyons of type $r$ that can fuse to $a$.
From the fusion rules, we found that $k\leq 4$ for all 24 non-Abelian anyon types in $\mathcal B$ and $k\leq 3$ for all 14 in $\mathcal F$.

We can thus replace each anyon of type $a$ by a group of $k$ identical anyons of type $r$ prepared in a fixed fusion channel $p\colon r^{\otimes k}\to a$.
To implement the same gates, we exchange the groups as a whole.
The compatibility of braiding with fusion gives \cite{NaiduRowell2011}
\begin{equation}
    (p\otimes p)\circ\beta_{r^{\otimes k},r^{\otimes k}}
    =\beta_{a,a}\circ(p\otimes p).
\end{equation}
Each exchange thus preserves the internal fusion channels of the groups and acts on the encoded states as an exchange of two anyons of type $a$.
Measuring the fusion outcome of the first two groups gives the same readout $e_j$ as for the original qutrit.
Thus, every non-Abelian anyon type in either topological order can be used to encode qutrits for universal quantum computing by braiding.

\section{Numerical characterization of topological order}
\label{si:numerical-methods}

Here we describe the general numerical methods for characterizing topological order in lattice models, including the calculations and their conditions of applicability.

\subsection{Calculation of low-energy states}
\label{si:numerical-low-energy}

For a given lattice Hamiltonian $H$, we use exact diagonalization (ED) or the density matrix renormalization group (DMRG) to calculate its low-energy states, identify the ground states and estimate the finite-size excitation gap.
We use symmetries compatible with the physical constraints to decompose the Hamiltonian into smaller blocks and reduce the computational cost.
For small system sizes, we diagonalize each symmetry block completely.
For larger system sizes, we use iterative eigensolvers to obtain the low-energy eigenstates, applying the local terms of $H$ directly to trial vectors without storing the full Hamiltonian matrix.
Our default eigensolver is the locally optimal block preconditioned conjugate gradient (LOBPCG) algorithm implemented in SLEPc, which optimizes multiple trial vectors together to approximate the low-energy eigenspace \cite{Knyazev2001,HernandezRomanVidal2005}.
If the default solver does not meet the required accuracy, we switch to the generalized Davidson algorithm as a more robust alternative.
In autoTQFT, this solver is configured to allow a larger search subspace than the default solver, which can increase the computational time and memory required.
Both eigensolvers use double precision and the same accuracy requirements.

When the memory or computational time required by ED exceeds the available resources, we use DMRG to approximate the low-energy states by matrix product states (MPS) \cite{White1992,Schollwock2011}.
This approach can be effective for the gapped phases of interest on systems of moderate width, but obtaining a complete set of nearly degenerate ground states remains difficult.
The standard solver is finite-system two-site DMRG implemented in TeNPy \cite{Hauschild2024}.
Each sweep successively optimizes two neighbouring MPS tensors by solving their local effective Hamiltonian, using Lanczos iteration or complete diagonalization for small local problems.
A singular-value decomposition then separates the optimized tensors, retaining at most $\chi$ Schmidt states on their shared bond.
Additional low-energy states can be targeted by imposing orthogonality to previously obtained states.

We benchmark the matrix product operator (MPO) representation of $H$ and the resulting energies, states and observables against ED on small systems with the same Hamiltonian, geometry, boundary conditions and symmetry sector.
For degenerate levels, we compare the corresponding subspaces.
For larger systems, we examine convergence by continuing the MPS optimization with additional sweeps and increasing the bond dimension $\chi$, monitoring energies, entanglement entropies, observables and the discarded Schmidt weight.
Single-site sweeps at fixed $\chi$ provide another refinement option after two-site optimization.

For both iterative ED and DMRG, we evaluate the eigenstate residuals to assess how accurately the computed states satisfy the eigenvalue equation.
The squared residual of a normalized approximate eigenstate $|\psi\rangle$ with energy expectation value $E=\langle\psi|H|\psi\rangle$ equals the energy variance,
\begin{equation*}
    r^2=\|(H-E)|\psi\rangle\|^2
    =\langle H^2\rangle-\langle H\rangle^2.
\end{equation*}
For MPS, this variance is evaluated through contractions with the complete Hamiltonian.
We compare calculations from different initial states to assess sensitivity to initialization.
We check the overlaps between the computed states to assess orthogonality and identify repeated convergence to the same state.

\subsection{Ground-state degeneracy and excitation gaps}
\label{si:numerical-degeneracy}

The numerical tools discussed in Sec.~\ref{si:numerical-low-energy} provide the energy levels and accuracy diagnostics.
In autoTQFT, we use an LLM, rather than a deterministic rule-based procedure, to interpret these results and assess the possible ground-state degeneracy and the gap above the ground states.

For a given Hamiltonian $H$ at fixed system size, geometry and boundary conditions, we combine the computed low-energy spectra across the allowed symmetry sectors and order the eigenstates by their energies $E_0\leq E_1\leq\cdots$.
To examine a possible $q$-fold ground-state degeneracy, we consider the lowest $q$ states as a candidate ground-state subspace.
We define the energy splitting $w$ within this subspace and the gap $\Delta$ from its highest level to the next state by
\begin{equation*}
    w=E_{q-1}-E_0,\qquad
    \Delta=E_q-E_{q-1}.
\end{equation*}

The agent compares different values of $q$ to assess whether the spectrum supports a nearly degenerate group of $q>1$ states with $w\ll\Delta$.
This judgment takes into account the numerical accuracy of these energy differences and whether uncomputed levels or symmetry sectors could contain lower excitations.

The agent also tracks the low-lying energy spectrum across system sizes under the same boundary conditions to assess whether the gap closes in the thermodynamic limit and whether the ground-state degeneracy remains stable.
For a topological phase on a torus, $w$ should vanish in the thermodynamic limit while $\Delta$ approaches a non-zero bulk gap.
These two limits must be assessed separately, since $w/\Delta$ can decrease even when both quantities tend to zero.
The agent uses these trends and the computational cost to decide whether larger systems are needed to clarify the candidate degeneracy and gap.
If further size growth is unnecessary or infeasible, the agent reports the finite-size conclusions and remaining uncertainties.

\subsection{Local indistinguishability and symmetry breaking}
\label{si:numerical-local-indistinguishability}

For a candidate ground-state subspace spanned by orthonormal low-energy states $\{|\psi_m\rangle\}_{m=0}^{q-1}$, we evaluate the matrix $(O_{\rm low})_{mn}=\langle\psi_m|O|\psi_n\rangle$ of a local Hermitian observable $O$.
Local indistinguishability requires $O_{\rm low}$ to approach a scalar multiple of the identity in the thermodynamic limit.
We define $\delta_O$ as the largest difference in $\langle O\rangle$ between any two normalized states $|\phi\rangle$ and $|\chi\rangle$ in this subspace,
\begin{equation*}
    \begin{aligned}
        \delta_O&=\max_{\phi,\chi}\bigl|\langle\phi|O|\phi\rangle-\langle\chi|O|\chi\rangle\bigr|\\
        &=\lambda_{\max}(O_{\rm low})-\lambda_{\min}(O_{\rm low}),
    \end{aligned}
\end{equation*}
where $\lambda_{\max}$ and $\lambda_{\min}$ are the largest and smallest eigenvalues of the full matrix $O_{\rm low}$.
For topological degeneracy, $\delta_O$ should vanish with increasing system size for every local observable.
The numerical tools also report operator or Frobenius norms of $O_{\rm low}-\operatorname{Tr}(O_{\rm low})I_q/q$.
Like $\delta_O$, these norms vanish when $O_{\rm low}$ is exactly proportional to the identity, but their values need not equal $\delta_O$.

In particular, comparing the reduced density matrices of two states $|\psi_m\rangle$ and $|\psi_n\rangle$ in the candidate subspace on the same small spatial region $A$ provides a complementary test of local indistinguishability.
These matrices are $\rho_{A,m}=\Tr_{\bar A}(|\psi_m\rangle\langle\psi_m|)$ and $\rho_{A,n}=\Tr_{\bar A}(|\psi_n\rangle\langle\psi_n|)$, where $\bar A$ denotes the complement of $A$.
Their trace distance,
\begin{equation*}
    D_{\rm tr}(\rho_{A,m},\rho_{A,n})=\tfrac12\|\rho_{A,m}-\rho_{A,n}\|_1,
\end{equation*}
bounds the difference in outcome probabilities for any measurement on $A$, without choosing a particular local observable.

To investigate whether the ground-state degeneracy can be fully explained by conventional symmetry breaking, the agent examines the distance and system-size dependence of correlation functions $\langle O_iO_j\rangle$ for candidate order parameters selected according to the symmetries of $H$, together with the corresponding structure factors and $\delta_O$.
The agent compares the candidate symmetry-breaking pattern with the number and symmetry labels of the low-energy states.
If symmetry breaking accounts for the full degeneracy, the agent gives negative feedback on interpreting this degeneracy as topological.
Otherwise, it tests whether a locally indistinguishable subspace remains, within a single symmetry-broken sector if symmetry breaking is present.
Such a subspace provides a candidate for extracting modular data.

\subsection{Extraction of modular data}
\label{si:numerical-modular-data}

To extract modular data from a candidate ground-state subspace, we search for minimally entangled states (MES) for different spatial cuts and calculate their overlaps~\cite{Zhang2012MES,Zhu2013,Zhu2014}.
We partition the torus into two cylinders $A$ and $\bar A$ and consider superpositions $|\Psi\rangle=\sum_{j=0}^{q-1}c_j|\psi_j\rangle$ of an orthonormal basis of the candidate subspace, with $\sum_j|c_j|^2=1$.
For each superposition, we calculate the reduced density matrix $\rho_A=\Tr_{\bar A}|\Psi\rangle\langle\Psi|$.
We vary the coefficients $c_j$ under the normalization constraint to locate local minima of the entanglement entropy, which give the MES candidates for this cut.
By default, the search minimizes the second R\'enyi entropy,
\begin{equation*}
    S_2=-\ln\Tr(\rho_A^2).
\end{equation*}
The search starts from different initial superpositions.
The agent compares the entropies and overlaps of the resulting states to identify repeated solutions and assess whether the cut resolves $q$ linearly independent MES candidates.

We perform this search for cylinders winding along the two periodic directions $u$ and $v$ of the torus and, when feasible, along $u+v$.
These three cuts are labelled $1$, $2$ and $3$, respectively, in the diagrams below.
The shaded region is $A$, the red dashed lines mark its boundaries and the arrows indicate its winding direction.
Opposite edges of each square are identified, so each shaded strip forms a cylinder.
\begin{equation*}
\begin{tikzpicture}[x=38.5pt,y=38.5pt,font=\footnotesize,
  boundary/.style={densely dashed,line width=.65pt,draw=cutred},
  patharrow/.style={line width=.85pt,draw=cutblue,-{Stealth[length=3.5pt,width=3.5pt]}}]
  \definecolor{cutblue}{HTML}{22577C}
  \definecolor{cutred}{HTML}{AD4827}
  \fill[cutblue!16] (0,.28) rectangle (1,.72);
  \draw[boundary] (0,.28) -- (1,.28) (0,.72) -- (1,.72);
  \draw[patharrow] (.1,.5) -- (.9,.5);
  \node at (.5,-.24) {Cut 1 ($u$)};
  \begin{scope}[shift={(1.4,0)}]
    \fill[cutblue!16] (.28,0) rectangle (.72,1);
    \draw[boundary] (.28,0) -- (.28,1) (.72,0) -- (.72,1);
    \draw[patharrow] (.5,.1) -- (.5,.9);
    \node at (.5,-.24) {Cut 2 ($v$)};
  \end{scope}
  \begin{scope}[shift={(2.8,0)}]
    \begin{scope}
      \clip (0,0) rectangle (1,1);
      \foreach \k in {-1,0,1}{
        \fill[cutblue!16] (0,{\k-.22}) -- (1,{\k+.78}) -- (1,{\k+1.22}) -- (0,{\k+.22}) -- cycle;
        \draw[boundary] (0,{\k-.22}) -- (1,{\k+.78}) (0,{\k+.22}) -- (1,{\k+1.22});
      }
      \draw[patharrow] (.09,.09) -- (.91,.91);
    \end{scope}
    \node at (.5,-.24) {Cut 3 ($u{+}v$)};
  \end{scope}
  \foreach \dx in {0,1.4,2.8}
    \draw[black!65] (\dx,0) rectangle ++(1,1);
\end{tikzpicture}
\end{equation*}
Let $|\Xi_a^{(\mu)}\rangle$ denote the $a$-th numerically obtained MES for cut $\mu=1,2,3$.
For a topologically ordered phase, these states provide numerical approximations to the ground-state bases discussed in Sec.~\ref{si:modular-data}.
The MES search and overlap calculations apply to both bosonic and fermionic systems.
The quantities to be extracted are $S,T$ or $\widehat S,\widehat T^2$, respectively, under the boundary conditions specified there.

For each pair of cuts, we calculate the overlap matrix
\begin{equation*}
    M^{(\mu,\nu)}_{ab}=\langle\Xi_a^{(\mu)}|\Xi_b^{(\nu)}\rangle.
\end{equation*}
At finite size, MES candidates associated with different entropy minima need not be orthogonal, so $M^{(\mu,\nu)}$ need not be unitary.
Entropy minimization fixes neither the phases of the MES nor their anyon labels.
We adjust the row and column phases of each overlap matrix to obtain
\begin{equation*}
    X^{(\mu,\nu)}_{ab}=\ell_a^{(\mu,\nu)}\,
    M^{(\mu,\nu)}_{ab}\,r_b^{(\mu,\nu)},
\end{equation*}
where the row and column phases $\ell_a^{(\mu,\nu)}$ and $r_b^{(\mu,\nu)}$ are chosen independently for each matrix to make its first row and column real and positive.

We use two approaches to estimate $S$ from MES overlaps: the two-cut and three-cut methods.
The two-cut method uses the MES bases for the cuts along $u$ and $v$.
With a specified correspondence between their labels and the chosen vacuum sector placed first in each basis, we obtain
\begin{equation*}
    S_{\rm num}=X^{(2,1)}.
\end{equation*}

The three-cut method uses an additional MES basis for the cut along $u+v$~\cite{Zhang2015}.
Combining all three overlap matrices avoids assigning a separate correspondence between each pair of MES bases.
All three bases must span the same low-energy subspace, and the cuts must realize modular transformations compatible with the boundary conditions.
With the first MES on each cut assigned to an Abelian anyon, we obtain
\begin{equation*}
    S_{\rm num}=\bigl(X^{(2,1)}\bigr)^{-1}X^{(2,3)}X^{(3,1)}.
\end{equation*}
The rows and columns of $S_{\rm num}$ follow the ordering of the MES basis for cut $1$.

We also retain the column phases $r_a^{(2,1)}$ and $r_a^{(3,1)}$ to estimate the topological spins~\cite{Zhang2015}.
In both $X^{(2,1)}$ and $X^{(3,1)}$, the $a$-th column corresponds to the same MES $|\Xi_a^{(1)}\rangle$ for cut $1$ along $u$.
The rows of these matrices correspond to the MES for cut $2$ along $v$ and cut $3$ along $u+v$, respectively.
Using this common column ordering for the two phase vectors and the same ordering for $S_{\rm num}$, we calculate
\begin{equation*}
    \theta_a^{\rm num}=z_a/z_{\mathrm{vac}},\qquad
    z_a=\frac{r_a^{(3,1)}}{r_a^{(2,1)}}
    \frac{|(S_{\rm num})_{ap}|}{(S_{\rm num})_{ap}}.
\end{equation*}
Here $\mathrm{vac}$ denotes the MES assigned to the vacuum anyon in the basis for cut $1$, and $p$ selects a column of $S_{\rm num}$ assigned to an Abelian anyon in the same ordering.
Different allowed assignments of the vacuum and $p$ can give distinct sets of topological spins.
In the convention of Eq.~\eqref{SI_Eq:topological-spin}, these spins give the diagonal entries of the modular $T$ matrix.

When a physical lattice rotation $\mathcal R$ preserves the candidate subspace and boundary conditions and implements a known modular transformation, we apply $\mathcal R$ to each MES obtained for a cut $\mu$.
We then calculate the overlaps $\langle\Xi_a^{(\mu)}|\mathcal R|\Xi_b^{(\mu)}\rangle$ between the rotated states and the original MES basis for the same cut~\cite{Zhang2012MES}.
For a square lattice on a square torus with $C_4$ rotational symmetry, the $\pi/2$ rotation that maps $(u,v)$ to $(v,-u)$ gives an estimate of $S$ from these overlaps after fixing the MES phases.
For a triangular or honeycomb lattice on a torus with $C_6$ rotational symmetry, we take $u$ and $v$ to have equal lengths and enclose an angle $\pi/3$.
The $\pi/3$ rotation then maps $(u,v)$ to $(v,v-u)$ and gives an estimate of $ST$, up to an overall phase, in the convention of Eq.~\eqref{SI_Eq:modular-transformations}.
Together with an independent estimate of $S$, this overlap matrix allows us to extract $T$.

To assess the sensitivity of the MES bases used in these calculations to the cut geometry, we repeat the search with a different cylinder width or position while keeping its winding fixed.
The diagrams below illustrate these changes for the cut along $u$.
\begin{equation*}
\begin{tikzpicture}[x=38.5pt,y=38.5pt,font=\footnotesize,
  boundary/.style={densely dashed,line width=.65pt,draw=cutred},
  patharrow/.style={line width=.85pt,draw=cutblue,-{Stealth[length=3.5pt,width=3.5pt]}}]
  \definecolor{cutblue}{HTML}{22577C}
  \definecolor{cutred}{HTML}{AD4827}
  \foreach \dx/\lo/\hi/\name in {0/.28/.72/{Original},1.4/.39/.61/{Narrower},2.8/.08/.52/{Shifted}}{
    \begin{scope}[shift={(\dx,0)}]
      \fill[cutblue!16] (0,\lo) rectangle (1,\hi);
      \draw[boundary] (0,\lo) -- (1,\lo) (0,\hi) -- (1,\hi);
      \draw[patharrow] (.1,{(\lo+\hi)/2}) -- (.9,{(\lo+\hi)/2});
      \node at (.5,-.24) {\name};
    \end{scope}
  }
  \foreach \dx in {0,1.4,2.8}
    \draw[black!65] (\dx,0) rectangle ++(1,1);
\end{tikzpicture}
\end{equation*}
We match the MES $|\Xi_a(A)\rangle$ and $|\Xi_b(A')\rangle$ obtained for the original and modified regions through their absolute overlaps $|\langle\Xi_a(A)|\Xi_b(A')\rangle|$.
A one-to-one match with overlaps near unity indicates that the MES basis is stable under the change, even if the ordering of the entropies changes.
The agent can also perform a separate search minimizing the von Neumann entropy $S_1=-\Tr(\rho_A\ln\rho_A)$ to assess the sensitivity of the MES basis to the choice of entropy.

\subsection{Estimation of topological entanglement entropy}
\label{si:numerical-entropy}

To estimate the topological entanglement entropy, we follow the Kitaev--Preskill setting~\cite{KitaevPreskill2006}.
We divide a disk in the bulk into three adjacent regions $A,B,C$ and assign lattice sites to these regions according to their physical positions, as illustrated below.
The disk does not wrap around a periodic direction or touch a physical boundary.
The colours identify the three regions and their corresponding sets of lattice sites, while grey sites lie outside the disk.
\begin{equation*}
\begin{tikzpicture}[x=27pt,y=27pt,font=\footnotesize]
  \definecolor{teeA}{HTML}{22577C}
  \definecolor{teeB}{HTML}{2A8C82}
  \definecolor{teeC}{HTML}{AD7849}
  \foreach \dx in {0,3.5}{
    \begin{scope}[shift={(\dx,0)}]
      \fill[teeA!17] (0,0) -- (90:1) arc[start angle=90,end angle=210,radius=1] -- cycle;
      \fill[teeB!17] (0,0) -- (-30:1) arc[start angle=-30,end angle=90,radius=1] -- cycle;
      \fill[teeC!17] (0,0) -- (210:1) arc[start angle=210,end angle=330,radius=1] -- cycle;
    \end{scope}
  }
  \draw[black!65,line width=.6pt] (0,0) circle (1);
  \foreach \angle in {90,210,330}
    \draw[black!55,line width=.5pt] (0,0) -- (\angle:1);
  \node at (-.46,.29) {$A$};
  \node at (.46,.29) {$B$};
  \node at (0,-.55) {$C$};
  \node at (0,-1.63) {Disk partition};
  \draw[black!55,line width=.7pt,-{Stealth[length=4pt,width=3.5pt]}] (1.28,0) -- (1.95,0);
  \begin{scope}[shift={(3.5,0)}]
    \foreach \coord in {-1.16,-.74,-.32,.10,.52,.94,1.36}{
      \draw[black!15,line width=.3pt] (\coord,-1.3) -- (\coord,1.5);
      \draw[black!15,line width=.3pt] (-1.3,\coord) -- (1.5,\coord);
    }
    \draw[black!55,densely dashed,line width=.5pt] (0,0) circle (1);
    \foreach \angle in {90,210,330}
      \draw[black!45,densely dashed,line width=.45pt] (0,0) -- (\angle:1);
    \foreach \xx in {-1.16,-.74,-.32,.10,.52,.94,1.36}{
      \foreach \yy in {-1.16,-.74,-.32,.10,.52,.94,1.36}{
        \pgfmathtruncatemacro{\inside}{\xx*\xx+\yy*\yy < 1}
        \ifnum\inside=1
          \pgfmathtruncatemacro{\lowersector}{\yy < -abs(\xx)/sqrt(3)}
          \ifnum\lowersector=1
            \fill[teeC] (\xx,\yy) circle (1.45pt);
          \else
            \pgfmathtruncatemacro{\leftsector}{\xx < 0}
            \ifnum\leftsector=1
              \fill[teeA] (\xx,\yy) circle (1.45pt);
            \else
              \fill[teeB] (\xx,\yy) circle (1.45pt);
            \fi
          \fi
        \else
          \fill[black!35] (\xx,\yy) circle (1.05pt);
        \fi
      }
    }
    \node at (0,-1.63) {Lattice regions};
  \end{scope}
\end{tikzpicture}
\end{equation*}
For a state from the candidate ground-state subspace, we calculate the von Neumann entropies of $A$, $B$, $C$ and their unions.
The topological entanglement entropy is given by
\begin{equation*}
    \gamma=S_{AB}+S_{BC}+S_{CA}-S_A-S_B-S_C-S_{ABC}
\end{equation*}
where $S_{AB}$ denotes the entropy of $A\cup B$, and similarly for the other unions.
The agent can repeat the calculation with different region sizes and positions to assess finite-size sensitivity.
We use the resulting estimate only as supporting evidence.

\section{Benchmark of the numerical agent}
\label{si:numerical-benchmark}
We benchmarked the numerical agent on fourteen lattice models previously proposed to realize bosonic or fermionic topologically ordered phases.
Table~\ref{tab:benchmark-models} lists the proposed orders and the modular, entanglement and topological-response diagnostics reported in the benchmark references.
The two variants of the square-lattice $J_1$--$J_2$--$J_\chi$ spin-$1/2$ model, A and B, are listed separately, giving fifteen entries.
We also included the paramagnetic and ferromagnetic phases of the two-dimensional transverse-field Ising model, which do not have intrinsic topological order, in the benchmark set.
The agent received the Hamiltonian and physical constraints without the target topological order or its predicted observables, and selected the system sizes, geometries and calculations autonomously.
Batch calculations had a memory allocation limit of 60~GiB per job.
Comparisons with the known theoretical predictions were performed separately from its numerical assessment.

Table~\ref{tab:agent-benchmark} summarizes the results of the autonomous numerical studies.
The agent obtained estimates of $S$ or $\widehat S$ for all fifteen entries, including the non-Abelian $SU(2)_2$ and $SU(2)_3$ candidates.
Most of these results were obtained using ED.
For the toric code, the agent used stabilizer ground states, checked against ED on smaller systems, and calculated $S$ from three-cut MES overlaps.
For the Kapit--Mueller boson model at $\nu=3/2$, ED resolved four ground states and an excitation gap on a $4\times4$ torus.
The estimate of $S$ was obtained in a separate autonomous study from ground states constructed in the flat-band many-body space with $n_i\le3$ and checked against the original Hamiltonian.
We compared these estimates with the theoretical matrices using the relative Frobenius-norm difference $\epsilon_S=\|S_{\rm num}-S_{\rm th}\|_{\rm F}/\|S_{\rm th}\|_{\rm F}$, with $S$ replaced by $\widehat S$ for fermionic entries.

The spectral separation of the candidate ground states varied substantially among the models.
For hard-core bosons at filling $1/2$ on the honeycomb lattice, $w/\Delta\simeq0.0189$ on the 32-site torus.
For fermions at filling $1/3$ on the honeycomb and checkerboard lattices, the corresponding ratios were $0.245$ and $1.91$, respectively.
The three lowest states of the checkerboard model were therefore not well isolated on the 36-site torus, despite the small deviation $\epsilon_S=0.0268$ of their estimated $\widehat S$ from the theoretical prediction.
Site densities also distinguished the three low-lying states on a thin 24-site checkerboard torus.

In the Ising ferromagnet, the agent identified two nearly degenerate ground states arising from spontaneous symmetry breaking.
Although the magnetization vanished in each spin-flip parity eigenstate, the projected local spin operator distinguished their superpositions, which had nearly saturated magnetizations of opposite signs.
The near-degeneracy also persisted under open boundaries.
In the paramagnetic regime, the agent found a unique ground state with strong transverse polarization and rapidly decaying connected correlations.
It checked this interpretation using DMRG on a $6\times6$ open square, increasing the MPS bond dimension from 32 to 64.

In the kagome Heisenberg model, the agent projected the scalar spin chirality, averaged over elementary triangles, onto the four low-lying singlets on 24 sites.
Diagonalizing this operator yielded two pairs of states with opposite chirality, related by time reversal.
The $2+2$ entry in Table~\ref{tab:agent-benchmark} records these two pairs, while the estimate of $S$ uses the two positive-chirality states and has $\epsilon_S=0.1100$ relative to the semion matrix.
However, local bond operators still distinguish states within the selected subspace.
Minimizing the entropy over normalized superpositions of all four singlets favoured nonchiral states.
The semion interpretation is therefore conditional on selecting the chiral subspace.

The modular-data calculations also retained uncertainties in the MES bases and sector assignments.
For the square-lattice $J_1$--$J_2$--$J_\chi$ model (B), the estimate of $S$ was sensitive to the cut geometry.
For several semion candidates, the extracted spin remained compatible with either $+i$ or $-i$, as indicated in Table~\ref{tab:agent-benchmark}.
In the toric code, microscopic string operators fixed the vacuum assignment and allowed the agent to recover the non-trivial spins $(1,1,-1)$.
For the kagome ring-exchange model, the estimated $S$ agreed closely with the toric-code matrix, but the spin assignments of the toric code and three-fermion theory, which share this $S$, remained unresolved.
For the Kapit--Mueller boson models at $\nu=1$ and $3/2$, the third cut yielded only two MES, so the three-cut calculation did not determine the topological spins.

For the toric code, the Kitaev--Preskill subtraction using stabilizer entropies on a $4\times4$ torus gave $\gamma=\ln2$.
The other available estimates came from finite regions and did not establish a size-independent topological entropy.
In particular, changing the region size substantially changed the estimates for the square-lattice $J_1$--$J_2$--$J_\chi$ model (B) and the kagome Heisenberg model.
Both region sizes are retained in Table~\ref{tab:agent-benchmark} to show this dependence.

\onecolumngrid
\input{tables/table-s1}
\clearpage
\input{tables/table-s2}
\clearpage
\twocolumngrid

\section{Construction and numerical investigation of the bilayer spin model}
\label{si:fibonacci-bilayer}

\subsection{Interlayer couplings explored in constructing the bilayer spin model}

In the search leading to the plaquette-exchange bilayer model reported in the main text, the agent explored several interlayer couplings $V$ for realizing pure chiral Fibonacci topological order through the condensation mechanism described in \hyperref[methods:fibonacci-condensation]{Methods}.
The Hamiltonian is
\begin{equation}
    H=H_{SU(2)_3}+H_{\rm semion}+V,
    \label{SI_Eq:bilayer-hamiltonian}
\end{equation}
where $H_{SU(2)_3}$ and $H_{\rm semion}$ are the Hamiltonians of the spin-$3/2$ and spin-$1/2$ parent models defined in \hyperref[methods:parent-models]{Methods}.
We denote the spin-$3/2$ and spin-$1/2$ layers by $A$ and $B$, with spin operators $\mathbf S_i$ and $\mathbf s_i$, respectively.
Each pair of spins at corresponding sites in the two layers forms a rung.
The calculations retain all eight spin states on each rung.
Filled and open circles in the diagrams below denote spins in layers $A$ and $B$, respectively.

The two uncoupled layer Hamiltonians have independent $SU(2)$ spin symmetries.
Throughout the search, we considered interlayer interactions that allow spin exchange between the layers while preserving simultaneous $SU(2)$ rotations of both layers.
These interactions included bond and rung chirality couplings, bond quadrupole and plaquette octupole couplings, mixed scalar chiralities, and onsite and plaquette Heisenberg exchange.

A scalar bond coupling $(\mathbf S_i\cdot\mathbf S_j)(\mathbf s_i\cdot\mathbf s_j)$ would renormalize the intralayer Heisenberg interactions at the mean-field level because the bond expectation values are generally nonzero.
We instead considered coupling the vector-chirality operators, whose expectation values vanish in states preserving spin-rotation symmetry.
At this stage, we also omitted a bare onsite exchange $\mathbf S_i\cdot\mathbf s_i$ to avoid directly splitting the spin-$1$ and spin-$2$ rung multiplets.
The interaction is
\begin{equation}
    V_{\rm bond}=\lambda_{\rm bond}\sum_{\langle ij\rangle}
    (\mathbf S_i\times\mathbf S_j)\cdot(\mathbf s_i\times\mathbf s_j).
\end{equation}
Here $\langle ij\rangle$ runs over nearest-neighbour bonds, each counted once.
We studied $\lambda_{\rm bond}=-4/\sqrt{57}$.
Arrows in the diagram below specify the order of the spins in each cross product, and the dashed link indicates the contraction between the paired operators.
\begin{equation*}
    \def\FibonacciBondPanels{1}
    \input{figures/interlayer-couplings/fibonacci-bond-couplings}
\end{equation*}

We next considered the vector-chirality operator $\mathbf S_i\times\mathbf s_i$ formed by the two spins on each rung.
This operator connects states with rung total spin $1$ and $2$.
Coupling these operators on neighbouring rungs gives
\begin{equation}
    V_{\rm rung}=\lambda_{\rm rung}\sum_{\langle ij\rangle}
    (\mathbf S_i\times\mathbf s_i)\cdot(\mathbf S_j\times\mathbf s_j).
\end{equation}
We studied $\lambda_{\rm rung}=-2/\sqrt{15}$.
\begin{equation*}
    \def\FibonacciBondPanels{2}
    \input{figures/interlayer-couplings/fibonacci-bond-couplings}
\end{equation*}

The rung-chirality interaction on each bond can be rewritten as a sum of couplings between scalar bond, vector-chirality and bond quadrupole operators in the two layers.
We investigated the quadrupole contribution separately to explore a different form of interlayer correlations,
\begin{equation}
    V_{\rm quad}=\lambda_{\rm quad}\sum_{\langle ij\rangle}
    \sum_{\mu,\nu}Q_{ij}^{\mu\nu}(\mathbf S)\,Q_{ij}^{\mu\nu}(\mathbf s).
\end{equation}
Here $Q_{ij}^{\mu\nu}(\mathbf S)=(S_i^\mu S_j^\nu+S_i^\nu S_j^\mu)/2
-\delta_{\mu\nu}\mathbf S_i\cdot\mathbf S_j/3$ is the symmetric traceless bond quadrupole tensor in layer $A$, and similarly for layer $B$.
We studied $\lambda_{\rm quad}=-12/17$, reversing the sign of the quadrupole contribution in the preceding rung-chirality interaction.
These three bond interactions were investigated separately, with each isolated bond term normalized to unit operator norm in the common energy unit.
The shaded regions in the diagram below mark the two bond quadrupoles.
\begin{equation*}
    \def\FibonacciBondPanels{3}
    \input{figures/interlayer-couplings/fibonacci-bond-couplings}
\end{equation*}

We next considered a plaquette octupole coupling acting on four distinct rungs, extending the spatial support beyond the two neighbouring rungs of the preceding interactions.
It couples the spin octupole at corner $i$ in layer $A$ to that of the total spin $\mathbf J_{p,i}=\sum_{j\in p\setminus\{i\}}\mathbf s_j$ at the other three corners of the square plaquette $p$ in layer $B$,
\begin{equation}
    V_{\rm oct}=\lambda_{\rm oct}\sum_p\sum_{i\in p}\sum_{m=-3}^3
        (-1)^m T^{(3)}_m(\mathbf S_i)\,T^{(3)}_{-m}(\mathbf J_{p,i}).
\end{equation}
We normalized the rank-three spherical tensor by $T^{(3)}_3(\mathbf J)=-(J^+)^3/6$, with the remaining components obtained by angular-momentum lowering.
We studied $\lambda_{\rm oct}=1/7$, for which each corner term has operator norm $1/4$ and the norm of the four-corner plaquette term is at most one.
The diagram below shows one term projected onto the lattice plane, with the three spins contributing to $\mathbf J_{p,i}$ in the shaded region.
\begin{equation*}
    \input{figures/interlayer-couplings/fibonacci-octupole-coupling}
\end{equation*}

In the degenerate ground states calculated for each uncoupled layer on the $3\times3$ torus, the nine site spins combine to total spin $1/2$.
Angular-momentum selection rules prevent the octupole operators from connecting these states, so $V_{\rm oct}$ has no matrix elements within the product of the two layer subspaces.
Vector operators can have nonzero matrix elements within these subspaces.
We therefore considered a mixed scalar chirality coupling a spin in layer $A$ to the bond vector chirality in layer $B$,
\begin{equation}
    \begin{aligned}
        W_{ABB}&=\sum_{(i,j,k)\in\triangle_{\circlearrowright}}
        \sum_{\rm cyc}\mathbf S_i\cdot(\mathbf s_j\times\mathbf s_k),\\
        V_{ABB}&=\lambda_{ABB}W_{ABB}.
    \end{aligned}
\end{equation}
Here $ABB$ denotes one spin in layer $A$ and two in layer $B$, represented by the filled and open circles, respectively, in the diagram below.
The outer sum includes the four clockwise ordered triangles in each square plaquette, as in the parent models, and the inner sum runs over the three cyclic permutations of $(i,j,k)$, placing the layer-$A$ spin at each vertex in turn.
The initial calculation used $\lambda_{ABB}=2/(3\sqrt{15})$.
\begin{equation*}
    \def\FibonacciMixedPanels{1}
    \input{figures/interlayer-couplings/fibonacci-mixed-couplings}
\end{equation*}

With $V_{ABB}$ alone, the lowest computed singlet retained much less weight in the parent low-energy subspace of layer $B$ than in that of layer $A$.
This motivated adding the complementary chirality with the roles of the two layers reversed,
\begin{equation}
    W_{AAB}=\sum_{(i,j,k)\in\triangle_{\circlearrowright}}
    \sum_{\rm cyc}\mathbf s_i\cdot(\mathbf S_j\times\mathbf S_k),
\end{equation}
and varying the relative strengths of the two couplings.
\begin{equation*}
    \def\FibonacciMixedPanels{2}
    \input{figures/interlayer-couplings/fibonacci-mixed-couplings}
\end{equation*}

The two channels were combined as
\begin{equation}
    V_{\rm mixed}=\lambda_{ABB}W_{ABB}+\lambda_{AAB}W_{AAB}.
\end{equation}
We parametrized the strengths as $\lambda_{ABB}=2\cos\alpha/(3\sqrt{15})$ and $\lambda_{AAB}=2\sin\alpha/(3\sqrt{75})$.
This normalization keeps the mean squared interaction on an isolated triangle, averaged over its full spin Hilbert space, fixed as $\alpha$ varies.
Besides the original $\alpha=0$ coupling, we investigated $\alpha=\pi/4$ and $\pi/3$.

At $\alpha=\pi/3$, we also added onsite Heisenberg exchange to tune the relative energies of the spin-$1$ and spin-$2$ rung multiplets,
\begin{equation}
    V_{\rm onsite}=\kappa\sum_i\mathbf S_i\cdot\mathbf s_i.
\end{equation}
After evaluating the response at $\kappa=0$, we studied $\kappa=-0.1$, which favours total spin two on each rung.
\begin{equation*}
    \def\FibonacciMixedPanels{3}
    \input{figures/interlayer-couplings/fibonacci-mixed-couplings}
\end{equation*}

\subsection{Construction and initial analysis of the plaquette exchange}

The onsite exchange has the same coupling strength for all momenta transferred between the layers.
To weaken the direct exchange between staggered spin components, we considered coupling the total spins of corresponding square plaquettes in the two layers,
\begin{equation}
    V=\lambda V_{\square}=\frac{\lambda}{16}\sum_p
    \left(\sum_{i\in p}\mathbf S_i\right)\cdot
    \left(\sum_{j\in p}\mathbf s_j\right),
    \label{SI_Eq:plaquette-exchange}
\end{equation}
where $p$ runs over the square plaquettes.
This interaction replaces both the mixed chiralities and the independently adjustable onsite exchange.
The diagram below shows the sixteen interlayer exchanges within one plaquette, with the four partners of one spin highlighted.
\begin{equation*}
    \input{figures/interlayer-couplings/fibonacci-plaquette-coupling}
\end{equation*}

On a periodic square lattice, $\mathbf S_i\cdot\mathbf s_j$ occurs four times in the plaquette sum for $i=j$, twice for nearest neighbours and once for next-nearest neighbours.
The corresponding exchange strengths are $\lambda/4$, $\lambda/8$ and $\lambda/16$, respectively.
To make the resulting momentum dependence explicit, we write $\mathbf S_{\mathbf q}=\sum_i e^{-i\mathbf q\cdot\mathbf r_i}\mathbf S_i$ and similarly for $\mathbf s_{\mathbf q}$, obtaining
\begin{equation}
    \begin{aligned}
        V_{\square}&=\frac{1}{N}\sum_{\mathbf q} f(\mathbf q)\,
        \mathbf S_{\mathbf q}\cdot\mathbf s_{-\mathbf q},\\
        f(\mathbf q)&=\frac{1}{4}(1+\cos q_x)(1+\cos q_y).
    \end{aligned}
\end{equation}
Here $N$ is the number of sites in each layer and $\mathbf q$ is the momentum transferred between them, with the lattice spacing set to one.
The weight $f(\mathbf 0)=1$ retains exchange between the uniform spin components, while the zeros at $q_x=\pi$ or $q_y=\pi$ eliminate the direct exchange between components alternating along either lattice direction.
On the $3\times3$ torus, the allowed components are $0$ and $\pm2\pi/3$, giving $f(\mathbf q)=1$, $1/4$ and $1/16$ for zero, one and two non-zero components, respectively.
The zeros are not sampled on this finite lattice.

The action on the parent low-energy states depends on their spin matrix elements as well as on $f(\mathbf q)$.
The zero-momentum contribution $V_0=\mathbf S_{\mathbf 0}\cdot\mathbf s_{\mathbf 0}/N=\sum_{i,j}\mathbf S_i\cdot\mathbf s_j/N$ couples only the total spins of the two layers.
Each combination of two spin-$1/2$ doublets, one from each layer, gives a singlet and a triplet.
Consequently, the 64 product states of the uncoupled layers give 16 singlets and 16 triplets.
Within this subspace, $V_0$ takes the value $-1/12$ on every singlet and $1/36$ on every triplet.
Any splitting among the 16 singlets must therefore involve spin exchange at non-zero momentum.

We projected $V_{\square}-V_0$ onto the 64-dimensional product subspace to examine its mixing and splitting of the parent low-energy states.
Its operator norm was $0.142$, larger than that of the uniform component, $1/12$, indicating a substantial contribution beyond the coupling of the two layer total spins.
For the projected full coupling $V_{\square}$, including $V_0$, the three lowest singlet eigenvalues were $-0.2131$, $-0.2122$ and $-0.0896$, giving a closely spaced lowest pair separated from the remaining singlets.
These results motivated studying the singlet splittings and their separation from excitations with non-zero total spin in the full Hamiltonian, where excited states of the parent layers can also participate.

\subsection{Numerical results for the plaquette-exchange model}
\label{si:fibonacci-numerics}

We first obtained the low-energy spectrum of the full bilayer Hamiltonian in Eq.~\eqref{Eq:fibonacci-spin-bilayer} at $\lambda=1$ by exact diagonalization in the $S^z_{\rm tot}=0$ sector.
On the $3\times3$ torus, fourfold rotation symmetry reduces the calculation to three inequivalent crystal momenta.
The two lowest states were singlets at zero momentum, with a splitting $w=0.0185$ and a gap $\Delta=0.0953$ from the upper singlet to the next level.
The expectation value of $V_{\square}$ in the ground state was $-0.3241$, below its minimum of $-0.2131$ in the product subspace.
The ground state must therefore contain contributions from excited states of the parent layers.

We then estimated the modular matrix $S$ from this two-state subspace using the two-cut method of Sec.~\ref{si:numerical-modular-data}, taking a single row of rungs for cut~1 and a single column for cut~2.
For each cut $\mu$, the second R\'enyi entropy had two isolated minima among the normalized superpositions of the two lowest singlets.
We label the corresponding minimally entangled states $|\Xi_1^{(\mu)}\rangle$ and $|\Xi_2^{(\mu)}\rangle$ in order of increasing entropy.
For the comparisons reported here, we used the original MES overlaps without orthogonalization and fixed their phases as in the two-cut construction.
The resulting $S_{\rm num}$ had a relative Frobenius-norm difference of $7.5\%$ from the Fibonacci prediction $S_{\rm Fib}$ in Eq.~\eqref{eq:fibonacci-modular-comparison}.

We next varied the interlayer coupling to examine the stability of the spectral and modular signatures.
At $\lambda=0.9$ and $0.8$, the two lowest states remained singlets at zero momentum, separated from higher-energy states (Fig.~\ref{fig:research}b for $\lambda=0.9$).
As we reduced the interlayer coupling, we tracked the two singlets by their eigenvalues $+i$ and $-i$ under a $90^\circ$ lattice rotation.
The diagram below shows the excitation energies of the second and third singlets and the lowest triplet relative to the ground-state energy $E_0$.
\begin{equation*}
    \includegraphics[width=237.789pt]{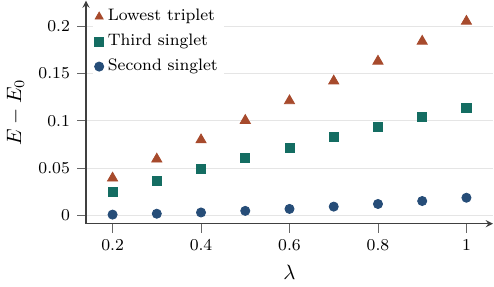}
\end{equation*}
As $\lambda$ decreases from $1$ to $0.2$, both $w$ and $\Delta$ decrease, as does their ratio $w/\Delta$.
The two singlets reverse their order in energy between $\lambda=0.1$ and $0.02$.
At $\lambda=0.02$, we found $w\simeq 8.89\times10^{-6}$ and $\Delta\simeq 2.45\times10^{-3}$.
Thus, lifting the spin and momentum degeneracies of the uncoupled layers already gives a well-separated pair at weak coupling on this finite torus.
The level count alone does not establish the change in topological ground-state degeneracy from eight to two expected from the condensation described in \hyperref[methods:fibonacci-condensation]{Methods}.

Using the same cuts and MES construction at different coupling strengths, we quantified the non-orthogonality of the normalized MES within each cut by
\begin{equation}
    \eta=\max_{\mu\in\{1,2\}}
    \left|\langle\Xi_1^{(\mu)}|\Xi_2^{(\mu)}\rangle\right|.
    \label{SI_Eq:bilayer-mes-overlap}
\end{equation}
Here $\mu=1,2$ label the row and column cuts, respectively, and $\eta=0$ when the MES are orthogonal within both cuts.
We compared $S_{\rm num}$ with the Fibonacci prediction $S_{\rm Fib}$ using the relative Frobenius-norm difference $\epsilon_S=\|S_{\rm num}-S_{\rm Fib}\|_{\rm F}/\|S_{\rm Fib}\|_{\rm F}$.
The plot below shows $\eta$ and $\epsilon_S$ together with the relative splitting $w/\Delta$.
\begin{equation*}
    \includegraphics[width=222.74394pt]{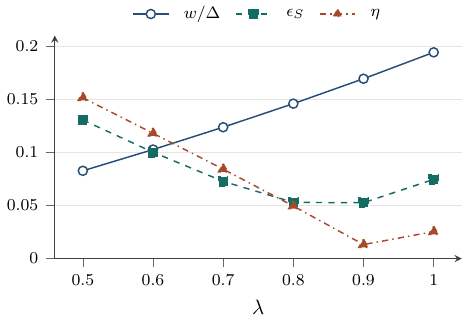}
\end{equation*}
The overlap $\eta$ is smallest at $\lambda=0.9$, while $S_{\rm num}$ agrees most closely with $S_{\rm Fib}$ at $\lambda=0.8$ and $0.9$.
We therefore use $\lambda=0.9$ for the comparison in the main text.
As $\lambda$ decreases from $0.8$ to $0.5$, the two singlets become more nearly degenerate relative to the gap, yet $\eta$ increases and $S_{\rm num}$ deviates further from the Fibonacci prediction.

At $\lambda=0.5$ and $0.6$, the two weakest couplings in the plot above, we further tested whether local measurements can distinguish states in the two-dimensional subspace.
For a region $A$, we maximized the trace distance $D_{\rm tr}(\rho_{A,m},\rho_{A,n})$ defined in Sec.~\ref{si:numerical-local-indistinguishability} over pairs of orthogonal normalized superpositions of the lowest singlets.
This distance was $0.012$ and $0.014$, respectively, for one rung and approximately $0.081$ at both couplings for two adjacent rungs.
These local differences persist even where the energy splitting is small.

At $\lambda=0.9$, we also attempted to extract the topological spin using the three-cut method of Sec.~\ref{si:numerical-modular-data}.
The additional cut ran along the diagonal of the torus, with one region consisting of the three rungs at $(0,0)$, $(1,1)$ and $(2,2)$.
This calculation did not establish a reliable estimate of $T$.
Whether the bilayer model realizes pure chiral Fibonacci topological order in the thermodynamic limit remains open.

\section{Spin-\texorpdfstring{$1$}{1} honeycomb model with numerical signatures of semion topological order}
\label{si:numerical-agent}
\label{si:numerical-honeycomb}

We initially sought a spin model realizing non-Abelian $SU(2)_2$ topological order.
As a starting point, we considered a honeycomb model of three-body hard-core bosons in a topological flat band, numerically identified as realizing $SU(2)_2$ topological order at filling $\nu=1$~\cite{Wang2012,Zhu2015}.
We investigated a simplified spin-$1$ variant that retains the hopping pattern but uses bilinear XY and Dzyaloshinskii--Moriya exchange interactions.
Numerical assessment of this model instead yielded finite-size signatures consistent with semion topological order, but did not distinguish between $U(1)_2$ semion and $U(1)_{-2}$ anti-semion topological orders.

\subsection{Spin Hamiltonian}

The reference boson Hamiltonian is~\cite{Wang2012}
\begin{equation}
\begin{aligned}
    H_{\rm b}={}&\sum_{i\to j}
    \left(J_{ij}b_j^\dagger b_i+J_{ij}^*b_i^\dagger b_j\right)\\
    &+\frac{U}{2}\sum_i n_i(n_i-1)
    +V\sum_{\langle i,j\rangle}n_i n_j,
\end{aligned}
\label{SI_Eq:honeycomb-boson-reference}
\end{equation}
where $n_i=b_i^\dagger b_i$, the three-body hard-core constraint restricts $n_i$ to $0,1,2$, and $U$ and $V$ are the onsite and nearest-neighbour two-body repulsions.
The hopping sum includes one orientation of each first-, second- and third-neighbour bond, with amplitudes $J_{ij}$ specified below.
We take $U=V=0$, for which the reference model has numerical evidence for the non-Abelian phase.

We identify the three local boson states with the spin-$1$ states $S_i^z=-1,0,1$, respectively, giving $n_i=S_i^z+1$~\cite{Mazza2010}.
To obtain bilinear exchange interactions, we replace the boson annihilation operator $b_i$ by $S_i^-/\sqrt{2}$.
This substitution changes the two non-zero lowering amplitudes from $1$ and $\sqrt{2}$ to $1$ and $1$.
It therefore modifies the hopping matrix elements of Eq.~\eqref{SI_Eq:honeycomb-boson-reference}.
Including a uniform magnetic field, the spin Hamiltonian is
\begin{equation}
    H=\frac12\sum_{i\to j}
    \left(J_{ij}S_j^+S_i^-+J_{ij}^*S_i^+S_j^-\right)
    +h\sum_i n_i,
    \label{SI_Eq:honeycomb-hamiltonian}
\end{equation}

Let $\mathbf a_1,\mathbf a_2$ be primitive translations of equal length at $60^\circ$, with sublattice displacement $\mathbf r_B-\mathbf r_A=(\mathbf a_1+\mathbf a_2)/3$.
We set the nearest-neighbour exchange amplitude $t_1=1$ as the energy unit and take $J_{ij}=-1$ and $29/50$ for first and third neighbours directed from $A$ to $B$, respectively.
For second neighbours along $\mathbf a_1$, $\mathbf a_2-\mathbf a_1$ and $-\mathbf a_2$, $J_{ij}=-(3/5)e^{\pm 2\pi i/5}$ with signs $+$ on $A$ and $-$ on $B$.
The field is fixed at $h=23/10$ throughout.

The total magnetization $M=\sum_i S_i^z$ is conserved, and we label its sectors equivalently by $N=\sum_i n_i=M+N_{\rm s}$, where $N_{\rm s}$ is the number of sites.
The ground-state sector is determined by comparing energies across $M$, without imposing a fixed magnetization or density.

\subsection{Low-energy spectrum and finite-size dependence}

On the $4\times3$ (24 sites), tilted (24 sites) and $4\times4$ (32 sites) tori, the numerical spectra show two nearly degenerate ground states at $N/N_{\rm s}=1/4$.
To examine the dependence on geometry at fixed system size, we compared the $4\times3$ (24 sites) and tilted (24 sites) tori shown below, where opposite edges of the same colour are identified.
\begin{equation*}
\begin{tikzpicture}[x=20pt,y=20pt,font=\footnotesize,
    edge/.style={line width=.85pt,-{Stealth[length=4pt,width=3.3pt]}},
    uedge/.style={edge,draw=periodu},vedge/.style={edge,draw=periodv},
    ucopy/.style={draw=periodu,line width=.8pt,densely dashed},
    vcopy/.style={draw=periodv,line width=.8pt,densely dashed}]
  \definecolor{periodu}{HTML}{22577C}
  \definecolor{periodv}{HTML}{AD4827}
  \definecolor{siteink}{HTML}{273A42}
  \def\honeycombpatch#1#2#3#4#5#6{%
    \coordinate (P) at (#1,#2);
    \coordinate (Q) at (#3,#4);
    \coordinate (R) at ({#1+#3},{#2+#4});
    \begin{scope}
      \clip (0,0) -- (P) -- (R) -- (Q) -- cycle;
      \foreach \i in {4,...,-3}{
        \foreach \j in {6,...,-1}{
          \path ({\i+#5},{\j+#6}) coordinate (A)
            ++(1/3,1/3) coordinate (B);
          \draw[siteink!57,line width=.55pt]
             (A) -- (B) (A) -- ++(-2/3,1/3) (A) -- ++(1/3,-2/3);
          \fill[siteink] (A) circle[radius=1.36pt] (B) circle[radius=1.36pt];
        }
      }
    \end{scope}
    \draw[ucopy] (Q) -- (R);
    \draw[vcopy] (P) -- (R);
    \draw[uedge] (0,0) -- (P) node[midway,sloped,below=1pt,text=periodu] {$\mathbf L_1$};
    \draw[vedge] (0,0) -- (Q) node[midway,sloped,above=1pt,text=periodv] {$\mathbf L_2$};
  }
  \begin{scope}[shift={(0,1.34)},x={(20pt,0pt)},y={(10pt,17.3205pt)}]
    \honeycombpatch{4}{0}{0}{3}{1/3}{1/3}
  \end{scope}
  \begin{scope}[shift={(7.58,0)},x={(20pt,0pt)},y={(10pt,17.3205pt)}]
    \honeycombpatch{2}{2}{-2}{4}{0}{1/2}
  \end{scope}
  \begin{scope}[shift={(4.72,.19)}]
    \draw[edge,siteink] (0,0) -- (1,0) node[right=-1pt] {$\mathbf a_1$};
    \draw[edge,siteink] (0,0) -- (.5,.866) node[above=0pt] {$\mathbf a_2$};
  \end{scope}
  \node at (2.75,5.61) {\textsf{$4\times3$ torus}};
  \node at (9.08,5.61) {\textsf{Tilted torus}};
  \node[periodu] at (2.75,-.84) {$\mathbf L_1=4\mathbf a_1$};
  \node[periodv] at (2.75,-1.42) {$\mathbf L_2=3\mathbf a_2$};
  \node[periodu] at (9.08,-.84) {$\mathbf L_1=2\mathbf a_1+2\mathbf a_2$};
  \node[periodv] at (9.08,-1.42) {$\mathbf L_2=-2\mathbf a_1+4\mathbf a_2$};
\end{tikzpicture}
\end{equation*}
Changing from the $4\times3$ (24 sites) to the tilted (24 sites) torus reduces the aspect ratio $|\mathbf L_1|/|\mathbf L_2|$ from $4/3$ to $1$ and increases the shortest circumference from $3|\mathbf a_1|$ to $2\sqrt{3}|\mathbf a_1|$.
The larger $4\times4$ (32 sites) torus has periods $\mathbf L_1=4\mathbf a_1$ and $\mathbf L_2=4\mathbf a_2$, increasing the shortest circumference to $4|\mathbf a_1|$.

Following Sec.~\ref{si:numerical-degeneracy}, we denote the splitting of the two lowest states by $w$ and the gap above this pair, including excitations in all magnetization sectors, by $\Delta$.
We also list the gap within their magnetization sector, $\Delta^{(M)}=E_2(M)-E_1(M)$, where $E_j(M)$ are the energies ordered within sector $M$, starting at $j=0$.
The results below are in units of $t_1$.
\begin{equation*}
\begingroup
\setlength{\arraycolsep}{2.7pt}
\begin{array}{lccccc}
\hline\hline
\text{Torus} & M & w & \Delta^{(M)} & \Delta & w/\Delta\\
\hline
4\times3 & -18 & 0.00140 & 0.22982 & 0.06108 & 0.023\\
\text{Tilted} & -18 & 0.00210 & 0.24180 & 0.06640 & 0.032\\
4\times4 & -24 & 0.00618 & 0.23689 & 0.06346 & 0.097\\
\hline\hline
\end{array}
\endgroup
\end{equation*}
The two lowest states remain separated from the rest of the spectrum on all three tori, with $w/\Delta<0.1$.
The gap stays close to $0.06\,t_1$, while the splitting increases from the $4\times3$ (24 sites) to the tilted (24 sites) torus and increases further on the $4\times4$ (32 sites) torus.
These results do not establish that $w$ vanishes while $\Delta$ remains non-zero in the thermodynamic limit.

The smaller $2\times2$ (8 sites) and $3\times2$ (12 sites) tori also select $N/N_{\rm s}=1/4$.
On the $3\times3$ (18 sites) torus, this density is incompatible with integer $N$, and the field selects $N=4$ with a gap of only $0.00255\,t_1$ above the two lowest states.

On the $4\times4$ (32 sites) torus, momentum-resolved ED for $N=7,8,9,10$ gives the ordering
\begin{equation*}
    E_0(-24)<E_1(-24)<E_0(-25).
\end{equation*}
The lowest state outside the pair has $N=7$ ($M=-25$), giving $\Delta\simeq0.06346\,t_1$.
Restricting the calculation to $M=-24$ would instead give $\Delta^{(-24)}\simeq0.23689\,t_1$, overestimating the gap by a factor of $3.73$.

To check this ordering against the uncomputed sectors, we combined the numerical sector minima with bounds on the exchange energy.
The one-particle exchange minimum $\lambda_{\min}\simeq-2.41444$ and particle--hole symmetry of the exchange term give
\begin{equation*}
    E_0(M)\geq hN+\lambda_{\min}\min(N,64-N).
\end{equation*}
This exceeds $E_0(-25)\simeq-0.68710$ for $N\leq6$ and $N\geq33$.
For $11\leq N\leq32$, a stronger bound follows by representing each physical spin as the triplet of two auxiliary spin-$1/2$ degrees of freedom.
Reduction to the ten-particle density matrix preserves the exchange energy per particle.
Writing $f_N=E_0(N-32)-hN$, the all-triplet ten-particle sector has minimum $f_{10}$, while an auxiliary local singlet decouples from exchange and leaves at most nine active particles.
Consequently,
\begin{equation*}
    \frac{f_N}{N}\geq\frac{1}{10}\min\{f_{10},9\lambda_{\min}\}.
\end{equation*}
Taking the ED value $E_0(-22)\simeq0.07661$ as the ten-particle minimum gives $E_0(M)/N\gtrsim0.00766$ throughout this range.
The exclusion of these sectors uses the lowest-eigenvalue assignments of the numerical ED searches.

DMRG calculations on the $4\times4$ (32 sites) torus also gave their lowest variational energy at $N=8$.
Increasing the MPS bond dimension $\chi$ from 1024 to 2048 reduced the residual from $0.06124$ to $0.00853$, still above the splitting $w$.
The two separately optimized states at $\chi=2048$ had an absolute overlap above $0.9999999$ and did not resolve two independent states.
The local and entanglement measurements below therefore use the ED eigenstates.

\subsection{Local indistinguishability and possible nematic order}

We quantified local differences within the two-state subspace by
\begin{equation*}
    \delta_O=\lambda_{\max}(O_{\rm low})-\lambda_{\min}(O_{\rm low}),
\end{equation*}
where $(O_{\rm low})_{mn}=\langle\psi_m|O|\psi_n\rangle$ is the matrix of a local Hermitian observable $O$ in the two lowest energy eigenstates $|\psi_0\rangle,|\psi_1\rangle$ (Sec.~\ref{si:numerical-local-indistinguishability}).
The subscript ``low'' denotes this two-state low-energy subspace.
From the $4\times3$ (24 sites) to the tilted (24 sites) torus, $\max_i\delta_{n_i}$ fell from $0.0118$ to below $5\times10^{-10}$, while the largest $\delta_O$ for a bond energy fell only from $0.0234\,t_1$ to $0.0177\,t_1$.

On the $4\times4$ (32 sites) torus, the small $\delta_{n_i}<2.95\times10^{-11}$ follows from symmetry.
Both low-energy states have zero momentum and are even under sublattice-exchanging inversion, so the projected occupation matrices are identical at every site.
Since $\sum_i n_i=N=8$ in this subspace, $(n_i)_{\rm low}=I_2/4$.
For the double-occupancy operator $D_i=n_i(n_i-1)/2$, we obtained $\delta_{D_i}\simeq2.27\times10^{-5}$.

The largest $\delta_O$ for a bond energy was $0.0178\,t_1$ on this torus, showing no further reduction relative to the tilted (24 sites) torus.
The bond-energy matrices also reveal a finite nematic component, corresponding to unequal bond energies along the three nearest-neighbour directions.
Let $B_1,B_2,B_3$ be the energy operators of the three nearest-neighbour bonds meeting at a site.
We probe this anisotropy with the nematic operator $O_{\rm nem}=B_1-(B_2+B_3)/2$.
Within the zero-momentum subspace, the translation average of $O_{\rm nem}$ used in the calculation has the same matrix elements as the local operator.
The two low-energy states have eigenvalues $1$ and $e^{2\pi i/3}$ under the threefold rotation $C_3$, so each has equal expectation values for $B_1,B_2,B_3$.
The diagonal elements of $O_{\rm nem}$ therefore vanish in the basis of these two energy eigenstates, in which we obtain
\begin{equation*}
    (O_{\rm nem})_{\rm low}\simeq\begin{pmatrix}0&z\\z^*&0\end{pmatrix},
    \qquad |z|\simeq0.011\,t_1.
\end{equation*}
The two superpositions that diagonalize $(O_{\rm nem})_{\rm low}$ have opposite bond anisotropies $\langle O_{\rm nem}\rangle=\pm|z|$, giving $\delta_{O_{\rm nem}}\simeq0.022\,t_1$.
These superpositions are therefore locally distinguishable on the $4\times4$ (32 sites) torus.
The bond-energy differences have not been shown to vanish with increasing system size, so these local measurements do not establish topological ground-state degeneracy.
The finite nematic component also leaves open the possibility of spontaneous $C_3$ symmetry breaking in the thermodynamic limit.

\subsection{Modular data and comparison with semion theory}

We estimated $S$ and the topological spins on the $4\times3$ (24 sites) and tilted (24 sites) tori using the three-cut method of Sec.~\ref{si:numerical-modular-data}.
For each torus, we used three cuts winding along $u=\mathbf L_1$, $v=\mathbf L_2-\mathbf L_1$ and $u+v=\mathbf L_2$, labelled $\mu=1,2,3$, respectively.
Minimizing $S_2$ over normalized superpositions of the two lowest ED eigenstates yielded two MES, $|\Xi_1^{(\mu)}\rangle$ and $|\Xi_2^{(\mu)}\rangle$, on each cut.
Within cut $\mu$, the MES have absolute overlap $\eta_\mu=|\langle\Xi_1^{(\mu)}|\Xi_2^{(\mu)}\rangle|$.
The maximum over the three cuts, $\eta=\max_\mu\eta_\mu$, was $0.0070$ on the $4\times3$ (24 sites) torus and $0.022$ on the tilted (24 sites) torus.
We used the MES overlaps without orthogonalization and did not symmetrize the resulting matrices.

We show the results with the lower-entropy MES labelled $1$ on each cut:
\begin{equation*}
\begin{aligned}
    S_{\rm num}^{(4\times3)}&\simeq
    \begin{pmatrix}
        0.717-0.008i & 0.694+0.008i\\
        0.702+0.008i & -0.715-0.008i
    \end{pmatrix},\\[3pt]
    S_{\rm num}^{(\rm tilted)}&\simeq
    \begin{pmatrix}
        0.693+0.045i & 0.708-0.045i\\
        0.711-0.044i & -0.708+0.089i
    \end{pmatrix}.
\end{aligned}
\end{equation*}
Both matrices are close to
\begin{equation*}
    S_{\rm semion}=\frac1{\sqrt{2}}
    \begin{pmatrix}1&1\\1&-1\end{pmatrix},
\end{equation*}
shared by $U(1)_2$ semion and $U(1)_{-2}$ anti-semion topological orders.
Using the unrounded estimates, we obtain a relative Frobenius-norm difference $\epsilon_S=\|S_{\rm num}-S_{\rm semion}\|_{\rm F}/\|S_{\rm semion}\|_{\rm F}$ of $0.018$ on the $4\times3$ (24 sites) torus and $0.084$ on the tilted (24 sites) torus.

Each cut admits two labellings: the lower-entropy MES can be labelled $1$ and the higher-entropy MES $2$, or vice versa.
We repeated the phase fixing and three-cut extraction of $S$ for all $2^3=8$ combinations of these labellings across the three cuts.
Across these combinations, $\epsilon_S$ ranged from $0.0176$ to $0.0177$ on the $4\times3$ (24 sites) torus and from $0.0410$ to $0.0840$ on the tilted (24 sites) torus.
The estimates remain close to $S_{\rm semion}$ for all label choices, with greater sensitivity on the tilted torus.

The nearly equal magnitudes of the matrix elements give $d_a=S_{1a}/S_{11}\simeq1$ for the non-trivial anyon under the chosen vacuum assignment.
The three-cut phase data give a topological spin close to $+i$ or $-i$, depending on the vacuum and reference MES.
These estimates support a semion interpretation but do not determine the chirality.

On the $4\times4$ (32 sites) torus, changing the width or position of a cylinder at fixed winding preserved essentially the same pair of MES, although their entropy ordering could change.
The three regions $A$ used for this comparison are shaded in the diagram below.
\begin{equation*}
\begin{tikzpicture}[x=12pt,y=12pt,font=\footnotesize\sffamily]
  \definecolor{stripblue}{HTML}{22577C}
  \definecolor{boundaryred}{HTML}{AD4827}
  \foreach \dx/\lo/\hi/\name in
    {0/1/3/Original,6.85/1/2/Half width,13.7/.5/2.5/Shifted}{
    \begin{scope}[shift={(\dx,0)}]
      \node at (3,4.13) {\name};
      \begin{scope}[x={(12pt,0pt)},y={(6pt,10.3923pt)}]
        \fill[stripblue!12] (0,\lo) -- (4,\lo) -- (4,\hi) -- (0,\hi) -- cycle;
        \begin{scope}
          \clip (0,0) -- (4,0) -- (4,4) -- (0,4) -- cycle;
          \foreach \i in {4,...,0}{
            \foreach \j in {4,...,0}{
              \path ({\i+1/3},{\j+1/3}) coordinate (A) ++(1/3,1/3) coordinate (B);
              \draw[black!45,line width=.43pt]
                (A) -- (B) (A) -- ++(-2/3,1/3) (A) -- ++(1/3,-2/3);
              \foreach \s/\site in {1/A,2/B}{
                \pgfmathtruncatemacro{\inside}{(\j+\s/3>\lo) && (\j+\s/3<\hi)}
                \ifnum\inside=1 \fill[stripblue] (\site) circle[radius=1.18pt];
                \else \fill[black!45] (\site) circle[radius=1.03pt];\fi
              }
            }
          }
        \end{scope}
        \draw[black!48,line width=.45pt] (0,0) -- (4,0) -- (4,4) -- (0,4) -- cycle;
        \draw[boundaryred,densely dashed,line width=.7pt]
          (0,\lo) -- (4,\lo) (0,\hi) -- (4,\hi);
      \end{scope}
    \end{scope}
  }
\end{tikzpicture}
\end{equation*}
Halving the width preserved both MES, with absolute overlaps above $0.99999$.
Shifting both boundaries by $-\mathbf a_2/2$ increased the number of nearest-neighbour bonds cut from 8 to 16.
The lowest-entropy states before and after the shift had an absolute overlap of $0.00174$, yet exchanging the labels gave both overlaps above $0.9999$.
The shift thus reversed the entropy ordering of essentially the same two MES.

The entropies and within-cut overlaps $\eta_\mu$ are listed below for these three cuts, a $C_3$ rotation of the original and a diagonal cut along $\mathbf a_1+\mathbf a_2$.
Each row refers to one cut $\mu$, with its MES labelled in order of increasing $S_2$, and $N_A$ is the number of sites in $A$.
\begin{equation*}
\begingroup
\setlength{\arraycolsep}{3.8pt}
\begin{array}{lcccc}
\hline\hline
\text{Cut} & N_A & S_2(\Xi_1) & S_2(\Xi_2) & \eta_\mu\\
\hline
\text{Original} & 16 & 2.07462 & 2.42556 & 0.00425\\
\text{Half width} & 8 & 2.04401 & 2.38540 & 0.00390\\
\text{Shifted} & 16 & 3.31454 & 3.32192 & 0.00796\\
C_3\text{ rotation} & 16 & 2.07462 & 2.42556 & 0.00425\\
\text{Diagonal} & 16 & 4.75160 & 4.77942 & 0.10948\\
\hline\hline
\end{array}
\endgroup
\end{equation*}
The rotated cut reproduces the original entropies and overlap.
On the diagonal cut, however, $\eta_\mu\simeq0.109$ is substantially larger and limits the accuracy of modular estimates from these MES on the $4\times4$ (32 sites) torus.

The isolated pair of low-energy states and the modular estimates on the $4\times3$ (24 sites) and tilted (24 sites) tori provide finite-size evidence consistent with semion topological order.
The thermodynamic phase remains unresolved, since the available calculations do not establish whether the splitting $w$ and the local bond differences vanish as the system size increases while the excitation gap $\Delta$ remains finite.

\section{Two-component boson model with numerical signatures of \texorpdfstring{$SU(3)_1$}{SU(3)1} topological order}
\label{si:sparse-contact-bosons}

In a separate search, the agent investigated whether two boson species moving on different lattices can form a joint fractional Hall state through interactions at only a sparse set of shared sites~\cite{AutoTQFT}.
The construction uses two relatively rotated square lattices, as in proposals for interaction-coupled optical lattices~\cite{ZengZhuHe2025}, with an imposed magnetic flux.
The two species interact only where their lattice sites coincide, which occurs at one site in five on each lattice.
Numerical assessment yielded finite-size signatures consistent with the Halperin $(221)$ state~\cite{Halperin1983}, a two-component fractional Hall state with intrinsic $SU(3)_1$ topological order~\cite{ArdonneSchoutens1999}.

\subsection{Lattice geometry and boson Hamiltonian}

Let $A$ and $B$ denote two separately conserved boson species.
Their square lattices $\Lambda_A$ and $\Lambda_B$ share the origin.
In a common Cartesian coordinate system, their primitive vectors are
\begin{equation}
\begin{aligned}
    \mathbf a_1&=\tfrac15(2,1),&\mathbf a_2&=\tfrac15(-1,2),\\
    \mathbf b_1&=\tfrac15(2,-1),&\mathbf b_2&=\tfrac15(1,2).
\end{aligned}
\label{SI_Eq:sparse-contact-lattice-vectors}
\end{equation}
The common sites form the integer square lattice, $\Lambda_A\cap\Lambda_B=\mathbb Z^2$.
Each unit cell of this common lattice contains five sites of each species lattice, with one shared site.

The reference optical-lattice construction has hopping within each species lattice and density interactions within and between the lattices~\cite{ZengZhuHe2025}.
In our notation, these terms take the form
\begin{equation}
\begin{aligned}
    H_{\rm ref}={}&-t\sum_{\sigma}\sum_{\langle\mathbf r,\mathbf r'\rangle_\sigma}
    \left(b_{\sigma,\mathbf r'}^\dagger b_{\sigma,\mathbf r}+\mathrm{h.c.}\right)\\
    &+\sum_{\sigma}\sum_{\mathbf r\in\Lambda_\sigma}
    \frac{U_\sigma}{2}n_{\sigma,\mathbf r}(n_{\sigma,\mathbf r}-1)\\
    &+\sum_{\sigma}\sum_{\langle\mathbf r,\mathbf r'\rangle_\sigma}
    V_\sigma n_{\sigma,\mathbf r}n_{\sigma,\mathbf r'}\\
    &+\sum_{\mathbf r\in\Lambda_A}\sum_{\mathbf r'\in\Lambda_B}
    V_{AB}(\mathbf r,\mathbf r')n_{A,\mathbf r}n_{B,\mathbf r'},
\end{aligned}
\label{SI_Eq:sparse-contact-reference}
\end{equation}
where $b_{\sigma,\mathbf r}$ annihilates a boson, $n_{\sigma,\mathbf r}=b_{\sigma,\mathbf r}^\dagger b_{\sigma,\mathbf r}$, and $\langle\mathbf r,\mathbf r'\rangle_\sigma$ counts each nearest-neighbour bond once.
Here $U_\sigma$ and $V_\sigma$ are the onsite and nearest-neighbour intraspecies repulsions, while the interspecies repulsion $V_{AB}$ depends on the overlap of the localized orbitals.

Starting from this reference construction, the agent proposed a model with magnetic flux through both lattices and interspecies repulsion only at their shared sites.
The hopping acquires Peierls phases, while $U_A,U_B\to\infty$ and $V_A=V_B=0$.
The interspecies repulsion $V_{AB}$ is taken to infinity for $\mathbf r=\mathbf r'$ at shared sites and set to zero otherwise.
These hard-core constraints give the local states $|0\rangle$ and $|\sigma\rangle$ at a site unique to species $\sigma=A,B$, and $|0\rangle$, $|A\rangle$ and $|B\rangle$ at a shared site.
With $c_{\sigma,\mathbf r}=|0\rangle\langle\sigma|$ acting in these local spaces, the proposed Hamiltonian is
\begin{equation}
    H=-t\sum_{\sigma=A,B}\sum_{\mathbf r\in\Lambda_\sigma}
    \sum_{\mathbf d\in D_\sigma}
    \left[e^{i\alpha(\mathbf r,\mathbf d)}
    c_{\sigma,\mathbf r+\mathbf d}^{\dagger}c_{\sigma,\mathbf r}
    +\mathrm{h.c.}\right],
    \label{SI_Eq:sparse-contact-hamiltonian}
\end{equation}
where $D_A=\{\mathbf a_1,\mathbf a_2\}$ and $D_B=\{\mathbf b_1,\mathbf b_2\}$.
Particles hop only within their respective lattices, and crossings of bonds do not introduce additional interactions.
The diagram below shows the two hopping networks, with filled blue and open teal circles for sites unique to $A$ and $B$, respectively, and black circles for shared sites.
The dashed square marks a unit cell of the common lattice.
\begin{equation*}
\begin{tikzpicture}[x=48pt,y=48pt,font=\footnotesize,
    gridA/.style={draw=blue!65!black,line width=.45pt},
    gridB/.style={draw=teal!75!black,line width=.45pt}]
  \begin{scope}
    \clip (-.55,-.55) rectangle (1.55,1.55);
    \foreach \m in {-5,...,5}{
      \foreach \n in {-5,...,5}{
        \draw[gridA,opacity=.45] ({(2*\m-\n)/5},{(\m+2*\n)/5})
          -- ++(.4,.2);
        \draw[gridA,opacity=.45] ({(2*\m-\n)/5},{(\m+2*\n)/5})
          -- ++(-.2,.4);
        \draw[gridB,opacity=.45] ({(2*\m+\n)/5},{(-\m+2*\n)/5})
          -- ++(.4,-.2);
        \draw[gridB,opacity=.45] ({(2*\m+\n)/5},{(-\m+2*\n)/5})
          -- ++(.2,.4);
      }
    }
    \draw[black!60,densely dashed,line width=.6pt] (0,0) rectangle (1,1);
    \foreach \m in {-5,...,5}{
      \foreach \n in {-5,...,5}{
        \pgfmathtruncatemacro{\sharedA}{mod(\m+2*\n,5)==0}
        \ifnum\sharedA=0
          \fill[blue!65!black] ({(2*\m-\n)/5},{(\m+2*\n)/5}) circle[radius=1.35pt];
        \fi
        \pgfmathtruncatemacro{\sharedB}{mod(-\m+2*\n,5)==0}
        \ifnum\sharedB=0
          \draw[gridB,fill=white] ({(2*\m+\n)/5},{(-\m+2*\n)/5}) circle[radius=1.45pt];
        \fi
      }
    }
    \foreach \x in {0,1}{\foreach \y in {0,1}{
      \fill[black!85] (\x,\y) circle[radius=2pt];
    }}
  \end{scope}
  \fill[blue!65!black] (1.9,1.05) circle[radius=1.6pt];
  \node[right] at (2.02,1.05) {$A$ site: $|0\rangle,|A\rangle$};
  \draw[gridB,fill=white] (1.9,.52) circle[radius=1.7pt];
  \node[right] at (2.02,.52) {$B$ site: $|0\rangle,|B\rangle$};
  \fill[black!85] (1.9,-.01) circle[radius=2pt];
  \node[right,align=left] at (2.02,-.01) {Shared site:\\$|0\rangle,|A\rangle,|B\rangle$};
\end{tikzpicture}
\end{equation*}

For the numerical calculations, we set $t=1$ as the energy unit and choose the Peierls phases to give a positive flux $\phi=3/20$, in units of the flux quantum, through every elementary square of either species lattice.
The oriented product of hopping phases around each square is therefore $e^{2\pi i\phi}$.
We fix the density of each species at $1/20$ per site of its own lattice, giving a filling of $1/3$ per flux quantum for each species and a total filling $\nu=2/3$.
The hard-core constraints are imposed exactly throughout these calculations, and their replacement by finite repulsions was not investigated.

\subsection{Low-energy spectrum and local observables}

We imposed the same periodic identifications, $\mathbf r\sim\mathbf r+\mathbf P$ and $\mathbf r\sim\mathbf r+\mathbf Q$, on both $\Lambda_A$ and $\Lambda_B$, so that the two species occupy their respective lattices on a common torus.
In Cartesian coordinates, the common period vectors are $\mathbf P=(2,2)$ and $\mathbf Q=(-2,2)$ for the square torus, and $\mathbf P=(3,2)$ and $\mathbf Q=(-3,2)$ for the oblique torus.
The square torus has 40 sites on each lattice and eight sites shared by the two lattices, giving 72 distinct spatial sites, with $N_A=N_B=2$ and six flux quanta.
The oblique torus has 60 sites on each lattice and twelve shared sites, giving 108 distinct spatial sites, with $N_A=N_B=3$ and nine flux quanta.

For both tori, we calculated the low-energy eigenstates of the full hard-core Hamiltonian in Eq.~\eqref{SI_Eq:sparse-contact-hamiltonian} at the specified particle numbers and zero boundary twists.
We checked the final eigenstate residuals by applying the original hopping Hamiltonian and used bounds on unreturned energy levels in all allowed symmetry sectors to verify the ordering of the lowest states.
The residuals of the three lowest states were below $1.8\times10^{-14}t$ and $4.6\times10^{-10}t$ on the square and oblique tori, respectively.

Both spectra contain a group of three low-lying states separated from higher excitations.
Ordering the energies as $E_0\le E_1\le\cdots$, we define their splitting as $w=E_2-E_0$ and the gap to the next state as $\Delta=E_3-E_2$.
We obtained
\begin{equation*}
\begingroup
\setlength{\arraycolsep}{3.5pt}
\begin{array}{lccc}
\hline\hline
\text{Torus} & w/t & \Delta/t & w/\Delta\\
\hline
\text{Square (72 sites)} & 0.00414105 & 0.01766105 & 0.23447\phantom{0}\\
\text{Oblique (108 sites)} & 0.00019958 & 0.02741124 & 0.007281\\
\hline\hline
\end{array}
\endgroup
\end{equation*}
On the oblique (108 sites) torus, the residual-based uncertainties in $w$ and $\Delta$ are below $8.6\times10^{-10}t$ and $1.6\times10^{-8}t$, respectively, well below the resolved energy differences.
The number of low-lying states agrees with the torus ground-state degeneracy predicted for the Halperin $(221)$ state~\cite{ZengZhuSheng2017}.

We next tested local indistinguishability using the species occupations $n_{\sigma,\mathbf r}$ and the Hermitian hopping term on each nearest-neighbour bond in Eq.~\eqref{SI_Eq:sparse-contact-hamiltonian}.
For each observable, we evaluated its matrix $O_{\rm low}$ in the three-state subspace and the operator norm $\|O_{\rm low}-\Tr(O_{\rm low})I_3/3\|$, as described in Sec.~\ref{si:numerical-local-indistinguishability}.
The largest norm over all species occupations was $0.012593$ on the square (72 sites) torus and $0.003189$ on the oblique (108 sites) torus.
The corresponding maxima for the bond energies were $0.026924t$ and $0.007489t$.

The larger, oblique torus has both a smaller relative splitting $w/\Delta$ and smaller local differences, although local measurements still distinguish states within each low-energy subspace.
Since the two tori differ in both size and shape, these results do not establish whether the splitting and local differences vanish while a finite gap survives in the thermodynamic limit.

\subsection{Hall response to independent species twists}

The agent selected the species-resolved Hall response to test whether the sparse interspecies contacts support a joint Hall state.
For two independent components, twisting the boundary conditions of one species produces no Hall response in the other.
For the Halperin $(221)$ state, the theoretical Chern numbers of its three-dimensional ground-state subspace are $C_{AA}=2$ and $C_{AB}=-1$~\cite{ZengZhuSheng2017}.
The corresponding Hall response averaged over the three ground states and boundary twists is $C_{\sigma\tau}/3$, where $\sigma,\tau\in\{A,B\}$ label the two boson species~\cite{NiuThoulessWu1985}.

Starting from the three low-lying states identified at zero boundary twists, we followed the subspace spanned by these states as the boundary conditions were varied.
For species $\sigma=A,B$, the angles $\theta_{\sigma,P}$ and $\theta_{\sigma,Q}$ specify additional boundary phases along the torus cycles $\mathbf P$ and $\mathbf Q$, respectively.
For each selected pair $\sigma,\tau\in\{A,B\}$, we varied $\boldsymbol\theta=(\theta_{\sigma,P},\theta_{\tau,Q})$ over $[0,2\pi)^2$, keeping the other two twists at zero.
We checked that the three low-lying states remained separated from higher states throughout each twist plane.
At each $\boldsymbol\theta$, let $\{|\psi_m(\boldsymbol\theta)\rangle\}_{m=0}^2$ be an orthonormal basis for this subspace.
Following Ref.~\cite{FukuiHatsugaiSuzuki2005}, we discretized each twist plane and formed the overlap matrices between neighbouring grid points,
\begin{equation*}
    M_{mn}(\boldsymbol\theta,\boldsymbol\theta')
    =\langle\psi_m(\boldsymbol\theta)|\psi_n(\boldsymbol\theta')\rangle.
\end{equation*}
For each grid plaquette, we multiplied the determinants of these matrices along the oriented loop $+\theta_{\sigma,P},+\theta_{\tau,Q},-\theta_{\sigma,P},-\theta_{\tau,Q}$.
Summing the principal phases of these products and dividing by $2\pi$ gives the integer Chern number $C_{\sigma\tau}$ of this subspace.

We computed $C_{\sigma\tau}$ on the two lattice geometries discussed above.
On the square (72 sites) torus, $C_{AA}=2$ and $C_{AB}=-1$ were unchanged when the twist grid was refined from $8\times8$ to $16\times16$.
The minimum gaps above the three low-lying states on the finer grid were $0.017661t$ and $0.014032t$ on the $AA$ and $AB$ planes, respectively.

On the oblique (108 sites) torus, we evaluated only $C_{AB}$ on a $32\times32$ grid, obtaining $C_{AB}=-1$.
Here the overlaps were evaluated using trial states satisfying the hard-core constraints imposed by the infinite onsite repulsions specified above.
Numerical error bounds confirmed this Chern number for the physical low-energy subspace and gave a lower bound of approximately $0.01606t$ on the gap throughout the twist plane.

These numerically obtained Chern numbers agree with the Halperin $(221)$ predictions.

\subsection{MES overlaps and comparison with \texorpdfstring{$SU(3)_1$}{SU(3)1} theory}

We used the three-cut method of Sec.~\ref{si:numerical-modular-data} to estimate the modular matrix $S$ from the three low-lying states at zero boundary twists on the oblique (108 sites) torus.
We chose three cylindrical regions with boundaries parallel to $\mathbf P$, $\mathbf Q$ and $\mathbf P+\mathbf Q$.
With $\mathbf r=x\mathbf P+y\mathbf Q$ and $0\le x,y<1$, these regions are defined by $0\le y<1/2$, $0\le x<1/2$ and $0\le(y-x)\bmod1<1/2$, respectively.
They contain 54, 54 and 56 spatial sites.
At a site shared by the two lattices, the complete local space $\{|0\rangle,|A\rangle,|B\rangle\}$ is assigned to one side of the cut.

For each cut, minimizing $S_2$ over normalized complex superpositions of the three low-lying states yielded three isolated local minima, without imposing mutual orthogonality.
We label the corresponding MES $|\Xi_1\rangle$, $|\Xi_2\rangle$ and $|\Xi_3\rangle$ in order of increasing $S_2$, with entropies
\begin{equation*}
\begin{array}{lccc}
\hline\hline
\text{Cut direction} & S_2(\Xi_1) & S_2(\Xi_2) & S_2(\Xi_3)\\
\hline
\mathbf P & 2.944526 & 2.978577 & 2.990270\\
\mathbf Q & 2.944526 & 2.978577 & 2.990270\\
\mathbf P+\mathbf Q & 3.380572 & 3.386309 & 3.490074\\
\hline\hline
\end{array}
\end{equation*}
The overlap magnitudes between MES for different cut directions were close to $1/\sqrt3$.

Using the ordering shown in the table, we obtained the following three-cut estimate from the raw MES overlaps, without orthogonalizing the states or symmetrizing the matrix:
\begin{equation*}
    S_{\rm num}\simeq
    \begin{pmatrix}
        0.578 & 0.578+0.001i & 0.576-0.001i\\
        0.577 & -0.285-0.499i & -0.294+0.500i\\
        0.577 & -0.295+0.499i & -0.283-0.502i
    \end{pmatrix}.
\end{equation*}
For the same orientation of the three-cut overlaps, the theoretical $SU(3)_1$ matrix is
\begin{equation*}
    S_{SU(3)_1}=\frac1{\sqrt3}
    \begin{pmatrix}
        1&1&1\\
        1&\omega^{-1}&\omega\\
        1&\omega&\omega^{-1}
    \end{pmatrix},\qquad \omega=e^{2\pi i/3}.
\end{equation*}
Comparing the full complex matrices before rounding gives the relative error $\epsilon_S=\|S_{\rm num}-S_{SU(3)_1}\|_{\rm F}/\|S_{SU(3)_1}\|_{\rm F}=0.00660$.

To assess sensitivity to the cut geometry, we varied the position and width of the cylinders while keeping their directions fixed.
The MES sets remained nearly unchanged, although their ordering by entropy could change.
Across all tested cuts, the largest absolute overlap between distinct MES on the same cut was $0.00248$.
To test sensitivity to the reference MES used to fix the overlap phases, we repeated the extraction with each of the three MES placed first in each basis, giving $3^3=27$ combinations across the three cuts.
For all these choices and the tested cylinder positions and widths, the maximum entrywise difference from $S_{SU(3)_1}$ remained below $0.01143$.

The MES extraction does not uniquely assign the vacuum or determine the topological spins and $T$ matrix.
The three-state spectrum, species-resolved Hall responses and spatial MES overlaps together provide finite-size evidence consistent with a joint $(221)$ Hall state supported by sparse interspecies contacts.
The largest torus contains only six particles, and the realization of $SU(3)_1$ topological order in the thermodynamic limit remains open.

\newpage
\endgroup

\addtocontents{toc}{\protect\inSIcontentsfalse}
\hypersetup{bookmarksnumbered=false}
\setcounter{secnumdepth}{0}

\PrintPartBibliography{si}{Supplementary references}

\end{document}

%% file: category-diagrams.tex
\definecolor{FusionInk}{HTML}{252D36}
\definecolor{FusionIndex}{HTML}{405565}
\definecolor{FusionIntermediate}{HTML}{954532}
\colorlet{TorusCycleInk}{black!59}

\newcommand{\CategoryDiagram}[2]{%
  \vcenter{\hbox{%
    \begin{tikzpicture}[
      x=1bp,y=1bp,line cap=round,line join=round,
      every node/.style={inner sep=0pt,text=FusionInk,font=\normalsize},
      #1]
      #2%
    \end{tikzpicture}%
  }}%
}

\tikzset{
  fusion tree/.style={x=.89bp,y=-.89bp,draw=FusionInk,line width=.73bp},
  fusion channel/.style={text=FusionIndex,font=\small},
  fusion label/.style={text=FusionIntermediate},
  fusion internal edge/.style={draw=FusionIntermediate,line width=1.04bp},
  fusion arrow/.style={
    line width=.75bp,shorten <=2.35bp,shorten >=2.55bp,
    -{Stealth[length=4.4bp,width=3.4bp]}
  }
}

\newcommand{\DrawQutritBranch}[2][east]{%
  \draw (-16,0) -- (-8,11) -- (0,0) (16,0) -- (0,22);
  \draw[fusion internal edge] (-8,11) -- (0,22);
  \fill[FusionInk] (-8,11) circle[radius=1bp] (0,22) circle[radius=1bp];
  \node[fusion label,anchor=#1] at (-8,18) {$#2$};
}

\newcommand{\DrawQutritCrossing}[1]{%
  \begin{scope}[shift={(#1,0)}]
    \draw (-8,-17) .. controls (-8,-10) and (8,-7) .. (8,0);
    \draw[preaction={draw=white,line width=3.4bp,line cap=butt}]
      (8,-17) .. controls (8,-10) and (-8,-7) .. (-8,0);
  \end{scope}%
}

\newcommand{\DrawQutritExchange}[1]{%
  \foreach \pos in {-16,0,16} {
    \node at (\pos,-34) {$a$};
    \draw (\pos,-28) -- (\pos,-25) (\pos,-8) -- (\pos,0);
  }
  \begin{scope}[shift={(0,-8)}]
    \ifnum#1=1\relax
      \DrawQutritCrossing{-8}
      \draw (16,-17) -- (16,0);
    \else
      \draw (-16,-17) -- (-16,0);
      \DrawQutritCrossing{8}
    \fi
  \end{scope}
}

\newcommand{\QutritFusionTree}[1][0]{%
  \CategoryDiagram{fusion tree,x=1.2bp,y=-1.2bp}{%
    \ifnum#1=0\relax
      \foreach \pos in {-16,0,16} \node at (\pos,-6) {$a$};
    \else
      \DrawQutritExchange{#1}
    \fi
    \DrawQutritBranch{e_j}
    \draw (0,22) -- (0,33);
    \node at (0,39) {$c$};
  }%
}

\newcommand{\TwoQutritFusionTree}[5]{%
  \CategoryDiagram{fusion tree}{%
    \foreach \pos in {-40,-24,-8,8,24,40} \node at (\pos,-23) {$a$};
    \foreach \pos in {-40,-24,24,40} \draw (\pos,-17) -- (\pos,0);
    #1%
    \foreach \offset/\outcome in {-24/e_j,24/#2} {
      \begin{scope}[shift={(\offset,0)}]
        \DrawQutritBranch{\outcome}
      \end{scope}
    }
    \draw (-24,22) -- (-24,34) -- (0,49) -- (24,34) -- (24,22)
          (0,49) -- (0,60);
    \node at (-31,28) {$#3$};
    \node at (31,28) {$#4$};
    \fill[FusionInk] (0,49) circle[radius=1bp];
    \node[fusion channel] at (7,51) {$#5$};
    \node at (0,66) {$t$};
  }%
}

\newcommand{\UncrossedTwoQutritTree}[4]{%
  \TwoQutritFusionTree{%
    \draw (-8,-17) -- (-8,0) (8,-17) -- (8,0);
  }{#1}{#2}{#3}{#4}%
}

\newcommand{\CrossedTwoQutritTree}{%
  \TwoQutritFusionTree{%
    \begin{scope}[xscale=-1]
      \DrawQutritCrossing{0}
    \end{scope}
  }{e_k}{c}{c}{\mu}%
}

\newcommand{\TwoQutritExpansion}{%
  \CrossedTwoQutritTree
  =\sum_{x,y,b,\nu}\psi_{xyb\nu}\,
  \UncrossedTwoQutritTree{b}{x}{y}{\nu}%
}

\newcommand{\IntermediateExchangeTree}[3]{%
  \CategoryDiagram{fusion tree,x=.98bp,y=-.98bp}{%
    \ifnum#3=1\relax
      \DrawQutritExchange{#1}
      \ifnum#1=1\relax
        \node[anchor=east] at (-17,-17) {$\sigma_1$};
      \else
        \node[anchor=west] at (17,-17) {$\sigma_2$};
      \fi
    \else
      \foreach \pos in {-16,0,16} {
        \node at (\pos,-34) {$a$};
        \draw (\pos,-28) -- (\pos,0);
      }
    \fi
    \ifnum#1=1\relax
      \DrawQutritBranch{#2}
    \else
      \begin{scope}[xscale=-1]
        \DrawQutritBranch[west]{#2}
      \end{scope}
    \fi
    \draw (0,22) -- (0,33);
    \node at (0,39) {$x$};
  }%
}

\newcommand{\IntermediateExchanges}{%
  \IntermediateExchangeTree{1}{e_j}{1}=R_{e_j}^{aa}\,\IntermediateExchangeTree{1}{e_j}{0}
  \quad
  \IntermediateExchangeTree{2}{e'}{1}=R_{e'}^{aa}\,\IntermediateExchangeTree{2}{e'}{0}%
}

\newcommand{\TwoQutritBraid}{%
  \CategoryDiagram{fusion tree,x=1bp,y=-1bp}{%
    \foreach \x in {-40,-24,-8,8,24,40} {
      \node at (\x,46) {$a$};
      \node at (\x,-46) {$a$};
    }
    \foreach \x in {-40,-24,24,40}
      \draw (\x,40) -- (\x,-40);
    \foreach \x in {-8,8} {
      \draw (\x,40) -- (\x,34) (\x,17) -- (\x,-17) (\x,-34) -- (\x,-40);
    }
    \begin{scope}[shift={(0,34)},xscale=-1]
      \DrawQutritCrossing{0}
    \end{scope}
    \begin{scope}[shift={(0,-17)}]
      \DrawQutritCrossing{0}
    \end{scope}
    \draw[draw=FusionIndex,fill=FusionIndex!5] (-48,-9.5) rectangle (0,9.5);
    \node at (-24,0) {braid};
    \node[anchor=west] at (51,25.5) {$\sigma_3^{-1}$};
    \node[anchor=west] at (51,-25.5) {$\sigma_3$};
    \draw[draw=FusionIndex,-{Stealth[length=4.5bp,width=3.5bp]}] (-62,32) -- (-62,-32);
    \node[rotate=90,text=FusionIndex,font=\small] at (-71,0) {time};
  }%
}

\newcommand{\FullTwistFusionTree}[1]{%
  \CategoryDiagram{fusion tree,x=1bp,y=-1bp}{%
    \ifnum#1=1\relax
      \draw[draw=FusionIndex,-{Stealth[length=4.5bp,width=3.5bp]}] (-39,-7) -- (-39,-77);
      \node[rotate=90,text=FusionIndex,font=\small] at (-47,-42) {time};
      \begin{scope}[shift={(0,-6)},yscale=-1,line width=1.13bp]
        \foreach \angle/\ink in {150/TwistBlue,270/FusionInk,30/TwistRed}{
          \draw[draw=\ink] plot[variable=\t,domain=0:360,samples=73]
            ({16*cos(\angle+\t)/sin(60)},{\t/5});
        }
        \foreach \angle/\ink/\lo/\hi in {270/FusionInk/0/60,150/TwistBlue/60/180,
            30/TwistRed/180/300,270/FusionInk/300/360}{
          \draw[draw=\ink,preaction={draw=white,line width=3.55bp,line cap=butt}]
            plot[variable=\t,domain=\lo:\hi,samples=25]
            ({16*cos(\angle+\t)/sin(60)},{\t/5});
        }
        \foreach \y in {6,30,54}{
          \node[anchor=west,font=\small] at (20,\y) {$\sigma_2$};
          \node[anchor=east,font=\small] at (-20,\y+12) {$\sigma_1$};
        }
      \end{scope}
    \fi
    \foreach \pos/\ink in {-16/TwistBlue,0/FusionInk,16/TwistRed}{
      \ifnum#1=0\relax
        \draw[draw=\ink,line width=1.13bp] (\pos,-78) -- (\pos,-6);
      \fi
      \node[text=\ink] at (\pos,-85) {$a$};
      \draw (\pos,-6) -- (\pos,0);
      \fill[\ink] (\pos,-78) circle[radius=1.42bp] (\pos,-6) circle[radius=1.42bp];
    }
    \DrawQutritBranch{e}
    \draw (0,22) -- (0,33);
    \node at (0,39) {$z$};
  }%
}

\newcommand{\ThreeAnyonFullTwist}{%
  \begingroup
  \definecolor{TwistBlue}{HTML}{306599}
  \colorlet{TwistRed}{FusionIntermediate!85!red}
  \FullTwistFusionTree{1}\quad=\quad\frac{\theta_z}{\theta_a^3}\quad
  \FullTwistFusionTree{0}%
  \endgroup
}

\newcommand{\DrawFusionVertex}[1]{%
  \draw (-12,-13) -- (0,2) -- (12,-13)
        (0,2) -- (0,15);
  \fill[FusionInk] (0,2) circle[radius=1bp];
  \node at (0,21) {$c$};
  \node[fusion channel] at (7,4) {$#1$};
}

\newcommand{\FusionVertex}{%
  \CategoryDiagram{fusion tree}{%
    \node at (-12,-19) {$a$};
    \node at (12,-19) {$b$};
    \DrawFusionVertex{\mu}
  }%
}

\newcommand{\LabelledFusionTree}[4]{%
  \CategoryDiagram{fusion tree}{%
    \begin{scope}[xscale=#1]
      \draw (-19,-18) -- (-9.5,-4) -- (0,-18)
            (19,-18) -- (0,10) -- (0,22);
      \draw[fusion internal edge] (-9.5,-4) -- (0,10);
      \fill[FusionInk] (-9.5,-4) circle[radius=1bp];
      \fill[FusionInk] (0,10) circle[radius=1bp];
      \node[fusion channel] at (-16.6,-2) {$#3$};
      \node[fusion channel] at (6.7,13) {$#4$};
    \end{scope}
    \node at (-19,-25) {$a$};
    \node at (0,-25) {$b$};
    \node at (19,-25) {$c$};
    \node at (0,29) {$d$};
    \node[fusion label] at (0,-1.5) {$#2$};
  }%
}

\newcommand{\LeftFusionTree}{\LabelledFusionTree{1}{x}{\mu}{\nu}}
\newcommand{\RightFusionTree}{\LabelledFusionTree{-1}{y}{\rho}{\sigma}}

\newcommand{\FourAnyonTree}[4]{%
  \begin{scope}[shift={#1}]
    \foreach \pos/\anyon in {-15/a,-5/b,5/c,15/d} {
      \coordinate (\anyon) at (\pos,-8);
      \node[font=\fontsize{8.5}{10}\selectfont] at (\pos,-13.3) {$\anyon$};
    }
    \coordinate (u) at #2;
    \coordinate (v) at #3;
    \coordinate (root) at (0,10);
    #4
    \draw (root) -- (0,15);
    \foreach \vertex in {u,v,root}
      \fill[FusionInk] (\vertex) circle[radius=.96bp];
  \end{scope}%
}

\newcommand{\FusionPentagon}{%
  \CategoryDiagram{fusion tree,x=1bp,y=-1bp}{%
    \coordinate (L) at (-59,-10);
    \coordinate (T) at (0,-42);
    \coordinate (R) at (59,-10);
    \coordinate (BL) at (-36.5,42);
    \coordinate (BR) at (36.5,42);
    \foreach \corner in {L,T,R,BL,BR}
      \fill[FusionIndex] (\corner) circle[radius=1.1bp];

    \foreach \src/\dst/\lx/\ly in {L/T/-25/-18,T/R/25/-18,
        L/BL/-39/12,BL/BR/0/33,BR/R/39/12} {
      \draw[fusion arrow,draw=FusionIndex] (\src) -- (\dst);
      \node[text=FusionIndex] at (\lx,\ly) {$F$};
    }

    \FourAnyonTree{(-85,-10)}{(-10,-2)}{(-5,4)}{%
      \draw (a) -- (u) -- (b) (c) -- (v) (d) -- (root);
      \draw[fusion internal edge] (u) -- (v) -- (root);
    }
    \FourAnyonTree{(0,-62)}{(-10,-2)}{(10,-2)}{%
      \draw (a) -- (u) -- (b) (c) -- (v) -- (d);
      \draw[fusion internal edge] (u) -- (root) -- (v);
    }
    \FourAnyonTree{(85,-10)}{(10,-2)}{(5,4)}{%
      \draw (a) -- (root) (b) -- (v) (c) -- (u) -- (d);
      \draw[fusion internal edge] (u) -- (v) -- (root);
    }
    \FourAnyonTree{(-36.5,63)}{(0,-2)}{(-5,4)}{%
      \draw (a) -- (v) (b) -- (u) -- (c) (d) -- (root);
      \draw[fusion internal edge] (u) -- (v) -- (root);
    }
    \FourAnyonTree{(36.5,63)}{(0,-2)}{(5,4)}{%
      \draw (a) -- (root) (b) -- (u) -- (c) (d) -- (v);
      \draw[fusion internal edge] (u) -- (v) -- (root);
    }
  }%
}

\newcommand{\ExchangeTree}[2]{%
  \CategoryDiagram{fusion tree}{%
    \node at (-12,-38) {$a$};
    \node at (12,-38) {$b$};
    #2
    \DrawFusionVertex{#1}
  }%
}

\newcommand{\BraidedFusionVertex}{%
  \ExchangeTree{\nu}{%
    \draw (-12,-31) .. controls (-12,-23) and (12,-21) .. (12,-13);
    \draw[preaction={draw=white,line width=3.4bp,line cap=butt}]
      (12,-31) .. controls (12,-23) and (-12,-21) .. (-12,-13);
  }%
}

\newcommand{\UnbraidedFusionVertex}{%
  \ExchangeTree{\mu}{%
    \draw (-12,-31) -- (-12,-13) (12,-31) -- (12,-13);
  }%
}

\newcommand{\ThreeAnyonTree}[5]{%
  \begin{scope}[shift={#1},every node/.append style={font=\fontsize{8.5}{10}\selectfont}]
    \node at (-12,-12) {$#2$};
    \node at (0,-12) {$#3$};
    \node at (12,-12) {$#4$};
    \begin{scope}[xscale=#5]
      \draw (-12,-6.8) -- (-6,.6) -- (0,-6.8)
            (12,-6.8) -- (0,8) -- (0,14);
      \draw[fusion internal edge] (-6,.6) -- (0,8);
      \fill[FusionInk] (-6,.6) circle[radius=.96bp];
      \fill[FusionInk] (0,8) circle[radius=.96bp];
    \end{scope}
  \end{scope}%
}

\newcommand{\BraidingHexagon}{%
  \CategoryDiagram{fusion tree,x=1bp,y=-1bp}{%
    \coordinate (L) at (-64,0);
    \coordinate (TL) at (-32,-42);
    \coordinate (TR) at (32,-42);
    \coordinate (R) at (64,0);
    \coordinate (BL) at (-32,42);
    \coordinate (BR) at (32,42);
    \foreach \corner in {L,TL,TR,R,BL,BR}
      \fill[FusionIndex] (\corner) circle[radius=1.1bp];

    \ThreeAnyonTree{(-88,0)}{a}{b}{c}{1}
    \ThreeAnyonTree{(-32,-62.5)}{b}{a}{c}{1}
    \ThreeAnyonTree{(32,-62.5)}{b}{a}{c}{-1}
    \ThreeAnyonTree{(88,0)}{b}{c}{a}{-1}
    \ThreeAnyonTree{(-32,63)}{a}{b}{c}{-1}
    \ThreeAnyonTree{(32,63)}{b}{c}{a}{1}

    \foreach \src/\dst/\lx/\ly in {L/TL/-38/-14,TR/R/38/-14,BL/BR/0/32} {
      \draw[fusion arrow,draw=FusionIntermediate] (\src) -- (\dst);
      \node[text=FusionIntermediate] at (\lx,\ly) {$R^{\pm}$};
    }
    \foreach \src/\dst/\lx/\ly in {TL/TR/0/-33,L/BL/-40/15,BR/R/40/15} {
      \draw[fusion arrow,draw=FusionIndex] (\src) -- (\dst);
      \node[text=FusionIndex] at (\lx,\ly) {$F$};
    }
  }%
}

\newcommand{\MutualBraiding}{%
  \CategoryDiagram{%
    strand/.style={line width=1.13bp},
    overcrossing/.style={preaction={draw=white,line width=4bp}}
  }{%
    \draw[strand,draw=FusionIntermediate] (0,0) circle[radius=19bp];
    \fill[FusionIntermediate,shift={(53:19bp)},rotate=143]
      (2.7,0) -- (-2.5,2.08) -- (-1.35,0) -- (-2.5,-2.08) -- cycle;
    \fill[FusionIndex] (0,0) circle[radius=1.8bp];
    \fill[FusionIntermediate] (19,0) circle[radius=1.8bp];
    \node[text=FusionIndex,anchor=base] at (0,4.2) {$a$};
    \node[text=FusionIntermediate,anchor=base] at (26,-2.9) {$b$};
    \begin{scope}[shift={(100,0)}]
      \draw[draw=FusionInk,line width=.6bp,-{Stealth[length=5bp,width=3.5bp]}]
        (-26,19) -- (-26,-20);
      \node[anchor=east,font=\small] at (-28,0) {Time};
      \draw[strand,draw=FusionIndex] (0,20) -- (0,0);
      \draw[strand,draw=FusionIntermediate,overcrossing]
        (15,20) .. controls (15,12) and (-15,8) .. (-15,0)
                .. controls (-15,-8) and (15,-12) .. (15,-20);
      \draw[strand,draw=FusionIndex,overcrossing] (0,0) -- (0,-20);
      \foreach \labelHeight in {24.5,-29} {
        \node[text=FusionIndex,anchor=base] at (0,\labelHeight) {$a$};
        \node[text=FusionIntermediate,anchor=base] at (15,\labelHeight) {$b$};
      }
      \node[anchor=west] at (24,10) {$\beta_{a,b}$};
      \node[anchor=west] at (24,-10) {$\beta_{b,a}$};
    \end{scope}
  }%
}

\tikzset{
  torus meridian/.style={shift={(29.489,-12.389)},rotate=-49.407}
}

\newcommand{\TorusCycleArrow}{%
  (2.7,0) -- (-2.5,2.15) -- (-1.4,0) -- (-2.5,-2.15) -- cycle%
}

\newcommand{\TorusTube}{%
  \draw[draw=FusionIndex!47,line width=22bp] (0,0) ellipse[x radius=36bp,y radius=21.6bp];
  \foreach \layer in {0,...,23} {
    \pgfmathsetmacro{\tubeShade}{1.2+14.2*(1-\layer/24)^2.4}
    \pgfmathsetlengthmacro{\tubeWidth}{21bp*(1-\layer/24)}
    \pgfmathsetlengthmacro{\tubeRise}{4.9bp*\layer/24}
    \draw[draw=FusionIndex!\tubeShade,line width=\tubeWidth,
      yshift=\tubeRise] (0,0) ellipse[x radius=36bp,y radius=21.6bp];
  }
}

\newcommand{\TorusSectionDisk}{(0,0) ellipse[x radius=10.5bp,y radius=6.881bp]}
\newcommand{\TorusDiskBack}{%
  \draw[torus meridian,draw=TorusCycleInk!68,line width=.8bp,
    dash pattern=on 2bp off 1.85bp]
    (10.5,0) arc[start angle=0,end angle=-180,x radius=10.5bp,y radius=6.881bp];
}
\newcommand{\TorusDiskFront}{%
  \draw[torus meridian,draw=TorusCycleInk,line width=1.1bp]
    (-10.5,0) arc[start angle=180,end angle=0,x radius=10.5bp,y radius=6.881bp];
  \fill[TorusCycleInk,shift={(38.088,-16.208)},rotate=-91.457] \TorusCycleArrow;
}

\newcommand{\TorusPathIntegral}{%
  \CategoryDiagram{every node/.append style={outer sep=0pt}}{%
    \TorusTube
    \fill[torus meridian,fill=FusionIndex!10] \TorusSectionDisk;
    \TorusDiskBack
    \draw[draw=TorusCycleInk,line width=1.1bp,
      preaction={draw=white,line width=3.2bp}]
      (0,8.4) ellipse[x radius=36bp,y radius=21.6bp];
    \fill[TorusCycleInk,shift={(-18,-10.306)},rotate=-19.107] \TorusCycleArrow;
    \node[anchor=base,text=TorusCycleInk] at (-18,-21) {$v$};
    \TorusDiskFront
    \fill[FusionInk] (29.489,-3.989) circle[radius=1.3bp];
    \node[anchor=base,text=TorusCycleInk] at (51,-13) {$u$};
    \fill[FusionInk] (29.489,-12.389) circle[radius=1bp];
    \draw[draw=FusionInk,line width=.8bp] (29.489,-12.389) -- (29.489,-6.75);
    \fill[FusionInk,shift={(29.489,-6.75)},rotate=90,scale=.61] \TorusCycleArrow;
    \node[anchor=base west] at (11.6,-2.05) {$t_{\rm E}$};
    \draw[draw=FusionIndex!55,line width=.45bp,dash pattern=on 2bp off 1.9bp]
      (31.3,-1.65) -- (114.3,30.2)
      (38.3,-21.6) -- (121.25,-31.78);
    \begin{scope}[shift={(125,0)}]
      \filldraw[fill=FusionIndex!9,draw=TorusCycleInk,line width=1.07bp]
        (0,0) circle[radius=32bp];
      \fill[TorusCycleInk,shift={(32,0)},rotate=-90] \TorusCycleArrow;
      \node[anchor=base,text=TorusCycleInk] at (39,-2) {$u$};
      \fill[FusionInk] (0,0) circle[radius=1.22bp] (0,32) circle[radius=1.3bp];
      \draw[draw=FusionInk,line width=.81bp] (0,0) -- (0,29.3);
      \fill[FusionInk,shift={(0,29.3)},rotate=90,scale=.85] \TorusCycleArrow;
      \node[anchor=base west] at (3,8.2) {$t_{\rm E}$};
    \end{scope}
  }%
}

\newcommand{\DrawGroundStateTorus}{%
  \TorusTube
  \fill[torus meridian,fill=FusionIndex!11.5] \TorusSectionDisk;
  \draw[draw=FusionIndex,line width=1.5bp]
    (0,0) ellipse[x radius=36bp,y radius=21.6bp];
  \begin{scope}
    \clip[torus meridian] \TorusSectionDisk;
    \draw[draw=FusionIndex!64,line width=1.5bp]
      (29.489,-12.389) arc[start angle=-35,end angle=13,x radius=36bp,y radius=21.6bp];
  \end{scope}
  \TorusDiskBack
  \TorusDiskFront
  \node[text=TorusCycleInk,anchor=base] at (46,-22.25) {$u$};
  \draw[draw=white,line width=2.65bp]
    (20.131,-17.907) arc[start angle=304,end angle=323.5,x radius=36bp,y radius=21.6bp];
  \draw[draw=FusionIndex,line width=1.5bp]
    (29.489,-12.389) arc[start angle=325,end angle=297,x radius=36bp,y radius=21.6bp];
  \fill[FusionIndex] (29.489,-12.389) circle[radius=1.65bp];
  \fill[FusionIndex,shift={(0,-21.6)}] \TorusCycleArrow;
  \node[text=FusionIndex,anchor=base] at (0,23.9) {$C$};
  \node[anchor=base] at (0,-47.45) {$|a\rangle_{u,v}$};
}

\newcommand{\TorusWindingProcess}{%
  \shadedraw[left color=FusionIndex!15,right color=FusionIndex!15,
    middle color=FusionIndex!1,draw=FusionIndex!50,line width=.6bp]
    (-26,30) arc[start angle=180,end angle=0,x radius=26bp,y radius=5bp]
    -- (26,-30) arc[start angle=0,end angle=-180,x radius=26bp,y radius=5bp]
    -- cycle;
  \draw[draw=FusionIndex!20,line width=.5bp]
    (26,-30) arc[start angle=0,end angle=180,x radius=26bp,y radius=5bp];
  \filldraw[fill=FusionIndex!4,draw=FusionIndex!50,line width=.5bp]
    (0,30) ellipse[x radius=26bp,y radius=5bp];
  \draw[draw=TorusCycleInk,line width=1bp]
    ({26*cos(191)},{30+5*sin(191)})
    arc[start angle=191,end angle=247,x radius=26bp,y radius=5bp];
  \fill[TorusCycleInk,shift={(-13.78,25.76)},rotate=-6.95,scale=.87]
    \TorusCycleArrow;
  \node[text=TorusCycleInk,anchor=base] at (-20,17.1) {$v$};
  \draw[draw=FusionInk,line width=.7bp,-{Stealth[length=4.2bp,width=3.4bp]}]
    (-33,27) -- (-33,-28);
  \node[anchor=base west] at (-48,-2) {$t_{\rm E}$};
  \draw[draw=FusionIndex,line width=1.55bp]
    (0,18) .. controls (12.5,15.4) and (26,12.5) .. (26,7);
  \draw[draw=FusionIndex!54,line width=1.55bp]
    (26,7) .. controls (26,.4) and (11,1.8) .. (0,0)
           .. controls (-11,-1.8) and (-26,-1.9) .. (-26,-7);
  \draw[draw=FusionIndex,line width=1.55bp]
    (-26,-7) .. controls (-26,-13.8) and (-12.5,-16.1) .. (0,-18);
  \draw[draw=FusionIndex,line width=1.55bp,preaction={draw=white,line width=4.25bp}]
    (0,18) -- (0,-18);
  \fill[FusionIndex,shift={(15.5,13.9)},rotate=-18.5,scale=.91] \TorusCycleArrow;
  \node[text=FusionIndex,anchor=base] at (12,7) {$a$};
  \foreach \side/\eventLabel in {1/Creation,-1/Fusion} {
    \filldraw[draw=white,fill=FusionIndex,line width=.7bp] (0,{18*\side}) circle[radius=2.3bp];
    \draw[draw=FusionIndex!77,line width=.48bp]
      (3.5,{18.5*\side}) -- (14,{20.3*\side}) -- (28,{20.3*\side})
      node[anchor=west,xshift=3bp,font=\small] {\eventLabel};
  }
  \node[anchor=base] at (0,42.55) {$|1\rangle_{u,v}$};
  \node[anchor=base] at (0,-47.45) {$|a\rangle_{u,v}$};
}

\newcommand{\TorusGroundStates}{%
  \CategoryDiagram{}{%
    \DrawGroundStateTorus
    \begin{scope}[shift={(128,0)}]
      \TorusWindingProcess
    \end{scope}
  }%
}

\tikzset{
  torus labels/.style={every node/.append style={outer sep=0pt,anchor=base}},
  torus auxiliary arc/.style={
    draw=FusionInk!74,line width=.9bp,line cap=round,
    dash pattern=on .1bp off 2.25bp
  },
  torus boundary curve/.style={dash pattern=on 2.1bp off 1.7bp,line width=1.16bp},
  torus world line/.style={solid,line width=1.37bp}
}

\newcommand{\TorusEndpoint}[2]{%
  \draw[fill=white,draw=#1,line width=1bp] #2 circle[radius=1.72bp];
}

\newcommand{\TorusKetAndBra}{%
  \CategoryDiagram{torus labels}{%
    \begin{scope}[shift={(55,0)}]
      \fill[FusionIndex!12] (-48,-41) rectangle (48,41);
      \filldraw[fill=FusionIntermediate!15,draw=TorusCycleInk,line width=1bp]
        (0,0) circle[radius=25bp];
      \fill[TorusCycleInk,shift={(25,0)},rotate=-90,scale=.88] \TorusCycleArrow;
      \node[text=TorusCycleInk] at (32,-2) {$u$};
      \node[text=FusionIntermediate] at (0,-13.8) {$|b\rangle_{u,v}$};
      \node[text=FusionIndex] at (-28.45,26.8) {$ {}_{u,v}\langle a|$};
      \draw[draw=FusionInk,line width=.83bp] (0,0) -- (0,33);
      \fill[FusionInk,shift={(0,33)},rotate=90,scale=.98] \TorusCycleArrow;
      \node[anchor=base west] at (4,10) {$t_{\rm E}$};
      \fill[FusionIntermediate] (0,0) circle[radius=1.95bp];
      \node[text=FusionIntermediate] at (-7,-2.8) {$b$};
    \end{scope}
    \begin{scope}[shift={(164,0)}]
      \fill[FusionIndex!12] (0,0) circle[radius=36bp];
      \fill[FusionIntermediate!15] (36,0)
        arc[start angle=0,end angle=-180,radius=36bp]
        arc[start angle=180,end angle=360,x radius=36bp,y radius=6.8bp] -- cycle;
      \draw[draw=FusionIndex!65,line width=.78bp] (0,0) circle[radius=36bp];
      \draw[draw=TorusCycleInk,line width=.7bp,dash pattern=on 1.8bp off 1.9bp]
        (36,0) arc[start angle=0,end angle=180,x radius=36bp,y radius=6.8bp];
      \draw[draw=TorusCycleInk,line width=1.07bp]
        (-36,0) arc[start angle=180,end angle=360,x radius=36bp,y radius=6.8bp];
      \fill[TorusCycleInk,shift={(0,6.8)},scale=.94] \TorusCycleArrow;
      \node[text=TorusCycleInk] at (43,-2) {$u$};
      \draw[torus auxiliary arc] (0,36)
        .. controls (-16.4,30.4) and (-26.4,13.9) .. (-26.4,-4.62);
      \draw[torus auxiliary arc] (0,-36)
        .. controls (15.5,-33.4) and (26.4,-19.6) .. (26.4,-4.62);
      \TorusEndpoint{FusionIndex}{(-26.4,-4.62)}
      \TorusEndpoint{FusionIntermediate}{(26.4,-4.62)}
      \fill[FusionIndex] (0,36) circle[radius=2bp];
      \node[text=FusionIndex] at (0,41.5) {$a$};
      \fill[FusionIntermediate] (0,-36) circle[radius=2bp];
      \node[text=FusionIntermediate] at (0,-46) {$b$};
      \node[text=FusionIndex] at (0,14.8) {$ {}_{u,v}\langle a|$};
      \node[text=FusionIntermediate] at (0,-22.8) {$|b\rangle_{u,v}$};
    \end{scope}
  }%
}

\newcommand{\TorusSTransformation}{%
  \CategoryDiagram{%
    torus labels,
    ket curve/.style={torus boundary curve,draw=FusionIntermediate}
  }{%
    \path (0,0) -- (240,0);
    \node at (57,34.8) {$ {}_{u,v}\langle a|b\rangle_{u,v}=\delta_{ab}$};
    \node at (183,34.8) {$ {}_{u,v}\langle a|b\rangle_{v,-u}=S_{ab}$};
    \foreach \centre in {57,183} {
      \begin{scope}[shift={(\centre,0)}]
        \filldraw[fill=FusionIndex!4,draw=FusionIndex!45,line width=.6bp]
          (-23,-23) rectangle (23,23);
        \draw[draw=TorusCycleInk,line width=.7bp] (-23,23) -- (-23,-23) -- (23,-23);
        \fill[TorusCycleInk,shift={(-23,22.4)},rotate=90,scale=.8] \TorusCycleArrow;
        \fill[TorusCycleInk,shift={(22.5,-23)},scale=.8] \TorusCycleArrow;
        \node at (-29,12) {$v$};
        \node at (13,-31) {$u$};
        \draw[torus boundary curve,draw=FusionIndex]
          (-10,-23) -- (-10,23);
      \end{scope}
    }
    \draw[ket curve] (67,-23) -- (67,23);
    \fill[FusionIntermediate,shift={(67,-2)},rotate=90,scale=.92] \TorusCycleArrow;
    \draw[draw=TorusCycleInk,line width=.68bp] (34,10) -- (80,10);
    \fill[TorusCycleInk,shift={(56.2,10)},scale=.7] \TorusCycleArrow;
    \TorusEndpoint{FusionIndex}{(47,10)}
    \TorusEndpoint{FusionIntermediate}{(67,10)}
    \draw[ket curve] (206,10) -- (160,10);
    \fill[FusionIntermediate,shift={(187,10)},rotate=180,scale=.92] \TorusCycleArrow;
    \draw[draw=FusionInk,line width=.77bp] (95.5,0) -- (141.5,0);
    \fill[FusionInk,shift={(140.5,0)},scale=.86] \TorusCycleArrow;
    \node[font=\small] at (118.5,5.7) {$s$ on the ket};
    \node[font=\small,text=FusionIntermediate] at (118.5,-11.2) {$v\mapsto -u$};
  }%
}

\newcommand{\TorusLinkedWorldLines}{%
  \CategoryDiagram{%
    torus labels,
    surface edge/.style={draw=FusionIndex!65,line width=.8bp}
  }{%
    \path (0,0) -- (240,0);
    \begin{scope}[shift={(51,10)}]
      \fill[FusionIndex!14] (30,0)
        arc[start angle=0,end angle=180,radius=30bp]
        arc[start angle=180,end angle=360,x radius=30bp,y radius=6.2bp] -- cycle;
      \draw[surface edge] (30,0) arc[start angle=0,end angle=180,radius=30bp];
      \fill[FusionIndex] (0,30) circle[radius=2.05bp];
      \node[text=FusionIndex] at (0,18.25) {$a$};
      \draw[draw=TorusCycleInk,line width=.73bp,dash pattern=on 1.8bp off 1.9bp]
        (30,0) arc[start angle=0,end angle=180,x radius=30bp,y radius=6.2bp];
      \draw[draw=TorusCycleInk,line width=1bp]
        (-30,0) arc[start angle=180,end angle=360,x radius=30bp,y radius=6.2bp];
      \fill[TorusCycleInk,shift={(0,-6.2)},rotate=180,scale=.86] \TorusCycleArrow;
      \node[text=TorusCycleInk] at (36,-2) {$u$};
    \end{scope}
    \begin{scope}[shift={(51,-12)}]
      \fill[FusionIntermediate!15] (-30,0)
        .. controls (-30,-10) and (-25.4,-18.2) .. (-20,-22)
        arc[start angle=180,end angle=360,x radius=20bp,y radius=5.5bp]
        .. controls (25.4,-18.2) and (30,-10) .. (30,0)
        arc[start angle=360,end angle=180,x radius=30bp,y radius=6.2bp] -- cycle;
      \draw[surface edge] (-30,0) .. controls (-30,-10) and (-25.4,-18.2) .. (-20,-22)
        (20,-22) .. controls (25.4,-18.2) and (30,-10) .. (30,0);
      \draw[torus boundary curve,draw=FusionIntermediate!58,line width=.77bp]
        (30,0) arc[start angle=0,end angle=180,x radius=30bp,y radius=6.2bp];
      \draw[torus boundary curve,draw=FusionIntermediate]
        (-30,0) arc[start angle=180,end angle=360,x radius=30bp,y radius=6.2bp];
      \fill[FusionIntermediate,shift={(0,-6.2)},scale=.86] \TorusCycleArrow;
      \node[text=FusionIntermediate] at (36,-2) {$v$};
      \draw[torus world line,draw=FusionIntermediate!64,line width=1.02bp]
        (20,-22) arc[start angle=0,end angle=180,x radius=20bp,y radius=5.5bp];
      \draw[torus world line,draw=FusionIntermediate]
        (-20,-22) arc[start angle=180,end angle=360,x radius=20bp,y radius=5.5bp];
      \fill[FusionIntermediate,shift={(0,-27.5)},scale=.98] \TorusCycleArrow;
      \node[text=FusionIntermediate] at (26.5,-24.2) {$b$};
      \draw[torus auxiliary arc] (22.1,-4.19)
        .. controls (22.1,-11.1) and (19.7,-19.32) .. (14.73,-25.72);
      \TorusEndpoint{FusionIntermediate}{(22.1,-4.19)}
      \fill[FusionIntermediate] (14.73,-25.72) circle[radius=1.95bp];
    \end{scope}
    \draw[draw=FusionInk,line width=.78bp] (97,-1) -- (135,-1);
    \fill[FusionInk,shift={(134.1,-1)},scale=.92] \TorusCycleArrow;
    \node[font=\small] at (116,5) {glue};
    \begin{scope}[shift={(181,0)}]
      \fill[FusionIntermediate!15] (0,0) circle[radius=32bp];
      \fill[FusionIndex!14] (0,0) circle[radius=17bp];
      \draw[torus boundary curve,draw=FusionIntermediate] (0,0) circle[radius=17bp];
      \fill[FusionIntermediate,shift={(0,-17)},scale=.86] \TorusCycleArrow;
      \node[text=FusionIntermediate] at (16,15.7) {$-u$};
      \draw[torus world line,draw=FusionIntermediate] (0,0) circle[radius=32bp];
      \fill[FusionIntermediate,shift={(0,-32)},scale=.98] \TorusCycleArrow;
      \node[text=FusionIntermediate] at (38.5,-2.1) {$b$};
      \draw[torus auxiliary arc] (-45:17bp) -- (-45:32bp);
      \TorusEndpoint{FusionIntermediate}{(-45:17bp)}
      \fill[FusionIntermediate] (-45:32bp) circle[radius=1.95bp];
      \fill[FusionIndex] (0,0) circle[radius=2.05bp];
      \node[text=FusionIndex] at (0,5.4) {$a$};
    \end{scope}
  }%
}

\newcommand{\DrawGluingTorus}{%
  \def\HopfCore{(0,0) ellipse[x radius=21.82bp,y radius=14.02bp]}
  \def\HopfOuterLoop{(0,0) ellipse[x radius=20.51bp,y radius=14.24bp]}
  \def\HopfDisk{(0,0) ellipse[x radius=6.24bp,y radius=4.33bp]}
  \foreach \tubeWidth/\shadeAmount in
    {13.1/45,12.48/16,11.5/12,10.3/9,8.7/6,7/4,5/2} {
    \draw[draw=FusionIndex!\shadeAmount,line width=\tubeWidth bp] \HopfCore;
  }
  \fill[FusionIntermediate!15,shift={(23.04,6.91)},rotate=35.96] \HopfOuterLoop;
  \draw[loop a] \HopfCore;
  \fill[FusionIndex!19,shift={(19.77,5.93)},rotate=35.96] \HopfDisk;
  \begin{scope}
    \clip[shift={(19.77,5.93)},rotate=35.96] \HopfDisk;
    \draw[loop a,draw=FusionIndex!54] \HopfCore;
  \end{scope}
  \draw[torus boundary curve,draw=FusionIntermediate,line width=.82bp,
    dash pattern=on 1.29bp off 1.18bp,
    shift={(19.77,5.93)},rotate=35.96] \HopfDisk;
  \fill[FusionIntermediate,shift={(25.34,8.45)},rotate=-77.04,scale=.67] \TorusCycleArrow;
  \begin{scope}[shift={(23.04,6.91)},rotate=35.96]
    \draw[loop b,overcrossing] \HopfOuterLoop;
  \end{scope}
  \begin{scope}[even odd rule]
    \clip (-32,-22) rectangle (32,0);
    \clip (0,0) ellipse[x radius=28.06bp,y radius=20.26bp]
      (0,0) ellipse[x radius=15.58bp,y radius=7.78bp];
    \draw[loop b,draw=FusionIntermediate!70,shift={(23.04,6.91)},rotate=35.96]
      \HopfOuterLoop;
  \end{scope}
  \draw[loop a,overcrossing] (19.77,5.93)
    arc[start angle=25,end angle=-64,x radius=21.82bp,y radius=14.02bp];
  \fill[FusionIndex] (19.77,5.93) circle[radius=1.45bp];
  \fill[FusionIndex,shift={(-7.69,-13.13)},rotate=166.4,scale=.78] \TorusCycleArrow;
  \fill[FusionIntermediate,shift={(33.85,22.93)},rotate=-16.95,scale=.8] \TorusCycleArrow;
  \node[text=FusionIndex,anchor=base] at (-32.15,-2) {$a$};
  \node[text=FusionIntermediate,anchor=base] at (45.8,10.15) {$b$};
  \node[text=FusionIntermediate,anchor=base] at (29.9,13.35) {$-u$};
  \draw[draw=TorusCycleInk,line width=.35bp] (-18.74,15.2) -- (-23.9,21.15);
  \node[anchor=base west,text=TorusCycleInk] at (-34.6,18.55) {$T^2$};
}

\newcommand{\DrawHopfLink}{%
  \draw[loop a] (-9.83,0) circle[radius=16.66bp];
  \draw[loop b,overcrossing] (9.83,0) circle[radius=16.66bp];
  \begin{scope}
    \clip (0,-13.45) circle[radius=4bp];
    \draw[loop a,overcrossing] (-9.83,0) circle[radius=16.66bp];
  \end{scope}
  \fill[FusionIndex,shift={(-18.96,-13.94)},rotate=146.77,scale=.78] \TorusCycleArrow;
  \fill[FusionIntermediate,shift={(18.96,13.94)},rotate=-33.23,scale=.78] \TorusCycleArrow;
  \node[text=FusionIndex,anchor=base] at (-9.83,19.6) {$a$};
  \node[text=FusionIntermediate,anchor=base] at (9.83,19.6) {$b$};
}

\newcommand{\DrawClosedBraid}{%
  \colorlet{HopfBraidFill}{black!6.7}
  \draw[fill=HopfBraidFill,draw=black!27,line width=.37bp]
    (-17,-14.5) rectangle (17,14.5);
  \draw[closure,draw=FusionIndex!57]
    (0,-14.5) .. controls (0,-19.63) and (-4.48,-22.65) .. (-11,-22.65)
    .. controls (-20,-22.65) and (-25.35,-17.55) .. (-25.35,-10)
    -- (-25.35,10)
    .. controls (-25.35,17.55) and (-20,22.65) .. (-11,22.65)
    .. controls (-4.48,22.65) and (0,19.63) .. (0,14.5);
  \fill[FusionIndex!57,shift={(-25.35,0)},rotate=90,scale=.73] \TorusCycleArrow;
  \draw[closure,draw=FusionIntermediate!61]
    (10.9,-14.5) .. controls (10.9,-19.9) and (13.13,-22.65) .. (17.44,-22.65)
    .. controls (23.65,-22.65) and (25.35,-17.8) .. (25.35,-10)
    -- (25.35,10)
    .. controls (25.35,17.8) and (23.65,22.65) .. (17.44,22.65)
    .. controls (13.13,22.65) and (10.9,19.9) .. (10.9,14.5);
  \fill[FusionIntermediate!61,shift={(25.35,0)},rotate=90,scale=.73] \TorusCycleArrow;
  \tikzset{overcrossing/.style={preaction={draw=HopfBraidFill,line width=2.65bp,line cap=butt}}}
  \draw[loop a] (0,14.5) -- (0,-14.5);
  \draw[loop b] (10.9,14.5) -- (10.9,12.9) (10.9,-12.9) -- (10.9,-14.5);
  \draw[loop b,overcrossing]
    (10.9,12.9) .. controls (10.9,7.27) and (-11.71,8.08) .. (-11.71,2.42)
    -- (-11.71,-2.42) .. controls (-11.71,-8.08) and (10.9,-7.27) .. (10.9,-12.9);
  \draw[loop a,overcrossing] (0,12.9) -- (0,0);
  \fill[FusionIndex,rotate=-90,scale=.8] \TorusCycleArrow;
  \fill[FusionIntermediate,shift={(-11.71,0)},rotate=-90,scale=.8] \TorusCycleArrow;
  \node[text=FusionIndex,anchor=base] at (-11,25.06) {$a$};
  \node[text=FusionIntermediate,anchor=base] at (17.44,25.06) {$b$};
}

\newcommand{\TorusHopfLink}{%
  \CategoryDiagram{%
    every node/.append style={outer sep=0pt,font=\small},
    loop a/.style={torus world line,draw=FusionIndex,line width=1.08bp},
    loop b/.style={torus world line,draw=FusionIntermediate,line width=1.08bp},
    overcrossing/.style={preaction={draw=white,line width=2.65bp,line cap=butt}},
    closure/.style={torus world line,line width=.8bp}
  }{%
    \path (0,0) -- (240,0);
    \begin{scope}[shift={(38,-1.65)}]
      \DrawGluingTorus
    \end{scope}
    \begin{scope}[shift={(132,0)}]
      \DrawHopfLink
    \end{scope}
    \node[font=\normalsize] at (171,0) {$=$};
    \begin{scope}[shift={(209,-.4)}]
      \DrawClosedBraid
    \end{scope}
  }%
}

\newcommand{\TorusRibbonTwist}{%
  \CategoryDiagram{%
    ribbon edge/.style={draw=FusionIntermediate,line width=.7bp},
    marked edge/.style={ribbon edge,line width=1.5bp},
    overcrossing/.style={preaction={draw=white,line width=2.55bp}}
  }{%
    \draw[ribbon edge,even odd rule,fill=FusionIntermediate!24]
      (0,0) ellipse[x radius=41.5bp,y radius=27.1bp]
      (0,0) ellipse[x radius=30.5bp,y radius=16.1bp];
    \draw[marked edge] (0,0) ellipse[x radius=30.5bp,y radius=16.1bp];
    \draw[draw=FusionInk,line width=.75bp,-{Stealth[length=4.8bp,width=3.8bp]}]
      (49,0) -- (75,0) node[midway,above=3bp] {$t$};

    \begin{scope}[shift={(124,0)}]
      \def\RibbonInner{(30.5,0) arc[start angle=0,end angle=180,x radius=30.5bp,y radius=16.1bp]
        .. controls (-30.5,-9.75) and (-19.5,-13.27) .. (-15,-19.64)
        .. controls (-8,-29.59) and (8,-29.59) .. (15,-19.64)
        .. controls (19.5,-13.27) and (30.5,-9.75) .. (30.5,0) -- cycle}
      \def\RibbonOuter{(41.5,0) arc[start angle=0,end angle=180,x radius=41.5bp,y radius=27.1bp]
        .. controls (-41.5,-16.9) and (-25.5,-26.72) .. (-15,-19.64)
        .. controls (-8,-14.92) and (8,-14.92) .. (15,-19.64)
        .. controls (25.5,-26.72) and (41.5,-16.9) .. (41.5,0) -- cycle}
      \fill[even odd rule,fill=FusionIntermediate!24] \RibbonOuter \RibbonInner;
      \begin{scope}[even odd rule]
        \clip \RibbonOuter \RibbonInner;
        \fill[FusionIntermediate!67] (-15,-30) rectangle (15,-10);
      \end{scope}
      \draw[ribbon edge] \RibbonOuter;
      \draw[marked edge] \RibbonInner;
      \begin{scope}
        \clip (-15,-19.64) circle[radius=2.4bp];
        \draw[marked edge,overcrossing] \RibbonInner;
      \end{scope}
      \begin{scope}
        \clip (15,-19.64) circle[radius=2.4bp];
        \draw[ribbon edge,overcrossing] \RibbonOuter;
      \end{scope}
    \end{scope}
    \foreach \centre in {0,124} {
      \fill[FusionIntermediate,shift={(\centre,21.6)},rotate=180] \TorusCycleArrow;
      \node[text=FusionIntermediate,anchor=base] at (\centre,30) {$b$};
    }
  }%
}

%% file: tables/table-s1.tex
\begingroup
\renewcommand{\thetable}{S\arabic{table}}
\newcommand{\ns}{N_{\rm s}}
\newcommand{\teenote}{\textsuperscript{a}}
\newcommand{\sunote}{\textsuperscript{b}}
\newcommand{\litcell}[1]{\raggedright #1}
\newcommand{\litcenter}[1]{\centering #1}
\newcommand{\litmethods}[1]{%
  \begin{tabular}[c]{@{}p{3.95em}@{\hspace{0.70em}}p{\dimexpr\linewidth-4.65em\relax}@{}}#1\end{tabular}}
\newcommand{\litmethod}[2]{\litcell{#1} & \litcell{#2}\tabularnewline}
\newcommand{\litmethodsep}{\noalign{\vskip 2pt}}
\makeatletter
\def\NAT@sort{0}
\def\@captype{table}
\makeatother

\noindent\begin{minipage}{\textwidth}
\caption{Previously reported lattice models used to benchmark the numerical agent.}
\label{tab:benchmark-models}

\small
\fontsize{8.5}{10.5}\selectfont
\setlength{\tabcolsep}{3.0pt}
\renewcommand{\arraystretch}{1.10}
\noindent\begin{tabular}{@{}m{.235\linewidth}m{.082\linewidth}m{.045\linewidth}m{.068\linewidth}m{.114\linewidth}m{.100\linewidth}m{\dimexpr.356\linewidth-12\tabcolsep\relax}@{}}
\hline\hline
\noalign{\vskip 1.25pt}
\raggedright\raisebox{-14.5pt}[0pt][0pt]{Lattice model} &
  \multicolumn{2}{c}{Theory} &
  \multicolumn{3}{c}{Reported diagnostics} &
  \multicolumn{1}{c@{}}{Calculations}\tabularnewline
\cmidrule(r){2-3}\cmidrule(lr){4-6}\cmidrule(l){7-7}
 & \litcenter{Proposed\\order} & \litcenter{Torus\\GSD} & \litcenter{Modular\\data} & \litcenter{Entanglement} & \litcenter{Topological\\response} & \litmethods{\litmethod{Method}{Size and geometry}}\tabularnewline
\noalign{\vskip 1.25pt}
\hline
\noalign{\vskip 3pt}
\litcell{Toric code~\cite{Kitaev2003}} & \litcenter{Toric code} & \litcenter{4} & \multicolumn{3}{m{\dimexpr.282\linewidth+4\tabcolsep\relax}}{\litcenter{Exact solution}} & \litmethods{\litmethod{Analytic}{Arbitrary torus~\cite{Kitaev2003}}}\tabularnewline
\noalign{\vskip 5.5pt}
\litcell{Extended Haldane~\cite{Zhu2013,Wang_2011_FCI,CincioVidal2013}\\HCB, $\nu=1/2$} & \litcenter{$U(1)_2$} & \litcenter{2} & \litcenter{$S,T$} & \litcenter{Real-space~ES;\\Particle~ES;\\TEE} & \litcenter{$C$} & \litmethods{\litmethod{ED}{$32;\,4\times4$\\($S,T$, ES, $\gamma$)~\cite{Zhu2013};\\($C$)~\cite{Wang_2011_FCI}}}\tabularnewline
\noalign{\vskip 5.5pt}
\litcell{Extended Haldane~\cite{Zhu2013}\\Fermions, $\nu=1/3$} & \litcenter{$U(1)_3$} & \litcenter{3} & \litcenter{$\widehat S$} & \litcenter{Particle~ES;\\TEE} & \litcenter{---} & \litmethods{\litmethod{ED}{$48;\,4\times6$ ($\widehat S$, ES, $\gamma$)~\cite{Zhu2013}}}\tabularnewline
\noalign{\vskip 5.5pt}
\litcell{CB flat band~\cite{Zhu2013,Wang_2011_FCI,Sun2011}\\HCB, $\nu=1/4$} & \litcenter{$U(1)_4$} & \litcenter{4} & \litcenter{$S$} & \litcenter{---} & \litcenter{$C$} & \litmethods{\litmethod{ED}{$40;\,4\times5$\\($S$)~\cite{Zhu2013}; ($C$)~\cite{Wang_2011_FCI}}}\tabularnewline
\noalign{\vskip 5.5pt}
\litcell{CB flat band~\cite{Wang_2011_FCI}\\HCB, $\nu=1/2$} & \litcenter{$U(1)_2$} & \litcenter{2} & \litcenter{---} & \litcenter{TEE} & \litcenter{$C$} & \litmethods{\litmethod{ED}{$32;\,4\times4$ ($\gamma$)~\cite{Zhu2013};\\not specified ($C$)~\cite{Wang_2011_FCI}}}\tabularnewline
\noalign{\vskip 5.5pt}
\litcell{CB flat band~\cite{sheng2011_FCI,RegnaultBernevig2011}\\Fermions, $\nu=1/3$} & \litcenter{$U(1)_3$} & \litcenter{3} & \litcenter{---} & \litcenter{TEE} & \litcenter{$C$} & \litmethods{\litmethod{ED}{$30$; --- ($C$)~\cite{sheng2011_FCI};\\$48;\,4\times6$ ($\gamma$)~\cite{Zhu2013}}}\tabularnewline
\noalign{\vskip 5.5pt}
\litcell{CB flat band~\cite{sheng2011_FCI}\\Fermions, $\nu=1/5$} & \litcenter{$U(1)_5$} & \litcenter{5} & \litcenter{---} & \litcenter{---} & \litcenter{$C$} & \litmethods{\litmethod{ED}{$40$; --- ($C$)~\cite{sheng2011_FCI}}}\tabularnewline
\noalign{\vskip 5.5pt}
\litcell{Kapit--Mueller~\cite{KapitMueller2010,KapitGinspargMueller2012}\\HCB, $\nu=1/2$} & \litcenter{$U(1)_2$} & \litcenter{2} & \litcenter{---} & \litcenter{---} & \litcenter{---} & \litmethods{\litmethod{ED}{$16;\,4\times4$~\cite{KapitMueller2010}}}\tabularnewline
\noalign{\vskip 5.5pt}
\litcell{Extended Haldane~\cite{Zhu2014,Wang2012,Zhu2015}\\Bosons, $\nu=1$, $n_i\le2$} & \litcenter{$SU(2)_2$} & \litcenter{3} & \litcenter{$S$} & \litcenter{TEE\teenote} & \litcenter{$C$} & \litmethods{\litmethod{ED}{$24;\,3\times4$ ($S,\gamma$\teenote)~\cite{Zhu2014};\\$20$; --- ($C$)~\cite{Wang2012}}}\tabularnewline
\noalign{\vskip 5.5pt}
\litcell{Kapit--Mueller~\cite{Zhu2014,KapitMueller2010,KapitGinspargMueller2012}\\Bosons, $\nu=1$, $n_i\le2$} & \litcenter{$SU(2)_2$} & \litcenter{3} & \litcenter{$S$} & \litcenter{Particle~ES;\\TEE\teenote} & \litcenter{$C$} & \litmethods{\litmethod{ED}{$16;\,4\times4$\\($S$, ES, $\gamma$\teenote, $C$)~\cite{Zhu2014}}}\tabularnewline
\noalign{\vskip 5.5pt}
\litcell{Kapit--Mueller~\cite{Zhu2014,KapitMueller2010}\\Bosons, $\nu=3/2$, $n_i\le3$} & \litcenter{$SU(2)_3$} & \litcenter{4} & \litcenter{$S$} & \litcenter{Particle~ES;\\TEE\teenote} & \litcenter{---} & \litmethods{\litmethod{ED}{$16;\,4\times4$ ($S$, ES, $\gamma$\teenote)~\cite{Zhu2014}}}\tabularnewline
\noalign{\vskip 5.5pt}
\litcell{Square $J_1$--$J_2$--$J_\chi$ (A)~\cite{Yang2024SquareCSL,Nielsen2013}\\Spin-$1/2$\\$(J_2/J_1,J_\chi/J_1)=(0.5,0.5)$} & \litcenter{$U(1)_2$} & \litcenter{2} & \litcenter{$S$} & \litcenter{Real-space ES} & \litcenter{---} & \litmethods{\litmethod{ED}{$32$; $(4,4),(-4,4)$ ($S$)~\cite{Yang2024SquareCSL}}\litmethodsep\litmethod{DMRG\sunote}{$128/126;\,16\times8$ (ES)~\cite{Yang2024SquareCSL}}}\tabularnewline
\noalign{\vskip 5.5pt}
\litcell{Square $J_1$--$J_2$--$J_\chi$ (B)~\cite{Zhang2024SquareCSL,Nielsen2013}\\Spin-$1/2$\\$(J_2/J_1,J_\chi/J_1)=(0,1)$} & \litcenter{$U(1)_2$} & \litcenter{2} & \litcenter{---} & \litcenter{Real-space ES;\\TEE} & \litcenter{$\Delta S^z$} & \litmethods{\litmethod{DMRG\sunote}{---; $L_y=8$ (ES);\\---; $L_y=6,8,10$ ($\gamma$)~\cite{Zhang2024SquareCSL}}\litmethodsep\litmethod{iDMRG}{$\infty;\,L_y=8$ ($\Delta S^z$)~\cite{Zhang2024SquareCSL}}}\tabularnewline
\noalign{\vskip 5.5pt}
\litcell{Kagome bow-tie ring~exchange~\cite{Zhu2014Kagome,BalentsFisherGirvin2002,ShengBalents2005}\\Constrained spin-$1/2$} & \litcenter{Toric code} & \litcenter{4} & \litcenter{$S,T$} & \litcenter{TEE} & \litcenter{Flux-induced\\sector exchange} & \litmethods{\litmethod{ED}{$48;\,4\times4$ ($S,T$);\\$36;\,3\times4$ (sector exchange);\\$12L;\,L\times4$ ($\gamma$),\\$L=3,4,5$~\cite{Zhu2014Kagome}}}\tabularnewline
\noalign{\vskip 5.5pt}
\litcell{Kagome $J_1$--$J_2$--$J_3$ Heisenberg~\cite{Gong2014Kagome,Gong2015Kagome}\\Spin-$1/2$} & \litcenter{$U(1)_{\pm2}$} & \litcenter{$2{+}2$} & \litcenter{$S$} & \litcenter{Real-space~ES;\\TEE} & \litcenter{$\Delta S^z$} & \litmethods{\litmethod{ED}{$36;\,4\times3$ ($S$)~\cite{Gong2014Kagome}}\litmethodsep\litmethod{DMRG\sunote}{$432;\,24\times6$ (ES);\\---; $L_y=4,5,6$ ($\gamma$)~\cite{Gong2014Kagome}}\litmethodsep\litmethod{DMRG}{$288;\,24\times4$ ($\Delta S^z$)~\cite{Gong2014Kagome}}}\tabularnewline
\noalign{\vskip 3pt}
\hline\hline
\end{tabular}\par\medskip
\footnotesize
\renewcommand{\arraystretch}{1.12}
\textit{Theory.} For the kagome Heisenberg model, $U(1)_{\pm2}$ denotes the $U(1)_2$ semion and $U(1)_{-2}$ anti-semion topological orders arising from spontaneous time-reversal symmetry breaking. Each has two topologically degenerate ground states, giving the total degeneracy $2+2$.
\par\smallskip
\textit{Reported diagnostics.} Model references list the benchmark source first, followed by related studies. References in the final column identify the sources of the indicated diagnostics, methods and sizes. $C$ denotes the total Chern number of the ground-state manifold. $\Delta S^z$ denotes the spin pumped by adiabatic insertion of $2\pi$ flux, which measures the spin Hall response. For kagome ring exchange, MES overlaps determine how $2\pi$ flux permutes the four topological ground-state sectors. TEE is denoted by $\gamma$ in the size annotations. TEE\teenote\ uses sector entropy differences to test anyon quantum dimensions, without an independent vacuum-TEE fit~\cite{Zhu2014}.
\par\smallskip
\textit{Method, size and geometry.} DMRG\sunote\ uses $SU(2)$ symmetry. iDMRG denotes infinite DMRG. $\ns$ is the number of sites. ED uses tori and DMRG uses cylinders. Lengths are in primitive-lattice units, with $L_y$ the cylinder circumference. For the square-lattice $J_1$--$J_2$--$J_\chi$ model (A), the 128- and 126-site calculations correspond to the vacuum and semion sectors, respectively.
\par\smallskip
\textit{Notation and conventions.} CB, checkerboard; HCB, hard-core bosons; GSD, ground-state degeneracy; ES, entanglement spectrum; TEE, topological entanglement entropy. All fermions listed are spinless. $n_i$ is the on-site boson occupation and $\nu$ the filling of the lowest band. Extended Haldane denotes the honeycomb lattice. Kapit--Mueller uses half a flux quantum per square plaquette.\par

\end{minipage}\par
\endgroup

%% file: tables/table-s2.tex
\begingroup
\renewcommand{\thetable}{S\arabic{table}}
\newcommand{\paircell}[2]{\begin{tabular}[t]{@{}c@{}}#1\\#2\end{tabular}}
\newcommand{\litcell}[1]{\raggedright #1}
\newcommand{\litcenter}[1]{\centering #1}
\newcommand{\litmethods}[1]{%
  \begin{tabular}[c]{@{}p{4.15em}@{\hspace{0.50em}}p{\dimexpr\linewidth-4.65em\relax}@{}}#1\end{tabular}}
\newcommand{\litmethod}[2]{\litcell{#1} & \litcell{#2}\tabularnewline}
\newcommand{\litmethodsep}{\noalign{\vskip 2pt}}
\makeatletter
\def\NAT@sort{0}
\def\@captype{table}
\makeatother

\noindent\begin{minipage}{\textwidth}
\caption{Numerical results obtained by the numerical agent on the benchmark models.}
\label{tab:agent-benchmark}

\small
\fontsize{8.5}{10.5}\selectfont
\setlength{\tabcolsep}{3.0pt}
\renewcommand{\arraystretch}{1.10}
\noindent\begin{tabular}{@{}m{.235\linewidth}m{.032\linewidth}m{.096\linewidth}m{.089\linewidth}m{.087\linewidth}m{.105\linewidth}m{\dimexpr.356\linewidth-12\tabcolsep\relax}@{}}
\hline\hline
\noalign{\vskip 1.25pt}
\raggedright\raisebox{-14.5pt}[0pt][0pt]{Lattice model} &
  \multicolumn{2}{c}{Torus spectrum} &
  \multicolumn{2}{c}{Modular data} &
  \multicolumn{1}{c}{Entropy} &
  \multicolumn{1}{c@{}}{Calculations}\tabularnewline
\cmidrule(r){2-3}\cmidrule(lr){4-5}\cmidrule(lr){6-6}\cmidrule(l){7-7}
 & \litcenter{$q$} & \litcenter{$w/\Delta$} & \litcenter{$\epsilon_S$} & \litcenter{Topological\\spins} & \litcenter{$\gamma$} & \litmethods{\litmethod{Method}{Size and geometry}}\tabularnewline
\noalign{\vskip 1.25pt}
\hline
\noalign{\vskip 3pt}
\litcell{Toric code~\cite{Kitaev2003}} & \litcenter{4} & \litcenter{$0$} & \litcenter{$2.09\times10^{-9}$} & \litcenter{$1,1,-1$} & \litcenter{$\ln 2$} & \litmethods{\litmethod{Stabilizer}{$18;\,3\times3$\\(spectrum, $S$, spins);\\$32;\,4\times4$ ($\gamma$)}}\tabularnewline
\noalign{\vskip 4.95pt}
\litcell{Extended Haldane~\cite{Zhu2013,Wang_2011_FCI,CincioVidal2013}\\HCB, $\nu=1/2$} & \litcenter{2} & \litcenter{0.01889} & \litcenter{0.0218} & \litcenter{$\simeq\pm i$} & \litcenter{---} & \litmethods{\litmethod{ED}{$32;\,4\times4$}}\tabularnewline
\noalign{\vskip 4.95pt}
\litcell{Extended Haldane~\cite{Zhu2013}\\Fermions, $\nu=1/3$} & \litcenter{3} & \litcenter{0.24543} & \litcenter{0.0095} & \litcenter{---} & \litcenter{---} & \litmethods{\litmethod{ED}{$30;\,(4,-1),(-1,4)$}}\tabularnewline
\noalign{\vskip 4.95pt}
\litcell{CB flat band~\cite{Zhu2013,Wang_2011_FCI,Sun2011}\\HCB, $\nu=1/4$} & \litcenter{4} & \litcenter{0.01511} & \litcenter{0.0127} & \litcenter{---} & \litcenter{0.367--0.396} & \litmethods{\litmethod{ED}{$40;\,4\times5$ (spectrum, $S$);\\$32;\,4\times4$ ($\gamma$)}}\tabularnewline
\noalign{\vskip 4.95pt}
\litcell{CB flat band~\cite{Wang_2011_FCI}\\HCB, $\nu=1/2$} & \litcenter{2} & \litcenter{0.01667} & \litcenter{0.0128} & \litcenter{$\simeq\pm i$} & \litcenter{0.3682--0.3684} & \litmethods{\litmethod{ED}{$32;\,4\times4$}}\tabularnewline
\noalign{\vskip 4.95pt}
\litcell{CB flat band~\cite{sheng2011_FCI,RegnaultBernevig2011}\\Fermions, $\nu=1/3$} & \litcenter{3} & \litcenter{1.90783} & \litcenter{0.0268} & \litcenter{---} & \litcenter{0.272--0.304} & \litmethods{\litmethod{ED}{$36;\,(3,3),(-3,3)$}}\tabularnewline
\noalign{\vskip 4.95pt}
\litcell{CB flat band~\cite{sheng2011_FCI}\\Fermions, $\nu=1/5$} & \litcenter{5} & \litcenter{0.06966} & \litcenter{0.0054} & \litcenter{---} & \litcenter{0.1814} & \litmethods{\litmethod{ED}{$50;\,5\times5$}}\tabularnewline
\noalign{\vskip 4.95pt}
\litcell{Kapit--Mueller~\cite{KapitMueller2010,KapitGinspargMueller2012}\\HCB, $\nu=1/2$} & \litcenter{2} & \litcenter{$3.10\times10^{-14}$} & \litcenter{0.0030} & \litcenter{$\simeq\pm i$} & \litcenter{0.138--0.160} & \litmethods{\litmethod{ED}{$24;\,(4,2),(-4,4)$\\(spectrum, $S$, spins);\\$24;\,6\times4$ ($\gamma$)}}\tabularnewline
\noalign{\vskip 4.95pt}
\litcell{Extended Haldane~\cite{Zhu2014,Wang2012,Zhu2015}\\Bosons, $\nu=1$, $n_i\le2$} & \litcenter{3} & \litcenter{0.22104} & \litcenter{0.1392} & \litcenter{---} & \litcenter{---} & \litmethods{\litmethod{ED}{$16;\,(3,-1),(-1,3)$}}\tabularnewline
\noalign{\vskip 4.95pt}
\litcell{Kapit--Mueller~\cite{Zhu2014,KapitMueller2010,KapitGinspargMueller2012}\\Bosons, $\nu=1$, $n_i\le2$} & \litcenter{3} & \litcenter{$1.56\times10^{-12}$} & \litcenter{0.0277} & \litcenter{---} & \litcenter{0.422--0.551} & \litmethods{\litmethod{ED}{$16;\,4\times4$}}\tabularnewline
\noalign{\vskip 4.95pt}
\litcell{Kapit--Mueller~\cite{Zhu2014,KapitMueller2010}\\Bosons, $\nu=3/2$, $n_i\le3$} & \litcenter{4} & \litcenter{$4.45\times10^{-12}$} & \litcenter{0.0694\textsuperscript{a}} & \litcenter{---} & \litcenter{---} & \litmethods{\litmethod{ED}{$16;\,4\times4$ (spectrum)}\litmethodsep\litmethod{\textsuperscript{a}}{$16;\,4\times4$ ($S$)}}\tabularnewline
\noalign{\vskip 4.95pt}
\litcell{Square $J_1$--$J_2$--$J_\chi$ (A)~\cite{Yang2024SquareCSL,Nielsen2013}\\Spin-$1/2$\\$(J_2/J_1,J_\chi/J_1)=(0.5,0.5)$} & \litcenter{2} & \litcenter{0.04076} & \litcenter{0.0849} & \litcenter{$\simeq\pm i$} & \litcenter{0.408--0.432} & \litmethods{\litmethod{ED}{$24;\,(1,5),(-5,-1)$}}\tabularnewline
\noalign{\vskip 4.95pt}
\litcell{Square $J_1$--$J_2$--$J_\chi$ (B)~\cite{Zhang2024SquareCSL,Nielsen2013}\\Spin-$1/2$\\$(J_2/J_1,J_\chi/J_1)=(0,1)$} & \litcenter{2} & \litcenter{0.34153} & \litcenter{0.0826} & \litcenter{$\simeq\pm i$} & \litcenter{\paircell{0.168--0.173}{0.437--0.501}\textsuperscript{b}} & \litmethods{\litmethod{ED}{$18;\,(3,3),(-3,3)$}}\tabularnewline
\noalign{\vskip 4.95pt}
\litcell{Kagome bow-tie ring~exchange~\cite{Zhu2014Kagome,BalentsFisherGirvin2002,ShengBalents2005}\\Constrained spin-$1/2$} & \litcenter{4} & \litcenter{0.19105} & \litcenter{0.0045} & \litcenter{---} & \litcenter{0.375--0.396} & \litmethods{\litmethod{ED}{$48;\,4\times4$}}\tabularnewline
\noalign{\vskip 4.95pt}
\litcell{Kagome $J_1$--$J_2$--$J_3$ Heisenberg~\cite{Gong2014Kagome,Gong2015Kagome}\\Spin-$1/2$} & \litcenter{$2{+}2$} & \litcenter{1.16495} & \litcenter{0.1100} & \litcenter{$\simeq\pm i$} & \litcenter{\paircell{0.106--0.110}{0.452--0.478}\textsuperscript{c}} & \litmethods{\litmethod{ED}{$24;\,(2,1),(-2,3)$}}\tabularnewline
\noalign{\vskip 3pt}
\hline\hline
\end{tabular}\par\medskip
\footnotesize
\textit{Spectrum.} $q$ is the candidate ground-state degeneracy assessed by the numerical agent at finite size. Here $w/\Delta=(E_{q-1}-E_0)/(E_q-E_{q-1})$, with $E_0\le\cdots\le E_q$. For kagome Heisenberg, $2+2$ denotes two pairs of states with opposite chirality, and $w/\Delta$ uses all four states.
\par\smallskip
\textit{Modular data.} $\epsilon_S=\|S_{\rm num}-S_{\rm th}\|_{\rm F}/\|S_{\rm th}\|_{\rm F}$ is the relative Frobenius error in the recorded phase convention, with simultaneous sector relabelling and orientation alignment. Fermionic entries use $\widehat S$. For the square-lattice $J_1$--$J_2$--$J_\chi$ model (B), the estimate of $S$ is cut dependent. For the kagome $J_1$--$J_2$--$J_3$ Heisenberg model, the estimate of $S$ is obtained from the two positive-chirality states. Topological spins omit the vacuum value $1$, and $\pm i$ denotes alternative assignments. \textsuperscript{a}\,For the Kapit--Mueller boson model at $\nu=3/2$, the estimate of $S$ is obtained from ground states constructed in the flat-band many-body space with $n_i\le3$ and checked against the original Hamiltonian.
\par\smallskip
\textit{Entropy.} $\gamma$ is the Kitaev--Preskill estimate for finite regions. Each range spans the evaluated states, and the paired entries show the dependence on region size. \textsuperscript{b}\,For the square-lattice $J_1$--$J_2$--$J_\chi$ model (B), the upper and lower entries use four- and nine-site regions, respectively. \textsuperscript{c}\,For the kagome $J_1$--$J_2$--$J_3$ Heisenberg model, the upper and lower entries use six- and twelve-site regions, respectively.
\par\smallskip
\textit{Method, size and geometry.} All systems are tori. Model notation and geometry conventions follow Table~\ref{tab:benchmark-models}. For the toric code, the estimate of $S$ is obtained from three-cut MES overlaps of stabilizer ground states.
\par\smallskip
\textit{Data.} The data and scripts from the autonomous numerical studies are available in the autoTQFT repository~\cite{AutoTQFT}.
\end{minipage}\par
\endgroup

%% file: figures/interlayer-couplings/fibonacci-bond-couplings.tex
\begingroup
\definecolor{Fspin}{HTML}{264D78}
\providecommand{\FibonacciBondPanels}{1,2,3}
\begin{tikzpicture}[x=1pt,y=1pt,baseline=(current bounding box.center),
    every node/.style={font=\small,inner sep=1.5pt},
    spinA/.style={circle,draw=Fspin,fill=Fspin,minimum size=4.8pt,inner sep=0pt},
    spinB/.style={spinA,fill=white,line width=.85pt},
    bond/.style={draw=Fspin!70,line width=.8pt},
    tensor/.style={draw=Fspin!55,fill=Fspin!7,line width=.7pt,rounded corners=2pt},
    contraction/.style={draw=Fspin!50,densely dashed,line width=.65pt},
    order/.style={draw=Fspin,line width=.85pt,-{Stealth[length=4pt,width=3.3pt]}}]
  \foreach \panel [count=\panelindex from 0] in \FibonacciBondPanels {
    \begin{scope}[shift={({80*\panelindex},0)}]
      \ifcase\panel\relax
      \or
        \foreach \siteheight in {0,30}{
          \draw[bond] (0,\siteheight)--(30,\siteheight);
          \draw[order] (4,{\siteheight+2})
            .. controls (9,{\siteheight+11}) and (21,{\siteheight+11})
            .. (26,{\siteheight+2});
        }
        \draw[contraction] (15,12)--(15,26);
        \node at (15,-24) {$V_{\rm bond}$};
      \or
        \foreach \sitepos in {0,30}{
          \draw[bond] (\sitepos,30)--(\sitepos,0);
          \draw[order] ({\sitepos+3},26)
            .. controls ({\sitepos+10},21) and ({\sitepos+10},9)
            .. ({\sitepos+3},4);
        }
        \draw[contraction] (12,15)--(26,15);
        \node at (15,-24) {$V_{\rm rung}$};
      \or
        \foreach \siteheight in {0,30}{
          \draw[tensor] (-4,{\siteheight-4}) rectangle (34,{\siteheight+4});
          \draw[bond] (0,\siteheight)--(30,\siteheight);
        }
        \draw[contraction] (15,6)--(15,24);
        \node at (15,-24) {$V_{\rm quad}$};
      \fi
      \node[spinA,label=above:$i$] at (0,30) {};
      \node[spinA,label=above:$j$] at (30,30) {};
      \node[spinB,label=below:$i$] at (0,0) {};
      \node[spinB,label=below:$j$] at (30,0) {};
    \end{scope}
  }
\end{tikzpicture}
\endgroup

%% file: figures/interlayer-couplings/fibonacci-octupole-coupling.tex
\begingroup
\definecolor{Fspin}{HTML}{264D78}
\begin{tikzpicture}[x=1pt,y=1pt,baseline=(current bounding box.center),
    every node/.style={font=\small,inner sep=1.5pt},
    spinA/.style={circle,draw=Fspin,fill=Fspin,minimum size=4.8pt,inner sep=0pt},
    spinB/.style={spinA,fill=white,line width=.85pt},
    support/.style={draw=Fspin!55,fill=Fspin!7,line width=.8pt},
    guide/.style={draw=Fspin!35,line width=.65pt},
    contraction/.style={draw=Fspin!50,densely dashed,line width=.65pt}]
  \draw[support] (0,0)--(42,0)--(42,42)--cycle;
  \draw[guide] (0,0)--(0,42)--(42,42);
  \draw[contraction] (5,37)--(19,23);
  \node[spinA,label=above left:$i$] at (0,42) {};
  \node[spinB,label=above right:$j$] at (42,42) {};
  \node[spinB,label=below right:$k$] at (42,0) {};
  \node[spinB,label=below left:$l$] at (0,0) {};
  \node[text=Fspin] at (29,10) {$\mathbf J_{p,i}$};
  \node at (21,55) {$p$};
  \node at (21,-22) {$V_{\rm oct}$};
\end{tikzpicture}
\endgroup

%% file: figures/interlayer-couplings/fibonacci-mixed-couplings.tex
\begingroup
\definecolor{Fspin}{HTML}{264D78}
\providecommand{\FibonacciMixedPanels}{1,2,3}
\begin{tikzpicture}[x=1pt,y=1pt,baseline=(current bounding box.center),
    every node/.style={font=\small,inner sep=1.5pt},
    spinA/.style={circle,draw=Fspin,fill=Fspin,minimum size=4.8pt,inner sep=0pt},
    spinB/.style={spinA,fill=white,line width=.85pt},
    tri/.style={draw=Fspin!70,line width=.8pt,fill=Fspin!7},
    order/.style={draw=Fspin,line width=.85pt,-{Stealth[length=4pt,width=3.3pt]}}]
  \foreach \panel [count=\panelindex from 0] in \FibonacciMixedPanels {
    \begin{scope}[shift={({86*\panelindex},0)}]
      \ifcase\panel\relax
      \or
        \draw[tri] (0,30)--(-20,0)--(20,0)--cycle;
        \draw[order] (8,5)--(-8,5);
        \node[spinA,label=right:$i$] at (0,30) {};
        \node[spinB,label=left:$k$] at (-20,0) {};
        \node[spinB,label=right:$j$] at (20,0) {};
        \node at (0,-15) {$W_{ABB}$};
      \or
        \draw[tri] (0,30)--(-20,0)--(20,0)--cycle;
        \draw[order] (8,5)--(-8,5);
        \node[spinB,label=right:$i$] at (0,30) {};
        \node[spinA,label=left:$k$] at (-20,0) {};
        \node[spinA,label=right:$j$] at (20,0) {};
        \node at (0,-15) {$W_{AAB}$};
      \or
        \draw[Fspin,line width=1.1pt] (0,30)--(0,0);
        \node[spinA,label=right:$i$] at (0,30) {};
        \node[spinB,label=right:$i$] at (0,0) {};
        \node at (0,-15) {$\mathbf S_i\cdot\mathbf s_i$};
      \fi
    \end{scope}
  }
\end{tikzpicture}
\endgroup

%% file: figures/interlayer-couplings/fibonacci-plaquette-coupling.tex
\begingroup
\definecolor{Fspin}{HTML}{264D78}
\begin{tikzpicture}[x=1.2pt,y=1.2pt,baseline=(current bounding box.center),
    every node/.style={font=\small,inner sep=1.5pt},
    spinA/.style={circle,draw=Fspin,fill=Fspin,minimum size=5.4pt,inner sep=0pt},
    spinB/.style={spinA,fill=white,line width=.85pt},
    exchange/.style={draw=Fspin!30,line width=.65pt},
    highlighted/.style={draw=Fspin,line width=1pt}]
  \foreach \i in {1,2,3,4}{
    \coordinate (A\i) at ({22*(\i-1)},32);
    \coordinate (B\i) at ({22*(\i-1)},0);
  }
  \foreach \i in {2,3,4}\foreach \j in {1,2,3,4}
    \draw[exchange] (A\i)--(B\j);
  \foreach \j in {1,2,3,4}
    \draw[highlighted] (A1)--(B\j);
  \foreach \site/\siteindex in {1/i,2/j,3/k,4/l}{
    \node[spinA,label=above:$\siteindex$] at (A\site) {};
    \node[spinB,label=below:$\siteindex$] at (B\site) {};
  }
  \node at (33,57) {$p$};
  \node at (33,-26) {$V_{\square}$};
\end{tikzpicture}
\endgroup